\documentclass{amsart}
\usepackage[T1]{fontenc}
\usepackage{enumitem}
\usepackage{graphicx}
\usepackage{rotating}
\usepackage{multicol}
\usepackage{makecell}
\usepackage{tabularx}
\usepackage{bm}
\usepackage{parskip}                
\usepackage{shortex}
\usepackage[margin=1.4in]{geometry}
\usepackage[round]{natbib}
\usepackage{cleveref}

\usepackage{hyperref}
\usepackage{tikz}
\usetikzlibrary{arrows.meta}
\usepackage{subcaption} 
\hypersetup{hypertexnames=false}
\makeatletter
\def\subthm@gettype[#1][#2][#3]#4\@nil{\def\subthm@type{#1}}
\newlist{subthmparts}{enumerate}{1}
\setlist[subthmparts]{label=(\alph*), ref=\subthm@parent(\alph*)}
\AddToHook{env/subthmparts/before}{\leavevmode}
\AddToHook{env/subthmparts/begin}{%
  \protected@edef\subthm@parent{\@currentlabel}%
  \expandafter\subthm@gettype\cref@currentlabel\@nil
  \edef\@tempa{\noexpand\crefalias{subthmpartsi}{\subthm@type}}\@tempa}
\makeatother

\algblock{ParFor}{EndParFor}
\algnewcommand\algorithmicparfor{\textbf{parallel for}}
\algnewcommand\algorithmicpardo{\textbf{do}}
\algnewcommand\algorithmicendparfor{\textbf{end\ parallel for}}
\algrenewtext{ParFor}[1]{\algorithmicparfor\ #1\ \algorithmicpardo}
\algrenewtext{EndParFor}{\algorithmicendparfor}

\makeatletter
\newcommand{\sublabel}[2]{%
  \protected@edef\@currentlabel{\thealgorithm#1}%
  \@ifundefined{cref@currentlabel}{}{%
    \protected@edef\cref@currentlabel{[algorithm][\arabic{algorithm}][]\thealgorithm#1}}%
  \label{#2}}
\makeatother

\begin{document}

\title[Densely Annealed Importance Sampling]{Densely annealed importance sampling: \\asymptotic normality, adaptive schedules and parallel-in-time implementation} 

\begin{abstract}
  The exponential efficiency gains 
  of annealing for normalizing constant estimation
  depend on scaling of the number of annealing steps, $T$, with problem difficulty.
  However, practical implementations
  and convergence guarantees for annealed importance sampling (AIS)
  focus on the number of particles instead.
  We introduce densely annealed importance sampling (DAIS), a variant of AIS that systematically scales
  only $T$, and rigorously study its convergence.
  Without assuming perfect transitions,
  we prove that a single particle's
  log-normalizing constant estimator $\log \hat Z_T$
  is consistent and asymptotically normal in the densely annealed limit, i.e.,
  as $T\to \infty$,
    and that the log-normalizing constant estimator's mean squared error decays as $\frac{1}{T}$.
    We further propose a method
    to tune the annealing schedule
    using as few as one particle,
    while accounting for the
    imperfect mixing of kernels. 
    We demonstrate that our proposed algorithm
    outperforms existing state-of-the-art AIS schemes by up to two orders of magnitude 
    on several hard integration problems.
    To exploit parallel hardware, 
    we also propose a parallel-in-time variant in which multiple cores simulate contiguous segments of the annealing path concurrently. 
\end{abstract}

\author[Arqam Rizwan Patel]{Arqam Rizwan Patel}

\author[Trevor Campbell]{Trevor Campbell}

\author[Alexandre Bouchard-C\^{o}t\'{e}]{Alexandre Bouchard-C\^{o}t\'{e}}

\address{Department of Statistics, University of British Columbia}

\maketitle

\section{Introduction}

We consider the problem of estimating
\emph{normalizing constants} $Z$ arising when
a probability distribution $\tilde \pi(x)$ is only available
through an unnormalized non-negative function $\pi$,
where
$\tilde \pi(x) = \pi(x) / Z$. Approximation of $Z$ is of
interest in Bayesian statistics (for model selection and hypothesis testing, \citealp{llorenteMarginalLikelihoodComputation2023}), 
theoretical computer science (for approximate counting and volume estimation, \citealp{dyerRandomPolynomialtimeAlgorithm1991,stefankovicAdaptiveSimulatedAnnealing2006}),
deep learning (to compute the likelihood of models such as deep belief networks and decoder-based generative models, \citealp{salakhutdinovQuantitativeAnalysisDeep2008,wuQuantitativeAnalysisDecoderBased2017}) and
statistical
mechanics (to compute free energy differences, \citealp{Jarzynski_1997});
moreover, there are generic constructions
to transform arbitrary
expectation estimation or
finite Lebesgue integration
problems into one or a few
normalization constant estimation problems
\citep{rainforthTargetAware2020}. For example, approximating the probability 
of a rare event can be cast as normalization constant estimation \citep{cerouSequentialMonteCarlo2012}.

Annealed importance sampling \citep[AIS;][]{neal2001annealed, Jarzynski_1997} is a
widely used method for normalizing constant estimation
that uses {Markov} kernels to draw 
approximate samples from a series of $T$ intermediate distributions
between a tractable reference $\eta$ and the target $\tilde \pi$. 
As studied in \cite{neal2001annealed}, \cite{daiInvitationSequentialMonte2022}, \cite{chehab_provable_2023}, \cite
{syed2025optimizedannealedsequentialmonte} and \cite
{guoCOMPLEXITYANALYSISNORMALIZING2026}, sufficiently increasing $T$ can 
exponentially reduce the computational budget required for accurate estimation of $Z$.
For an AIS estimator $\hat Z$ with $N$ particles and $T$ annealing steps
on a problem with a \emph{global barrier}  $\Lambda$ characterizing problem complexity, 
\cite{syed2025optimizedannealedsequentialmonte} show under their modelling assumptions and an optimal schedule that the mean squared error (MSE) satisfies
\[
\operatorname{MSE}\left[ \frac{\hat Z}{Z}\right] &\approx \frac{\exp (\frac{\Lambda^2}{T})-1 }{N}. \label{eq:syed-mse}
\]
This implies that if we have a pilot run with $T \ll \Lambda^2$, to improve the 
performance of a subsequent run it is much more 
advantageous to increase $T$ rather than $N$.
In practice, the problem difficulty $\Lambda$ is typically unknown, so \cite{syed2025optimizedannealedsequentialmonte} developed a round-based scheme, 
doubling the computational budget at each round. 
This round-based scheme has several desirable properties: it leads to an anytime 
algorithm (it can be interrupted and still provide a useful output), and the round structure can 
be used to perform adaptation (estimating $\Lambda$, tuning kernels, annealing schedules, etc.). 
On the other hand,  \cite{syed2025optimizedannealedsequentialmonte} had two important limitations 
that we address in this work. 

First,  \cite{syed2025optimizedannealedsequentialmonte} relied heavily on a 
modelling assumption called \emph{efficient local exploration} (ELE), which posits perfect mixing 
with respect to the test function corresponding to the computation of incremental weights. 
While this assumption is less restrictive than ``perfect transitions'' (i.e., perfect mixing for \emph{all} test functions, used in 
\citealp{neal2001annealed, grosse, daiInvitationSequentialMonte2022, chehab_provable_2023}), ELE is still an approximation and misses the important fact that 
kernels will have different rates of convergence along the annealing path, something that 
adaptive schedule algorithms should take into account. 

Second, the adaptation methods developed in  \cite{syed2025optimizedannealedsequentialmonte} relied on asymptotics in 
$N$. This is not 
a problem for annealed \emph{sequential Monte Carlo} (SMC) methods, since theory shows that growing both $N$ and $T$ at the same rate 
achieves the optimal serial computation cost, $NT = \Theta(\Lambda^2)$, thanks to resampling. 
This optimal choice is not unique: the same cost is attained along the whole segment from $(\alpha_T, \alpha_\rho) = (1,1)$ to $(2,0)$ in \citet[Figure~1]{syed2025optimizedannealedsequentialmonte}. 
However, for \emph{AIS} methods, from \cref{eq:syed-mse} we see that having to 
increase $N$ for adaptation purposes is sub-optimal when $T \ll \Lambda^2$. 
Attaining this optimal cost without resampling is attractive, since AIS algorithms can be implemented with minimal memory requirements (a single particle), while any SMC algorithm relying on resampling to achieve optimality  
will require storing a number of particles growing in $\Lambda$. 

To address these limitations, we first provide an asymptotic analysis of AIS with one particle as $T \to \infty$, under 
realistic conditions on the transition kernels (\cref{sec:convergence}). 
In contrast to previous work \citep{andrieuSamplingNormalizingConstants2018, guoCOMPLEXITYANALYSISNORMALIZING2026}, 
we provide results that do not assume specific transition kernels (but we do provide specializations of our results 
to popular choices, see \cref{exa:rwmh,exa:mala}). 
We identify desirable properties for the underlying stochastic process,
namely local stationarity and fast mixing (\cref{sec:conditions-convergence}), that 
supersede prevalent unrealistic assumptions such as ELE and perfect transitions.
The properties we use are verifiable (\cref{sec:imperf-transitions}) and allow us to characterize the performance of $\log \hat Z_T$ via:
(1) Consistency (\cref{thm:consistency}).
(2) Non-asymptotic $\frac{1}{{T}}$ rate of MSE decay (\cref{thm:bias-decay} and \cref{thm:variance-bound}).
(3) Exact asymptotic error and asymptotic normality via a central limit theorem (CLT; \cref{thm:clt}). 
These results firmly establish the validity of 
AIS with a fixed number of particles, even one,
as long as $T$ is increased sufficiently.
We show that local stationarity and fast mixing,
and thus our guarantees, apply under verifiable 
geometric ergodicity and continuity conditions 
on the transition kernels (\cref{cor:clt-kernel}).

The central limit theorem provides a principled account of the asymptotic efficiency of AIS. 
The CLT asymptotic variance $\mathbb V(\mathcal A)$, which we call the \emph{annealing complexity},
improves over $\Lambda^2$
as a characterization of problem complexity
(and required number of annealing steps)
by incorporating the effect of imperfect kernel mixing via integrated autocorrelation times (\cref{sec:unpacking-complexity}). 
Moreover, we show that the annealing complexity 
scales polynomially with dimension for
strongly log-concave, log-smooth
distributions---$O(d^2)$ and $\tilde O(d^{3/2})$ for random walk Metropolis--Hastings (RWMH)
and Metropolis-adjusted Langevin (MALA) kernels respectively (\cref{cor:rwmh} and \cref{cor:mala})---reinforcing previous arguments in favour of
annealing for high-dimensional integration (\cref{sec:dimension}).
The asymptotic efficiency of
several other annealing-based methods---namely
path sampling, stepping-stone sampling and waste-free SMC sampling---is 
also characterized by annealing complexity in the densely annealed limit (\cref{sec:generality}).

We then use our conceptual framework to 
inform several methodological improvements (\cref{sec:practice}).
The CLT provides a useful model 
to study the asymmetric effects 
of $T$ and $N$ on error (\cref{sec:budget-scaling}).
Further, in \cref{prop:thinning} we utilize
\cite{geyer_practical}'s result on the 
suboptimality of thinning in MCMC
to show that it is 
optimal to set the number of
Markov kernel steps per annealing step to $1$,
and instead increase the number
of annealing steps $T$.
Next, minimizing the annealing complexity 
yields an optimal schedule
that addresses imperfect mixing
by allocating more budget to worse mixing 
regions of the annealing path (\cref{sec:schedule-tuning})
and outperforms existing perfect-mixing based
schedules that ignore mixing.
Using these insights, we construct a new round-based 
adaptive method that relies only on $T$ asymptotics (\cref{thm:ls-consistency}) and 
works with a single particle. 
This is accomplished using ideas borrowed from the 
batch means estimation literature \citep{jonesFixedWidthOutputAnalysis2006}. 
We call the resulting algorithm \emph{densely annealed importance sampling} (DAIS; \cref{section:algorithm}, \cref{alg:dais}). 
In the serial computation regime, DAIS achieves   
the optimal computational cost without having to resort to resampling, and hence only 
requires the storage of a single particle. 

Superficially, DAIS appears to be an inherently serial algorithm. 
To address this, we describe a parallel-in-time variant (\cref{sec:pit}) that breaks the annealing sequence 
into contiguous segments. We use the round-based structure of DAIS to warm-start the simulation of 
each segment using the previous round. 
While the general structure of the algorithm is inspired by parallel-in-time methods in the 
numerical analysis literature \citep{lionsResolutionDEDPPar2001, gander50YearsTime2015}, our method does not require attempting the challenging task of 
reconstructing the serially computed path, unlike existing parallel-in-time MCMC methods \citep{grazziParallelComputationsMetropolis2025, zoltowskiParallelizingMCMCSequence2025}. 

Finally, we empirically demonstrate the validity of our theoretical
predictions and the performance of DAIS
with simulations on challenging Bayesian posteriors and synthetic problems (\cref{sec:exp}).
These experiments demonstrate that DAIS achieves
up to two orders of magnitude
($263\times$)
lower mean squared error of
$\log \hat Z$ on several hard integration problems, relative to state-of-the-art adaptive AIS methods
\citep{syed2025optimizedannealedsequentialmonte,zhou_towards_2015}.

\subsection{Related work}

Expressions related to annealing complexity and 
the optimal schedule have been
derived before in several contexts.
\cite{Sivak_2012} introduced the friction tensor metric
in the context of non-equilibrium thermodynamics
and derived the optimal protocol minimizing excess work
in the linear response regime.
\cite{blaberSkewedThermodynamicGeometry2020a} used this geometry
to characterize minimum dissipation protocols
for free-energy estimation.
\cite{barzegarOptimalSchedulesAnnealing2024} derived 
an analogous expression for the
asymptotic variance of population annealing
using heuristic arguments 
and argued its applicability to AIS near equilibrium.
Our analysis also has rigorous antecedents
in the SMC sampling literature.
In their analysis of SMC sampling in high dimensions, \citet[Thm.~3.1]{beskosStabilitySequentialMonte2012} 
show that for \iid product targets with 
$T\propto d$, AIS log-weights satisfy a CLT whose variance is
an integral of MCMC asymptotic variances along the path.
The follow-up \cite{beskosErrorBoundsNormalizing2011}, 
analyzing normalizing constant estimation in similar settings,
states the extension for general schedule generators (Sec 3.2.1) 
and suggests comparing different annealing schedule generators
using this.
Our work differs from these by disentangling the growth of $T$
from that of the dimension and analyzing general targets, 
versus \iid product ones.

\section{Background}

Throughout, we assume the measurable space $(E, \mathcal E)$ is a standard Borel space, and that all functions are measurable as needed. 
We use symbols with $\tilde \cdot$ to denote both probability distributions and their corresponding 
normalized densities.
Our objective is to estimate the integral of a positive integrable function 
$\pi: E \to (0,\infty)$, which we interpret as an unnormalized density
characterizing a \emph{target} probability distribution $\tilde \pi$ on the space.
The integral $Z= \int_E \pi(x) \, dx$ is thus the normalizing constant of this unnormalized 
density.
In order to estimate $Z$, we require a reference $\eta$, 
a probability distribution that admits tractable independent 
draws and whose density we can evaluate pointwise.

Annealing requires a \emph{path}, a parametric continuum
of intermediate distributions between the reference and target.
The canonical example of this is the geometric path, which
defines intermediate unnormalized densities as $\gamma_\beta(x) = \eta(x)^{1-\beta} \pi(x)^{\beta}$.
More generally, a map $\gamma_{(\cdot)}: [0,1] \to \mathcal L^1$ is a
path between reference $\eta$ and target $\pi$
if $\gamma_0 = \eta, \gamma_1 = \pi$ and for all $x \in  E$,
$\beta \mapsto \log \gamma_\beta(x)$ is finite and absolutely continuous with derivative $S_\beta$ \citep[see, e.g.,][for other choices]{daiInvitationSequentialMonte2022}.
An annealing parameter $\beta\in[0,1]$ uniquely identifies an intermediate distribution along the path;
we discretize the path with a finite sequence of annealing parameters
$(\beta_t)_{t=0}^T$, referred to as a schedule.
Because we consider asymptotic limits in the number of annealing steps $T$ in this work,
we require a sensible way to generate a progressively ``densifying'' sequence of schedules 
$(\beta_t)_{t=0}^T$ as $T$ grows. 
For this purpose, we define the \emph{schedule generator}, an increasing function $\varphi: [0,1] \to [0,1]$
specifying the $t$-th step's annealing parameter as $\beta_t = \varphi(\tfrac{t}{T})$, 
with $\varphi(0) = 0$ and $\varphi(1) = 1$.

The schedule generated at a fixed $T$ specifies the sequence of
distributions along the path $(\tilde \gamma_{\beta_t})$ that
annealed importance sampling (\cref{alg:ais}) draws approximate samples from.
AIS corresponds to importance sampling in an augmented space,
a detailed discussion of which can be found in \cite{neal2001annealed}.
In general, we cannot draw exact samples directly from intermediate distributions.
Instead, we use invariant Markov kernels targeting distributions along the path, 
constituting a \emph{kernel family}. A map $K_{(\cdot)}$ is a {kernel family}
for path $\gamma_{\beta}$ if for every $\beta \in [0,1]$, $K_\beta$ is a 
Markov kernel that leaves $\gamma_\beta$ invariant,
i.e., $\int \gamma_\beta(x) K_\beta (x, y) \ dx = \gamma_\beta(y)$.
Starting from a reference sample $Y_0^{(T)}$, we propagate it along the schedule by successively 
drawing samples $Y_t^{(T)}|Y_{t-1}^{(T)}$ from the kernels $K_{\beta_t}$.
The AIS log-normalizing constant estimator is the sum 
of incremental log-density differences,
\[\log\hat Z_T = \sum_{t = 1}^T  (\log \gamma_{\beta_t}- \log{\gamma_{\beta_{t-1}}})(Y^{(T)}_{t-1}).\]

\begin{algorithm}[t]
    \caption{AIS: Annealed importance sampling  with a single particle} \label{alg:ais}
    \begin{algorithmic}
        \Require  
        $\mathcal A = 
        \{\pi, \eta,\gamma_{\beta}, K_{\beta}, \varphi \}$,
        number of annealing steps $T$
        
        \State Sample $Y_{0}^{(T)} \sim \eta$
        \State $\log \hat Z_{0} \gets 0$
        \For{$t = 1, \dots, T$}
        
        \State $\beta_t \gets \varphi(\tfrac{t}{T})$
        \State Sample $Y_{t}^{(T)}|Y^{(T)}_{t-1} \sim K_{\beta_t}(Y^{(T)}_{t-1}, \cdot)$
        \State $\log \hat Z_t \gets \log \hat Z_{t-1} + \log \tfrac
        {\gamma_{\beta_t}}{\gamma_{\beta_{t-1}}}(Y^{(T)}_{t-1})$
        \EndFor

        \State \Return $\log \hat Z_T$
    \end{algorithmic}
\end{algorithm}

\section{Convergence and efficiency of Densely Annealed Importance Sampling}\label{sec:convergence}
We denote the $T$-step stochastic process $Y^{(T)} = \left(Y_t^{(T)}\right)_{t=0}^T$ underlying 
AIS the \emph{annealed process},
and study the triangular array of such processes, $\left(Y^{(T)}\right)_{T=1}^\infty$.
Within an annealed process,
a different Markov kernel is applied at each step.
The process is thus time-inhomogeneous
with a different marginal distribution at each step $t$,
which is distinct from $\tilde \gamma_{\beta_t}$
unless a single application of the kernel $K_{\beta_t}$
delivers an exact sample.
Further, the process is a Markov chain
and the samples along its trajectory are correlated.
Finally, the estimator sums different test
functions over the trajectory 
of the annealed process.
These factors complicate the convergence 
analysis of the AIS estimator
as the number of annealing steps $T$ grows to infinity,
leading to the use of
idealized assumptions
of independence and exactness of samples in
previous analyses \citep{neal2001annealed, syed2025optimizedannealedsequentialmonte}.
Our analysis avoids these assumptions, replacing 
them with weaker conditions that are sufficient 
to show convergence of $\log \hat Z$ to $\log Z$.
The estimand $\log Z$ is conveniently expressible via
the thermodynamic integration (TI) identity 
(\citealp{kirkwood1935statistical}; \cref{lem:ti} in \cref{sec:conv-lemmas})
under mild conditions (\cref{cond:v-reg}) as an integral along the path,
\begin{equation}
\log Z = \int_{0}^1 \mathbb E\left[\frac{\partial}{\partial \beta} \log\gamma_\beta(X_\beta)\right]d\beta; \qquad X_\beta \sim \tilde \gamma_\beta. \label{eq:ti-identity}
\end{equation}
We show that as $T$ grows,
$\log \hat Z_T$ approximates this formulation of $\log Z$ increasingly well,
\[
\sum_{t = 1}^T  (\log \gamma_{\beta_t}- \log{\gamma_{\beta_{t-1}}})(Y^{(T)}_{t-1})
&\approx \int_0^1  \mathbb E\left[\frac{\partial}{\partial \beta}\log\gamma_\beta(X_\beta)\right]d\beta.
\]

We study the asymptotic behaviour of the AIS estimator in relation
to this limit, establishing a general theoretical framework in
\crefrange{sec:conditions-convergence}{sec:imperf-transitions}
for convergence of 
$\log \hat Z_T$ to $\log Z$ as $T$ increases.
In \cref{sec:conditions-convergence}, we identify
three key requirements for convergence to the TI identity form (\cref{eq:ti-identity}).
First, \emph{$V\!$-regularity} (\cref{cond:v-reg}) ensures that each log-density difference
approximates the local gradient and the outer sum approaches the integral.
Second, \emph{local stationarity} (\cref{def:local-stat})
entails that the distribution of $Y_t$ converges to $\tilde \gamma_{\beta_t}$ and
implies that the annealed process can be used to estimate the expectation.
Third, \emph{geometric beta-mixing} (\cref{def:beta-mix}) stipulates that correlations between samples
vanish fast enough for the estimator variance to decay.
In \cref{sec:main-results}, we use these conditions to establish consistency
of the estimator, 
non-asymptotic bounds giving
a $\tfrac{1}{\sqrt T}$ rate of decay for the error, and
a central limit theorem exactly quantifying its asymptotic error. 
In \cref{sec:imperf-transitions} we discuss
sufficient conditions for local stationarity and fast mixing
involving geometric ergodicity and
Lipschitzness of the kernel family,
and use these to show our results hold
for strongly log-concave, log-smooth targets. 

\crefrange{sec:unpacking-complexity}{sec:generality} focus on
the asymptotic variance of the CLT, $\mathbb V(\mathcal A)$
a measure of efficiency of AIS.
\cref{sec:unpacking-complexity} introduces
an interpretable decomposition of 
$\mathbb V(\mathcal A)$ which clearly demonstrates its
dependence on the various components of the annealing configuration.
\cref{sec:dimension} then uses this decomposition
to study the scaling of $\mathbb V(\mathcal A)$ with dimension
for strongly log-concave, log-smooth targets.
This is then compared to existing scaling results.
Finally, \cref{sec:generality} shows that we recover
$\mathbb V(\mathcal A)$ as the asymptotic variance
of path sampling, stepping stone sampling
and waste-free SMC sampling in the densely annealed limit.

\subsection{Conditions for convergence}\label{sec:conditions-convergence}

We start with precisely defining our notion of $V\!$-regularity
with conditions on the \emph{annealing configuration}, the tuple $\mathcal A= \{\pi, \eta,\gamma_{\beta}, K_{\beta}, \varphi \}$.
For easier reference, we use the term \emph{annealing score} %
for $S_\beta(x) = \tfrac{\partial}{\partial \beta} \log \gamma_\beta(x)$,
the test function whose integral 
$\log \hat Z$ seeks to approximate.
The following mild conditions on the schedule generator, 
path and score ensure sufficient regularity,
for example ensuring that the TI identity (\cref{lem:ti}) holds.

\begin{condition}[$V\!$-regularity]\label{cond:v-reg}
    Fix a function $V:E \to [1,\infty)$. An annealing configuration
    $\mathcal A= \{\pi, \eta,\gamma_{\beta}, K_{\beta}, \varphi \}$ is $V\!$-regular if the following conditions hold.
    \begin{subthmparts}
        \item \label{cond:sched-reg} The schedule generator $\varphi$ is $L_\varphi$-Lipschitz continuous and
        $L_{\varphi'}$-Lipschitz differentiable for some $L_\varphi, L_{\varphi'}<\infty$.
        \item \label{cond:square-integ} $V^2$ is integrable uniformly across the path, i.e., \[C_\gamma = \sup_{\beta}\int \gamma_\beta(x) V(x)^2 dx <\infty.\]
        \item \label{cond:score-reg} The annealing score $S_\beta$ is $V\!$-dominated and $V\!$-Lipschitz, i.e., there exists $\beta_0 \in [0,1]$ and $C_S <\infty$ such that for all $x \in E$,
        \[{|S_{\beta_0}(x)|} \leq C_S V(x),\]
     and there exists $L_S < \infty$ such that for all $\beta, \beta' \in [0,1]^2$ 
     and $x \in E$,
    \[|S_{\beta}(x)-S_{\beta'}(x)| \le L_S \,V(x)\,|\beta -\beta'|.\]
    \end{subthmparts} 
\end{condition}

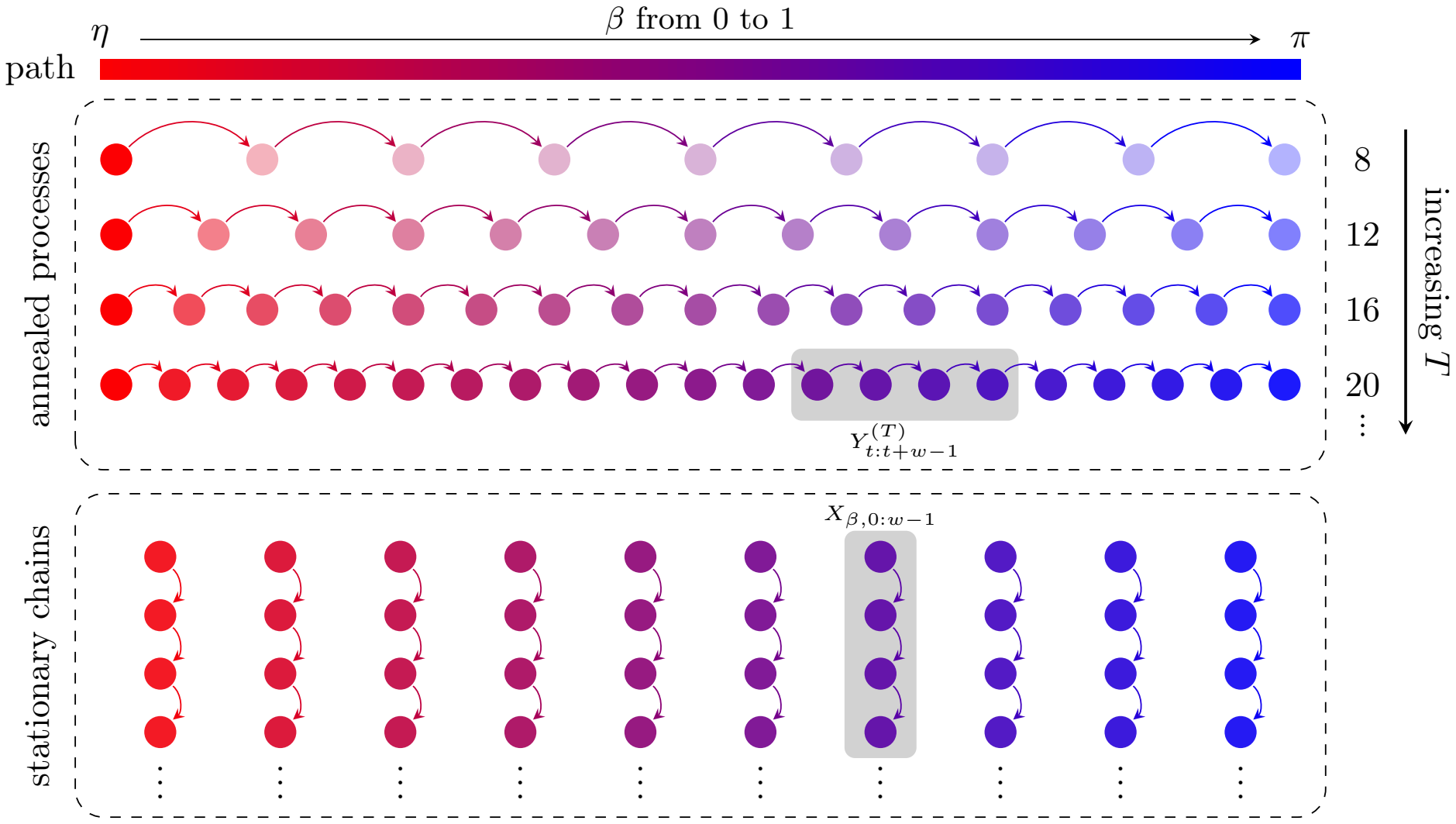
\begin{figure}[t]
  \centering
  \resizebox{0.9\textwidth}{!}{\newif\ifcurved
\curvedtrue
\colorlet{annealedzoom}{gray}
\colorlet{stationaryzoom}{gray}
\pgfdeclarelayer{diagramtints}
\pgfsetlayers{diagramtints,main}
 \begin{tikzpicture}
    \def\barwidth{12}
    \def\barheight{0.2}
    \def\midbarheight{0.72}  %
    \def\radius{0.16}
    \def\bargap{0.45}  %
    \def\chainshift{0}
    \pgfmathsetmacro{\chainx}{\barwidth*6.5/10 - \chainshift}

    \def\uprowgap{0.75}  %
    \def\dotsrow{0.1}  %
    \def\nuprows{4}
    \foreach \n/\bend [count=\j] in {9/45,13/50,17/55,21/50} {  %
      \pgfmathsetmacro{\y}{\midbarheight + \bargap + \dotsrow + (\nuprows-\j)*\uprowgap}
      \pgfmathsetmacro{\step}{(\barwidth-2*\radius)/(\n-1)}  %
      \pgfmathtruncatemacro{\T}{\n-1}
      \node (Tlab\j) at (\barwidth+0.62,\y) {$\T$};  %
      \pgfmathsetmacro{\rowop}{0.1 + 0.2*\j}  %
      \foreach \i in {1,...,\n} {
        \pgfmathsetmacro{\x}{\radius + \step*(\i-1)}
        \pgfmathsetmacro{\redpct}{100*(1-\x/\barwidth)}
        \ifnum\i=1 \def\op{1}\else \let\op\rowop\fi
        \fill[red!\redpct!blue, fill opacity=\op] (\x,\y) circle (\radius);
        \ifnum\i<\n
          \pgfmathsetmacro{\nextredpct}{100*(1-(\x+\step)/\barwidth)}
          \ifcurved
            \draw[-stealth, red!\nextredpct!blue, shorten <=0.5pt, shorten >=0.5pt]
              ([shift={(45:\radius)}]\x,\y)
              to[bend left=\bend] ([shift={(135:\radius)}]\x+\step,\y);
          \else
            \draw[-stealth, red!\nextredpct!blue]
              (\x+\radius+0.03,\y) -- (\x+\step-\radius-0.03,\y);
          \fi
        \fi
      }
    }
    \foreach \d in {0.08,0.17,0.26} {
      \fill ([yshift=-\d cm]Tlab\nuprows.south) circle (0.5pt);
    }

    \pgfmathsetmacro{\ytop}{\midbarheight + \bargap + \dotsrow + (\nuprows-1)*\uprowgap + 0.3}
    \pgfmathsetmacro{\ybottom}{\midbarheight + 0.05}  %
    \draw[-stealth, thick] (\barwidth+1.05, \ytop) -- node[rotate=-90, anchor=south] {increasing $T$} (\barwidth+1.05, \ybottom);

    \def\lastn{21}
    \pgfmathsetmacro{\y}{\midbarheight + \bargap + \dotsrow}
    \pgfmathsetmacro{\step}{(\barwidth-2*\radius)/(\lastn-1)}
    \pgfmathsetmacro{\t}{(\chainx - \radius)/\step}  %
    \pgfmathtruncatemacro{\s}{round(\t - 1.5)}  %
    \pgfmathsetmacro{\xa}{\radius + \step*\s}
    \pgfmathsetmacro{\xb}{\radius + \step*(\s+3)}
    \def\zoomend{0.1}
    \def\zoomside{0.2}
    \begin{pgfonlayer}{diagramtints}
    \fill[rounded corners=3pt, annealedzoom, fill opacity=0.35]
      (\xa-\radius-\zoomend, \y-\radius-\zoomside) rectangle
      (\xb+\radius+\zoomend, \y+\radius+\zoomside);
    \end{pgfonlayer}
    \node[anchor=north, inner sep=0.5pt, font=\tiny] at ({(\xa+\xb)/2}, \y-\radius-\zoomside)
      {$Y^{(T)}_{t\mathrel{\mathchar"303A}t+w-1}$}; %

    \pgfmathsetmacro{\rowgap}{(\barwidth-2*\radius)/20}
    \def\nrows{4}
    \pgfmathsetmacro{\dotsy}{-\bargap - (\nrows-1)*\rowgap - 0.4}  %
    \foreach \i in {0,...,9} {
      \pgfmathsetmacro{\x}{\barwidth*(\i+0.5)/10 - (\i<7)*\chainshift}
      \pgfmathsetmacro{\redpct}{min(100, 100*(1-\x/\barwidth))}
      \foreach \j in {1,...,\nrows} {
        \pgfmathsetmacro{\y}{-\bargap - (\j-1)*\rowgap} 
        \fill[red!\redpct!blue, fill opacity=0.9] (\x,\y) circle (\radius);
        \ifnum\j<\nrows
          \pgfmathsetmacro{\ys}{\y - \radius - 0.05}
          \pgfmathsetmacro{\ye}{\y - \rowgap + \radius + 0.05}
          \ifcurved
            \draw[-stealth, red!\redpct!blue, shorten <=0.5pt, shorten >=0.5pt]
              ([shift={(-45:\radius)}]\x,\y)
              to[bend left=50] ([shift={(45:\radius)}]\x,\y-\rowgap);
          \else
            \draw[-stealth, red!\redpct!blue] (\x,\ys) -- (\x,\ye);
          \fi
        \fi
      }
      \node at (\x, \dotsy) {$\vdots$};
     }
    \pgfmathsetmacro{\boxx}{\chainx}
    \begin{pgfonlayer}{diagramtints}
    \fill[rounded corners=3pt, stationaryzoom, fill opacity=0.35]
      (\boxx-\radius-\zoomside, -\bargap+\radius+\zoomend) rectangle
      (\boxx+\radius+\zoomside, {-\bargap - (\nrows-1)*\rowgap - \radius - \zoomend});
    \end{pgfonlayer}
    \node[anchor=south, inner sep=0.5pt, font=\tiny] at (\boxx, -\bargap+\radius+\zoomend)
      {$X_{\beta,0\mathrel{\mathchar"303A}w-1}$};
    \def\secleft{0.25}  %
    \def\secright{0.25} %
    \pgfmathsetmacro{\annealedtop}{\midbarheight + \bargap + \dotsrow + (\nuprows-1)*\uprowgap + 0.6}
    \pgfmathsetmacro{\annealedbottom}{\midbarheight - 0.3}  %
    \pgfmathsetmacro{\stationarytop}{0.18}  %
    \pgfmathsetmacro{\stationarybottom}{\dotsy - 0.45}
    \draw[rounded corners=8pt, dashed]
      (-\secleft, \annealedbottom) rectangle (\barwidth+\secright, \annealedtop);
    \draw[rounded corners=8pt, dashed]
      (-\secleft, \stationarybottom) rectangle (\barwidth+\secright, \stationarytop);
    \node[rotate=90] at (-\secleft-0.35, {(\annealedtop + \annealedbottom)/2}) {annealed processes};
    \node[rotate=90] at (-\secleft-0.35, {(\stationarytop + \stationarybottom)/2}) {stationary chains};

    \pgfmathsetmacro{\topbar}{\annealedtop + 0.2}  %
    \shade[left color=red, right color=blue] (0,\topbar) rectangle (\barwidth,\topbar+\barheight);
    \pgfmathsetmacro{\rulery}{\topbar}  %
    \node[above] at (0,\topbar+\barheight) {$\eta$};
    \node[above] at (\barwidth,\topbar+\barheight) {$\pi$};
    \pgfmathsetmacro{\betay}{\topbar+\barheight+0.2}
    \draw[-stealth] (0.4,\betay) -- node[above, inner sep=1pt, font=\small] {$\beta$ from $0$ to $1$} (\barwidth-0.4,\betay);
    \node at (-\secleft-0.35, \topbar+\barheight/2) {path};
  \end{tikzpicture}} 
  \caption{Illustration of local stationarity for AIS with a uniform schedule.
The annealing path is represented by the
colour continuum on top, with each annealing parameter mapping to
a colour.  
The top and bottom boxes 
represent the annealed processes and
 stationary chains respectively.
A shaded circle represents a random variable.
An arrow is a Markov kernel that conditionally samples 
the random variable to its right from the one to its left,
and its colour encodes the kernel's 
annealing parameter.
    For an annealed process, opacity indicates convergence:
    the darker the circle for $Y^{(T)}_t$, the closer its marginal law
    is to $\tilde \gamma_{\beta_t}$.
    Under local stationarity (\cref{def:local-stat}), the joint law
    of an annealed process segment $Y^{(T)}_{t:t+w-1}$ (grey highlight above) 
    converges to that of the stationary chain segment $X_{\beta, 0:w-1}$ (grey highlight below).
    }
  \label{fig:diagram}
\end{figure}

Instead of distributional exactness, which requires each $Y^{(T)}_t$ marginally exactly follows $\tilde\gamma_{\beta_t}$,
we use a notion of convergence of inhomogeneous processes
from the time-series modelling literature.
Local stationarity \citep[see e.g.][]{truquet, dahlhausGeneralTheoryNonlinear2019}
is the property of an inhomogeneous Markov process to 
asymptotically resemble stationary Markov chains in segments. 
It stipulates that for large enough $T$, if we zoom in around
some annealing parameter $\beta$ along the schedule, 
the samples of the
{annealed process} around it
approach
the corresponding \emph{stationary chain} $(X_{\beta, k})$---the stationary time-homogeneous 
Markov chain with $X_{\beta,0} \sim \tilde \gamma_{\beta}$
and $X_{\beta, k}| X_{\beta, k-1} \sim K_\beta(X_{\beta, k-1} ,\cdot)$. 
\cref{fig:diagram} contains a visual illustration of local stationarity.
This property allows us to derive the convergence of the AIS estimator as a consequence 
of local convergence of the annealed process to stationary chains. 
Since the log-density differences that comprise the estimator are
unbounded in general, the standard notion of convergence in total variation (TV) distance
does not suffice.
Instead, we need convergence in a weighted TV norm that envelopes these test functions.

\begin{definition}[$V\!$-norm]\label{def:v-norm}
For $V: E \to [1, \infty)$, the function \emph{$V\!$-norm}
of a $w$-dimensional function $f:  E^w \to \mathbb R$ is
\[|f|_V = \sup_{x\in  E^w} \frac{|f(x)|}{\sum_{j=1}^w V(x_j)}.\]
Further, for probability measures  $\mu, \nu \in \mathcal P( E^w)$,
the $V\!$-weighted total variation
distance or $V\!$-norm between them is defined as
\begin{align}
    \| \mu - \nu\|_V &= \sup_{ f: |f|_V \leq1} \left| \int f(x) \mu(dx) - 
    \int f(x) \nu(dx) \right|.
\end{align}
\end{definition}

Following
\cite{truquet}, 
we use this distance metric to precisely define local stationarity 
as the convergence of segments $Y^{(T)}_{t:t+w-1}$ of the annealed process 
to a stationary chain segment $(X_{\beta,0:w-1})$ at a nearby annealing parameter $\beta \approx \beta_{t}$.
The rate of convergence is quantified by a bound on the distance
between their joint distributions 
called \emph{modulus of local stationarity}
$m_T(w, \Delta\beta)$, which explicitly depends on process length $T$,
segment width $w$ and gap $\Delta\beta = |\beta - \beta_{t}|$. 
An example modulus under specific conditions on the kernel family
can be found in \cref{thm:local-stat}.

\begin{definition}[Local stationarity]\label{def:local-stat}
For all $w\geq 1$, let $\beta \mapsto \operatorname{Law}(X_{\beta,  0}, \dots, X_{\beta,  w-1})$ be continuous from $([0,1], |\cdot|)$ to 
        $(\mathcal P(E^w), \| \cdot \|_V)$.
The triangular array of annealed processes $\left(Y^{(T)}\right)_{T=1}^\infty$ 
is said to be locally stationary in the $V\!$-norm
if there exists a function
$m : \mathbb N \times \mathbb N \times [0,1] \to \mathbb R$
non-decreasing in the final argument, such that for 
any fixed $w\geq 1$,
$\lim_{T\to \infty} m_T(w, 0) = 0$,
and for every $T$, $\beta \in [0,1]$ and $w<T$, the triangular array satisfies for all ${0\leq t\leq T-w}$,
\[
\big\|\operatorname{Law}(Y^{(T)}_{t}, \dots,Y^{(T)}_{t+w-1})
- \operatorname{Law}(X_{\beta,0}, \dots,  X_{\beta ,w-1}) \big\|_V 
\leq  m_{T}(w, |\beta - \beta_t|).
\]
A function $w_{(\cdot)}: \mathbb N \to \mathbb N$
is a local stationarity window
if
$w_T \to \infty, \frac{w_T}{T}\to 0$ and 
for all $c>0$
$m_T(w_T, c \, w_T/T) \to 0$.

\end{definition}
Finally, instead of assuming independence of samples along the annealed process,
we use a notion of fast
decay of dependence. 
The following definition 
is adapted from 
\citet[Proposition~3.22]{Bradley2007v2}, replacing standard TV distance with the $V\!$-weighted TV distance.

\begin{definition}[Geometric beta-mixing]\label{def:beta-mix}
    For a triangular array of annealed processes $(Y^{(T)})_{T=1}^{\infty}$, 
    the uniform $V\!$-norm beta-mixing coefficient for $j\in \mathbb N$ is defined
    as
    \[\mathcal B_V(j) =  \sup_{T} \max_{t+j < T} \mathbb E \Big\| 
    \operatorname{Law}(Y_{t+j}^{(T)}|Y_{t}^{(T)}) -
    \operatorname{Law}(Y_{t+j}^{(T)}) \Big\|_{V}.\]
    The process is said to be geometrically beta-mixing in the $V\!$-norm if there 
    exist $\rho \in (0,1)$ and $C_b<\infty$ such that for all $j\in \mathbb N$,
    $$\mathcal B_V(j) \leq C_b \rho^j.$$
\end{definition}

\subsection{Convergence results}\label{sec:main-results}

Local stationarity allows us to tether the behaviour
of the annealed process to that of the stationary chains,
enabling ergodic averages within chunks of the annealed process
to locally estimate the expected score.
Further, $V\!$-regularity ensures the convergence of the sum of these
to the path integral (\cref{eq:ti-identity}).
First, under the assumption of local stationarity,
we obtain a non-asymptotic 
bound on the estimator's bias.
If in addition we assume 
the stationary chains uniformly
allow consistent estimation
of the local expected score,
we also obtain consistency.
The ergodicity condition in \cref{thm:consistency}
is satisfied pointwise for
stationary, ergodic Markov chains with an
invariant probability measure
as a consequence of 
Birkhoff's ergodic theorem \citep[Theorem~5.2.1]{douc2018markov}.

\begin{restatable}[Non-asymptotic bound on the bias of $\log \hat Z_T$]{theorem}{thmbiasdecay}\label{thm:bias-decay}
    Consider the AIS estimator $\log \hat Z_T$ from
    \cref{alg:ais}. 
    Let the configuration $\mathcal A$ be
    $V\!$-regular (\cref{cond:v-reg}) and the annealed process 
    be locally stationary in the $V\!$-norm (\cref{def:local-stat}) with modulus $m$. 
    Then there exist constants $c_1, c_2 <\infty$ depending only on the constants 
    from \cref{cond:v-reg}
     such that for all $T\geq 1$,
$$
        |\mathbb E[\log \hat Z_T] - \log Z | \leq \frac{c_1}{T} + c_2 m_{T}(1, 0).
$$
\end{restatable}

\begin{restatable}[Consistency of $\log \hat Z_T$]{theorem}{thmconsistency}\label{thm:consistency}
Consider the AIS estimator $\log \hat Z_T$ from
    \cref{alg:ais}. 
    Let the configuration $\mathcal A$ be
    $V\!$-regular (\cref{cond:v-reg}) 
    and \(\sup_{t, T} \mathbb E[V(Y_{t}^{(T)})]<\infty\).
    Further, let
    the annealed process be locally stationary in the $V\!$-norm
    (\cref{def:local-stat})
    with some local stationarity window $w_T$. 
    Let the stationary chains be ergodic uniformly in $\beta$, i.e.,
$$
 \lim_{w\to\infty}   \sup_{\beta} \mathbb E\left[\left|\frac{1}{w} \sum_{k=1}^{w} S_{\beta}(X_{\beta, k}) -
    \mathbb E[S_\beta(X_\beta)]
    \right| \right] =0.   
$$
    Then the log-normalizing constant estimator is consistent in $L^1$, i.e., 
$$
        \mathbb E[|\log \hat Z_T -\log Z|] \to 0 \quad \text{as } T\to\infty,
$$ 
and hence also in probability, $\log \hat Z_T \stackrel{p}{\to} \log Z$.
\end{restatable}

Under ergodicity and continuity conditions on the kernel family discussed in \cref{sec:imperf-transitions}, we obtain local stationarity with $m_{T}(1, 0) = \Theta(\tfrac{1}{T})$ (\cref{thm:local-stat}),
yielding an overall $\tfrac{1}{T}$ rate of bias decay.
Next we show the same rate holds for the variance as well, 
using the assumption of geometric beta-mixing to bound cross-temporal covariances.
Note that the variance bound does not require local stationarity.

\begin{restatable}[Non-asymptotic bound on the variance of $\log \hat Z_T$]{theorem}{thmvarbound}\label{thm:variance-bound}
    Consider the AIS estimator $\log \hat Z_T$ from
    \cref{alg:ais}.
    Let the configuration $\mathcal A$ be
    $V\!$-regular (\cref{cond:v-reg}) and the annealed 
    process be geometrically beta-mixing in the $V\!$-norm (\cref{def:beta-mix}). 
    Further, for some $\delta>0$, let \(C'_\gamma = \sup_{t, T} \mathbb E[V(Y_{t}^{(T)})^{2+\delta}]<\infty\).
    Then there exists a constant $c_3<\infty$ depending only on the constants 
    from \cref{cond:v-reg} and \cref{def:beta-mix}
     such that for all $T\geq 1$,
$$
        \operatorname{Var}[\log \hat Z_T] \leq \frac{c_3}{T} .
$$
\end{restatable}

The explicit dependence of the bounding constants
in \cref{thm:bias-decay} and \cref{thm:variance-bound}
on the constants assumed in \cref{cond:v-reg}
is specified in the proofs (\crefrange{app:variance-proof}{app:bias-proof}).
The preceding pair of results establishes the standard Monte Carlo
inverse square-root rate in $T$ for the error of a single-particle
estimator.
Our next result, a central limit theorem for $\log \hat Z_T$, 
recovers the exact asymptotic form of the error in addition to the rate. 
Further, it guarantees that for a large enough budget, the estimator is
well behaved, i.e., approximately normally distributed.
Since the squared bias decays faster than the variance, the mean squared error is asymptotically described
by $\tfrac{1}{T}$ times the asymptotic variance, $\mathbb V(\mathcal A)$, defined as
\[\mathbb V(\mathcal A) = \int_0^1 \varphi'(u)^2 \left(\operatorname{Var}[S_{\varphi(u)} (X_{\varphi(u), 0})] + 2\sum_{k =1}^\infty \operatorname{Cov}[S_{\varphi(u)} (X_{\varphi(u), 0}), S_{\varphi(u)}(X_{\varphi(u), k})]\right) du \label{eq:ugly-work}.\]
We label this quantity
\emph{annealing complexity} and discuss how 
it depends on the configuration
in detail in \cref{sec:unpacking-complexity}.
For now, we note that
local stationarity ensures that
the annealed process locally converges to the stationary chains
and by $V\!$-regularity, 
$\log \hat Z$ is approximately an ergodic average of the score.
Thus the asymptotic variance naturally depends on the stationary chains,
specifically through the score pushforwards.

\begin{restatable}[Central Limit Theorem for $\log \hat Z_T$]{theorem}{thmclt}\label{thm:clt}
    Consider the AIS estimator $\log \hat Z_T$ from
    \cref{alg:ais}.
    Let the configuration $\mathcal A$ be $V\!$-regular (\cref{cond:v-reg}) and 
    for some $\delta>0$, let the score satisfy $\sup_{x\in E, \beta \in [0,1]} |S_\beta(x)|^{2+\delta} / {V(x)} < \infty$. 
    Let the annealed process be locally stationary (\cref{def:local-stat}) and
     geometrically beta-mixing (\cref{def:beta-mix}) in the $V\!$-norm, 
    with modulus satisfying $m_{T}(1, 0) = o(\tfrac{1}{\sqrt{T}})$. 
    Then
$$
        \sqrt{T}(\log \hat Z_T - \log Z) \stackrel{d}{\to}  \mathcal N(0, \mathbb V(\mathcal A)).
$$
\end{restatable}

These results rigorously establish the general validity of
normalizing constant estimation using AIS with a constant number of 
particles---even one---provided the number of annealing steps is 
increased sufficiently with the problem's annealing complexity.

\subsection{Sufficient conditions on kernel family}\label{sec:imperf-transitions}

In \cref{sec:main-results}, 
the core assumptions needed for
our convergence results
were local stationarity (\cref{def:local-stat}) and fast mixing (\cref{def:beta-mix}).
These two properties are difficult to verify directly, so we
provide
concrete specifications for the kernel family under 
which the annealed process is locally stationary and fast mixing.
We require
that the kernel family is Lipschitz in $\beta$ (\cref{cond:kernel-cont-new}) and 
the kernels are geometrically ergodic with a common drift function (\cref{cond:geom-erg}).
Similar conditions have been used previously in the 
analysis of adaptive MCMC \citep{atchadeAdaptiveMarkovChain2005, Andrieu_2006},
SMC samplers \citep{beskosStabilitySequentialMonte2012, whiteley2012sequential},
and locally stationary processes for 
time series modelling \citep[e.g.][]{truquet}.
These verifiable conditions provide a straightforward route 
to achieve our guarantees in practice.

\begin{condition}[Lipschitzness of kernel family]
\label{cond:kernel-cont-new}
The kernel family is said to be Lipschitz in the $V$-norm if for all $x\in E$ and $\beta, \beta' \in [0,1]$,
\begin{subthmparts}
\item\label{cond:kernel-lip-cont} there exists a Lipschitzness function $L_K(x)$ such that the kernels satisfy 
\begin{equation}
    \| K_\beta(x,\cdot) -  K_{\beta'}(x,\cdot)\|_{V}
     \leq L_K(x) |\beta - \beta'|,
\end{equation}    
\item\label{cond:kernel-lip-integ} and $L_K(x)$ satisfies
\begin{equation}
    C_K = \sup_{\beta\in [0,1]} \sup_{0\leq k\leq k'<\infty}  
    \mathbb E [L_K(X_{\beta, k'}) V(X_{\beta, k}) ] < \infty. 
\end{equation}
\end{subthmparts}
\end{condition}

\begin{condition}[Geometric ergodicity of kernel family]\label{cond:geom-erg}
Fix $V:E \to [1,\infty)$. A kernel family is {$V\!$-geometrically}
ergodic if the kernels $K_\beta$ 
satisfy one-step drift and minorization conditions with uniform parameters
across $\beta \in [0,1]$. That is,
\begin{subthmparts}
        \item \label{cond:drift} there exist $\lambda< 1, b<\infty$ such that for all $x\in E$, \begin{equation}
        \sup_{\beta \in [0,1]} K_\beta V(x) \leq \lambda V(x) +b,
    \end{equation}
where $K_\beta V(x)= \int K_\beta(x, dy) V(y)$, and
        \item \label{cond:minorization} there exist $d > \tfrac{2 b}{(1-\lambda)}$, $\epsilon>0$ 
and probability measure $\nu$ such that
\begin{equation}
   \inf_{ \beta \in [0,1]}\inf_{x:V(x) \leq d } K_\beta(x, \cdot)  
   \geq \epsilon \nu(\cdot).
\end{equation}
\end{subthmparts}
\end{condition}

Note that geometric ergodicity is not strictly necessary, and
$V\!$-ergodicity with slower rates
could suffice for asymptotic normality
via the same mechanism (but different rates) of local stationarity 
and beta-mixing.
However, we focus on geometric ergodicity 
because it is commonly studied in the literature and is well-understood for many kernels of interest.
The following series of results
establishes the CLT (\cref{thm:clt})
from \crefrange{cond:v-reg}{cond:geom-erg}.

\begin{restatable}[Local stationarity of annealed process]{theorem}{thmlocalstat}\label{thm:local-stat}
Under \crefrange{cond:v-reg}{cond:geom-erg},
there exists a constant $C_m <\infty$
such that the annealed process is locally stationary in the $V\!$-norm
with modulus $m_T(w, \Delta \beta) = C_m w^2 (\Delta \beta + \tfrac{w}{T})$. 
Further, for all $\epsilon \in (0,\tfrac{1}{3})$, $w_T =\lfloor T^{\epsilon}\rfloor$ is a local stationarity window.
\end{restatable}

\begin{restatable}[Geometric beta-mixing of annealed process]{theorem}{thmbetamix}\label{thm:beta-mix}
Let the annealing configuration be $V\!$-regular (\cref{cond:v-reg}).
    For a $V\!$-geometrically ergodic kernel family (\cref{cond:geom-erg}), the annealed process is geometrically
    beta-mixing in the $V\!$-norm, i.e., there exist $\rho, \xi \in (0,1)$ only depending on
    $(\lambda, \epsilon, b, d)$ such that $$\mathcal B_V(j) \leq
    2\rho^j \left( \frac{2b}{1-\lambda}  + \frac{1}{\xi} -1 \right).$$
\end{restatable}

\begin{corollary}[CLT for $\log \hat Z_T$ under Lipschitzness and geometric ergodicity of kernel family]\label{cor:clt-kernel}
    Consider the AIS estimator $\log \hat Z_T$ from
    \cref{alg:ais}.
    Let the configuration $\mathcal A$ be $V\!$-regular (\cref{cond:v-reg}) and 
    for some $\delta>0$, let the score satisfy $\sup_{x\in E, \beta \in [0,1]} |S_\beta(x)|^{2+\delta} / {V(x)} < \infty$.
     If the kernel family is $V\!$-Lipschitz (\cref{cond:kernel-cont-new}) and $V\!$-geometrically ergodic (\cref{cond:geom-erg}), then
    $$ \sqrt{T}(\log \hat Z_T - \log Z) \stackrel{d}{\to}  \mathcal N(0, \mathbb V(\mathcal A)).$$
\end{corollary}

Thus \crefrange{cond:v-reg}{cond:geom-erg} allow
our results to be concretely applied
to commonly used configurations.
It is for example possible to verify the Lipschitzness of
Metropolis--Hastings (MH) kernel families along geometric paths using the following criterion. 

\begin{restatable}[Lipschitzness of MH families along geometric paths]{proposition}{propmhlip}\label{prop:mh-v-lip}
    For a geometric path and Metropolis--Hastings kernel family, let the proposal density be positive, $q_\beta(x,y)>0$, with $\log q_\beta(x,y)$ continuously differentiable in $\beta$, \cref{cond:kernel-lip-cont} holds with
    $$L_K(x) = 2\!\sup_{\beta\in [0, 1]}\!\int_E \!\left({V(y)}+{V(x)}\right)\! \Big[|S_\beta(y) - S_\beta(x)|+ |\tfrac{\partial}{\partial \beta} \log {q_\beta(y, x)}|+ |\tfrac{\partial}{\partial \beta} \log {q_\beta(x, y)}| \Big]  q_\beta(x,y)\, dy.$$
\end{restatable}

Further, \cref{cond:kernel-lip-integ} can be checked using H{\"o}lder's inequality and \cref{cond:v-reg}.
Since $(X_{\beta, k})$ is stationary, for $1/p + 1/q = 1$,
\[
C_K \leq  \sup_{\beta\in [0,1]} 
    \bigg(\mathbb E [L_K(X_{\beta})^p ]\bigg)^{1/p} \, \bigg(\mathbb E [V(X_{\beta})^q]\bigg)^{1/q}.
\]
We use these sufficient conditions to
show that the CLT holds for
strongly log-concave, log-smooth targets
with a realistic annealing
configuration, using RWMH kernels in \cref{exa:rwmh}
and MALA kernels in \cref{exa:mala}.
In \cref{exa:mala} we use MALA with
randomized stepsizes because 
it allows us to apply a spectral gap scaling result
from \cite{qinSpectralGapMetropolisadjusted2026}
to study dimension scaling of AIS in \cref{cor:mala} (\cref{sec:dimension}).
We extend \citet[Theorem~3.3]{mengersenRatesConvergenceHastings1996}
to the $d$-dimensional setting in the strongly log-concave, log-smooth case
to obtain uniform one-step drift (\cref{cond:drift}) along the path with
$V(x) = \exp(s\|x\|)$ for $s>0$.
\cref{cond:v-reg} (\cref{lem:slc-reg}) and $\|S^{2+\delta}\|_V<\infty$ are
directly verified
and \cref{prop:mh-v-lip} is used to verify \cref{cond:kernel-lip-cont}.
The integrability condition is verified using 
strong-log concavity (\cref{lem:slc-lip-integ})
and H{\"o}lder's with $p=q=2$, 
completing \cref{cond:kernel-cont-new}.
We obtain uniform one-step minorization (\cref{cond:minorization}) from drift using 
\cref{prop:minorization},
yielding geometric ergodicity (\cref{cond:geom-erg}). 
The CLT follows by \cref{cor:clt-kernel}.

\begin{restatable}[CLT for strongly log-concave log-smooth targets with RWMH kernels]{example}{exarwmh}\label{exa:rwmh}
Let $\pi(x) = e^{-U(x)}$
for a $C^2$, $\mu$-strongly convex
and $L$-smooth function $U: \mathbb R^d \to \mathbb R$, with $\kappa = L/\mu$.
Let the reference $\eta \sim \mathcal N(x^*, \tfrac{1}{L}I_d)$
 where $x^* = \arg\min_{x\in \mathbb R^d} U(x)$ and the path $\gamma_{\beta}$ be geometric.
For each $\beta \in [0,1]$, let $K_{\beta}$ be a $\gamma_\beta$-reversible random walk Metropolis--Hastings kernel with proposal $\mathcal N(0, \sigma^2 I_d)$ for some $\sigma>0$.
Let the schedule generator $\varphi$ satisfy \cref{cond:sched-reg}.
Then, for the
 annealing configuration $\mathcal A= \{\pi, \eta, \gamma_\beta, K_\beta, \varphi\}$, 
the central limit theorem for $\log \hat Z_T$ (\cref{thm:clt}) applies, i.e.,
$$ \sqrt{T}(\log \hat Z_T - \log Z) \stackrel{d}{\to}  \mathcal N(0, \mathbb V(\mathcal A)).$$
\end{restatable}

\begin{restatable}[CLT for strongly log-concave log-smooth target with MALA kernels]{example}{examala}\label{exa:mala}
Let the target, reference and path be as defined in \cref{exa:rwmh}. 
For each $\beta \in [0,1]$, let $K_{\beta}$ be a $\gamma_\beta$-reversible 
  MALA kernel
  with stepsize $h \sim \operatorname{Unif}[0,H]$ for $H = [L \sqrt{d(1
    + \log d + \log \kappa)}]^{-1}$.
Let the schedule generator $\varphi$ satisfy \cref{cond:sched-reg}.
    Then, for the annealing configuration $\mathcal A= \{\pi, \eta, \gamma_\beta, K_\beta, \varphi\}$, 
the central limit theorem for $\log \hat Z_T$ (\cref{thm:clt}) applies, i.e.,
$$ \sqrt{T}(\log \hat Z_T - \log Z) \stackrel{d}{\to}  \mathcal N(0, \mathbb V(\mathcal A)).$$
\end{restatable}

\subsection{An interpretable decomposition of 
annealing complexity}\label{sec:unpacking-complexity} 
Annealing complexity, i.e., the CLT asymptotic variance, captures
how efficiency of estimation depends
on each of the elements of the configuration: the
path (including target and reference), kernel family and schedule generator.
At a high level, $\mathbb V(\mathcal A)$ is determined by the ``statistical distance'' between 
subsequent distributions along the path, the efficiency of the kernels in 
propagating samples between these, and the allocation of sampling effort 
according to difficulty along the path.
We start by defining the \emph{local divergence} as 
the local marginal variance of the annealing score,
i.e., the Fisher information along the path, 
    $$\delta(\beta) = \operatorname{Var}\left[ S_\beta (X_\beta)\right] =\operatorname{Var}\left[ \frac{\partial}{\partial \beta} \log \gamma_\beta (X_\beta)\right].$$
This quantity approximates the Kullback--Leibler (KL) divergence across an infinitesimal segment 
of the path \citep[Eq~1]{dabakRelationsKullbackLeiblerDistance}, with
\[
D_{KL}(\tilde \gamma_{\beta} \| \tilde \gamma_{\beta + \Delta \beta}) = \frac{1}{2}\delta(\beta) (\Delta\beta)^2 + O((\Delta \beta)^3).
\]
Local divergence is a standard proxy for the difficulty of estimation 
along the path
\citep{gelman_simulating_1998, syed2025optimizedannealedsequentialmonte} and is
widely used for schedule tuning and quantifying problem hardness.
However, the analyses motivating its use rely on
the perfect transitions assumption, ignoring 
the mixing behaviour of the kernels,
and we show the suboptimality of this approach for schedule tuning 
in realistic settings in \cref{sec:schedule-tuning}.
On the other hand, our analysis naturally accounts for
kernel inefficiency, introducing a multiplicative factor
capturing autocorrelation.
We define the \emph{kernel inefficiency} at $\beta$ as the integrated autocorrelation time (IACT) of the score pushforward of the stationary chain,
$$\tau(\beta) = 1+ 2\sum_{k=1}^\infty 
    \operatorname{Corr}[S_{\beta}(X_{\beta, 0}) , S_{\beta}(X_{\beta, k}) ].$$
We assume the kernels mix sufficiently quickly
that $\tau$ is defined throughout $[0,1]$,
and that it is non-negative throughout.
When the local variance is zero ($\delta(\beta)=0$), we assign $\tau(\beta)=1$ by convention.    
Under the perfect transitions and ELE models, $\tau(\beta)=1$ by assumption.
The asymptotic variance of estimating the local expected score 
$\mathbb E[S_\beta(X_\beta)]$ using samples 
from the corresponding stationary chain can be written as
 \[
    \lim_{M \to \infty} M \cdot \operatorname{Var}\left[ \frac{1}{M} \sum_{m=1}^M S_{\beta} (X_{\beta, m}) \right]= \delta(\beta)\tau(\beta). \label{eq:asymp}\]
It is this local asymptotic variance, rather than local variance (divergence) alone, that 
represents the local difficulty of estimation.
Finally, it is useful to directly define the local sampling effort allocated by the schedule generator,
via the \emph{schedule density}, a continuous function $\ell: [0,1] \to (0, \infty)$ with $\int_0^1 \ell (\beta) d\beta=1$. 
A given schedule density defines a unique schedule generator 
\[\varphi_\ell(u)= \mathcal L^{-1}(u);\quad  \mathcal L(\beta) = \int_0^\beta \ell(v) dv.\label{eq:schedgen}\]
Conversely, the unique schedule density
corresponding to a schedule generator 
$\varphi$ is \[\ell_\varphi(\beta) = \tfrac{1}{\varphi'(\varphi^{-1}(\beta))}.\label{eq:scheddens}\]

We now take a second look at the asymptotic variance of 
our CLT, in a form that depends
on the configuration in an interpretable manner.
The annealing complexity can be written as
the integral of local asymptotic variances inversely weighted by the local sampling effort.
\begin{restatable}[Decomposition of annealing complexity]{proposition}{propdecomp}\label{prop:decomp}
Let $\mathcal A$ be a $V\!$-regular configuration (\cref{cond:v-reg}) such that $\mathbb V(\mathcal A)<\infty$ is defined.
Define the corresponding schedule density
$\ell(\beta) = \ell_{\varphi}(\beta)$ according to \cref{eq:scheddens}. 
Let $\delta(\beta)$ and $\tau(\beta)$
be as defined above. Then,
    $$
    \mathbb V(\mathcal A)= {\int_0^1 \frac{\delta(\beta) \tau(\beta)}{\ell(\beta)}d\beta}.
    $$
\end{restatable}

\subsection{Scaling of annealing complexity}\label{sec:dimension}
Estimation of normalizing constants in high dimensions
is one of the main use cases of annealing.
We thus study the scaling of annealing complexity 
for strongly log-concave and log-smooth targets (\crefrange{exa:rwmh}{exa:mala})
using the decomposition in \cref{prop:decomp},
quantifying its growth with dimension,
condition number and kernel spectral gap.
This is combined with results on the scaling of
spectral gaps of RWMH and MALA kernels
\citep{andrieuExplicitConvergenceBounds2024, qinSpectralGapMetropolisadjusted2026}
to yield precise scaling rates.
We show later that the specific choice of 
schedule density in \cref{thm:dim-scaling},
$\ell \propto \sqrt{\delta \tau}$ is optimal 
(\cref{thm:optimal-schedule}).

\begin{restatable}[Scaling of annealing complexity]{theorem}{thmdim}\label{thm:dim-scaling}
  Let the target $\pi$, reference $\eta$ and path $\gamma_\beta$ be as defined in \cref{exa:rwmh}.
Let $K_{\beta}$ be $\gamma_{\beta}$-reversible for all $\beta\in[0,1]$,
i.e., $\gamma_{\beta}(x) K_{\beta}(x, dy) =  \gamma_{\beta}(y) K_{\beta}(y, dx)$.
Let $\ell(\beta) \propto \sqrt{\delta(\beta)\tau(\beta)}$
and $\varphi = \varphi_{\ell}$ according to \cref{eq:schedgen}.
Let $\mathcal A= \{\eta, \pi,\gamma_{\beta}, K_{\beta}, \varphi \}$ be $V\!$-regular (\cref{cond:v-reg}).
If the right spectral gaps of $K_{\beta}$
are uniformly bounded away from zero, i.e.,
  $\Gamma(d, \kappa) = \inf_{\beta \in [0,1]} \operatorname{Gap}_R(K_{\beta}) > 0$, then
  $$
  \mathbb V(\mathcal A) \leq \frac{8 d (1+\log\kappa)^2}{\Gamma(d, \kappa)} .
  $$
\end{restatable}

\begin{corollary}[Scaling of AIS with RWMH kernels]\label{cor:rwmh}
  Let the target $\pi$, reference $\eta$ and path $\gamma_\beta$ be as defined in \cref{exa:rwmh}.
  For each $\beta \in [0,1]$, let $K_{\beta}$ be a $\gamma_\beta$-reversible RWMH kernel with proposal $\mathcal N(0, \sigma^2 I_d)$ for $\sigma^2 = L^{-1} d^{-1}$. Under the conditions of \cref{thm:dim-scaling},
\[
\mathbb V(\mathcal A) =  O(\kappa d^2 (1+\log \kappa)^2).
\]
\end{corollary}

\begin{corollary}[Scaling of AIS with MALA kernels]\label{cor:mala}
Let the target $\pi$, reference $\eta$ and path $\gamma_\beta$ be as defined in \cref{exa:rwmh}.
  For each $\beta \in [0,1]$, let $K_{\beta}$ be a $\gamma_\beta$-reversible 
  MALA kernel
  with stepsize $h \sim \operatorname{Unif}[0,H]$ for $H = [L \sqrt{d(1
    + \log d + \log \kappa)}]^{-1}$. Under the conditions of \cref{thm:dim-scaling},
\[
\mathbb V(\mathcal A) = O(\kappa d^{3/2}\sqrt{1+ \log d + \log \kappa}(1+\log \kappa)^2).\]
\end{corollary}

Finally, in order to compare these scaling results to previous
work, we translate the CLT (\cref{thm:clt}) into an asymptotic 
upper bound on the budget $T$ required to accurately estimate $Z$.
This bound implies that for a fixed configuration $\mathcal A$ and
small enough target relative error $\varepsilon$,
$T \sim \frac{2\mathbb V(\mathcal A)}{\varepsilon^2}$ suffices with probability $3/4$.
The applicability of the CLT proven in \cref{exa:rwmh} and \cref{exa:mala} 
allows us to use \cref{cor:rwmh} and \cref{cor:mala} in conjunction with
the following result.

\begin{restatable}[Asymptotic bound on budget required for $\varepsilon$ relative-error]{proposition}{proppac}\label{prop:pac}
Assume the conditions of \cref{thm:clt} and $\mathbb V(\mathcal A) > 0$.
Then there exists $T_{\mathcal A} < \infty$ such that for all $T \ge T_{\mathcal A}$,
$$
  \mathbb P\left( \left|\frac{\hat Z_T}{Z} - 1\right| \le \sqrt{\frac{2\,\mathbb V(\mathcal A)}{T}} \right) \ge \frac34 .
$$
In particular, relative error $\varepsilon$ is achieved with probability
at least $3/4$ whenever $$T \ge \max\left\{T_{\mathcal A},\, \frac{2\mathbb V(\mathcal A)}{\varepsilon^{2}} \right\}.$$
\end{restatable}

\begin{table}[t]
  \centering
  \caption{Scaling results on 
  annealed normalizing constant estimation
  for strongly log-concave and log-smooth targets with
  condition number $\kappa$ and dimension $d$,
  along with the annealing algorithm and kernel family.
  The results from other papers are finite-sample probably approximately correct (PAC) bounds on
  the budget (number of kernel steps) required to achieve a fixed
  relative absolute error, i.e., $|\hat Z/ Z -1| < \varepsilon$,
  with probability $3/4$.
  Our bounds (by \cref{prop:pac}) are asymptotic,
  holding for any small enough target error $\varepsilon < \varepsilon_{\mathcal A}$
  where the threshold $\varepsilon_{\mathcal A} = \sqrt{\tfrac{2\mathbb V(\mathcal A)}{T_{\mathcal A}}}$ depends on the configuration.
  WF-SMC is waste-free SMC; ULD refers to variants of underdamped Langevin,
  and RMM to the randomized midpoint method;
  ULA is unadjusted Langevin; Multilevel refers 
  to \citet{geEstimatingNormalizingConstants2020}'s 
  annealing method based on Multilevel Monte Carlo \citep{giles2008multilevel}.
  We bridge \citet{guoCOMPLEXITYANALYSISNORMALIZING2026}'s more 
  general AIS PAC bound
  to the strongly log-concave, log-smooth setting to get the 
  explicit dimension dependence, via \cref{cor:guo-complexity}.
  }
  \label{tab:complexity-results}
  \begin{tabular}{lccc}
    \toprule
    Result & Algorithm &  Kernel family & Scaling \\
    \midrule
    \citet[Theorem~1.3]{geEstimatingNormalizingConstants2020}  & Lower bound & - & $\Omega\big(d^{1-o(1)}\,\varepsilon^{-2+o(1)}\big)$ \\
    \citet[Theorem~1.1(3.)]{geEstimatingNormalizingConstants2020}  & Multilevel & ULD-RMM & $\tilde O((\kappa d^{4/3} +\kappa^{7/6}d^{7/6})\varepsilon^{-2})$ \\
    \citet[Theorem~1.1(2.)]{geEstimatingNormalizingConstants2020} & Multilevel & ULD & $\tilde O(\kappa^2 d^{3/2} \varepsilon^{-2})$ \\
    \citet[Theorem~1.1(1.)]{geEstimatingNormalizingConstants2020}& Stepping-stone &  MALA & $\tilde O(\kappa d^2 \varepsilon^{-2})$\\
    \citet[Theorem~1]{brosseNormalizingConstantsLogconcave2018} & Stepping-stone &  ULA & $\tilde O(\kappa^3 d^3 \varepsilon^{-4})$ \\
    \citet[Corollary~6.1]{fayComplexityStandardWastefree2026c} & SMC &  ULD+MALA & $\tilde O(\kappa^{7/2} d^{3/2} \varepsilon^{-2})$ \\
    \citet[Section~5.2]{fayComplexityStandardWastefree2026c} & WF-SMC &  RWMH & $\tilde O(\kappa^4 d^{5/2}\varepsilon^{-2})$ \\
    \citet[Theorem~4]{guoCOMPLEXITYANALYSISNORMALIZING2026} & AIS &  ULA & $\tilde O(\kappa^4 d^3 \varepsilon^{-4})$\\ 
    \textbf{Ours (\cref{cor:mala})} & {AIS} & {MALA} & ${\tilde O(\kappa d^{3/2} \varepsilon^{-2})}$ \\
    \textbf{Ours (\cref{cor:rwmh})} &  AIS & RWMH & $\tilde O(\kappa d^2 \varepsilon^{-2})$ \\
    \bottomrule
  \end{tabular}
\end{table}

\cref{tab:complexity-results}
then juxtaposes our scaling results with
finite-sample bounds in past work derived under  
conditions on the target similar to \cref{thm:dim-scaling}.
The probability in all these results
can be easily amplified
to any threshold $1-\zeta$
with $O(\log (1/\zeta))$ replications
using the median trick \citep{koglerParallelRobustEmpirical2017}.
The results all agree that the budget required by annealing-based methods 
grows polynomially with dimension, 
in contrast to importance sampling, which requires
an exponential increase \citep{chatterjee_sample_2017}.
Previous results on AIS derived under different
assumptions such as perfect transitions 
\citep{neal2001annealed, chehab_provable_2023},
ELE \citep{syed2025optimizedannealedsequentialmonte},
unadjusted Langevin kernels
\citep{guoCOMPLEXITYANALYSISNORMALIZING2026},
or product targets and kernels \citep{beskosErrorBoundsNormalizing2011}
have also shown polynomial dimension scaling.
 
\subsection{Asymptotic equivalence of densely annealed estimators}\label{sec:generality}
We next illustrate the general applicability of annealing complexity
as a measure of inefficiency for tempering algorithms
beyond AIS
in the densely annealed limit.
Path sampling (PS) or thermodynamic integration \citep{gelman_simulating_1998}
is a well-known annealing method based on the TI identity.
It uses MCMC to estimate $\mathbb E[S_\beta(X_\beta)]$ at several annealing parameters along the path,
and then approximates $\log Z$ through simple quadrature.
The asymptotic equivalence of AIS and PS is a natural consequence of local stationarity.
Stepping-stone sampling \citep{xieImprovingMarginalLikelihood2011a}
is another method that uses
MCMC to estimate a telescoping series of normalizing constant ratios. 
Finally, we consider a variant of annealed sequential Monte Carlo 
based on waste-free SMC \citep{dau2021wastefreesequentialmontecarlo}.
The asymptotic variance of all three of these
algorithms is shown to match that of AIS, $\mathbb V(\mathcal A)$.
We make stronger assumptions to streamline 
proofs and directly 
apply the waste-free SMC CLT \citep[Theorem~2]{dau2021wastefreesequentialmontecarlo} that requires these stronger conditions.
The pseudocode for each of these algorithms
is included in \cref{sec:equiv}.
This result, along with the scaling results in 
\cref{tab:complexity-results}, suggests that 
densely annealed importance sampling
could have efficiency competitive 
with existing annealing-based algorithms.

\begin{restatable}[Asymptotic equivalence of densely annealed estimators]{theorem}{thmequiv}\label{thm:asymp-equiv}
Fix $\mathcal A= \{\pi,\eta, \gamma_\beta, K_\beta, \varphi\}$.
Let the schedule generator $\varphi$ satisfy \cref{cond:sched-reg} and
the path $\gamma_\beta$ be geometric
with score $S(x) = \log \pi(x)- \log \eta(x)$.
Let the score be bounded, i.e., $\sup_{x\in E} |S(x)| <\infty$,
and the kernels $K_\beta$ be  
uniformly ergodic across the path, 
i.e., there exist $C<\infty, \rho \in(0,1)$ such that
        \(
        \sup_{\beta, x} \|  K^n_\beta (x, \cdot) -\tilde \gamma_\beta \|_{TV} \leq C\rho^n.
        \)
Further, let the local asymptotic variance curve $\beta \mapsto \delta(\beta)\tau(\beta)$ be continuous.
Let $\tilde Z^{(1)}_{T, M}$, $\tilde Z^{(2)}_{T, M}$ and $\tilde Z^{(3)}_{T, M}$ be the
respective estimators for path sampling (\cref{alg:ti}), stepping-stone sampling (\cref{alg:ss}) and waste-free SMC (\cref{alg:wfsmc}) with configuration $\mathcal A$,
each with $T$ annealing parameters and $M$ Markov kernel steps per annealing parameter.
Let the resampling size $R$ for waste-free SMC be fixed throughout.
For $i=1,2,3$, if the moment condition
$\sup_M M^2 \,\mathbb E\big[(\log\tilde Z^{(i)}_{T,M}-\mathbb E\log\tilde Z^{(i)}_{T,M})^4\big]<\infty$
holds for each $T$ then
$$\lim_{T\to\infty} \lim_{M \to \infty} 
TM \operatorname{Var}[\log \tilde Z^{(i)}_{T, M}] =\mathbb V(\mathcal A).
$$
\end{restatable}

\section{Densely Annealed Importance Sampling in Practice}\label{sec:practice}
In the following section, we utilize our theory
to optimize the performance of annealed importance sampling.
Our analysis helps predict the effect 
of resource allocation choices
on the performance of AIS.
Resource allocation here refers both to 
the different avenues for 
computational budget (i.e., annealing steps $T$, particles $N$, 
kernel steps $M$)
as well as the relative expenditure of the budget 
in different regions of the path, i.e., the schedule density.
In \cref{sec:budget-scaling}, we establish principled guidelines for allocation, concluding that when our theoretical assumptions are met, 
one should prioritize increasing the number of annealing steps $T$ 
for error reduction when $T \ll \mathbb V(\mathcal A)$.
Then in \cref{sec:schedule-tuning}, we establish that the
true optimal annealing
schedule density as $T\to \infty$ depends 
on the mixing of the kernels,
differing from the previous schedule derived under perfect transitions.
In \cref{section:algorithm}, we introduce a new, kernel-aware method
that uses local stationarity
to adapt the schedule 
by approximating this true optimal schedule density.
This technique converges to an approximation of
the kernel-aware optimal schedule
as $T$ increases and thus
simultaneously removes the need to increase 
the number of particles (or kernel steps) for schedule tuning.
These optimizations are incorporated into
a novel adaptive variant of AIS
we call \emph{densely annealed importance sampling} (\cref{alg:dais}).
Finally, in \cref{sec:pit}, we demonstrate a way to run DAIS in a parallel-in-time
fashion, enabling the scaling of $T$ with parallel computing capacity.

\subsection{Allocating $N$ vs $T$ vs $M$}\label{sec:budget-scaling}
For any given problem, there are three primary ways of allocating
computational budget to increase the accuracy of AIS.
The conventional way is to run $N$ independent AIS replications
(particles), and average their estimators to obtain a lower variance estimator. Thanks to the unbiasedness of $\hat Z$ \citep{neal2001annealed},
this yields a consistent estimator as $N\to\infty$.
Another possible alternative is to increase the number of intermediate distributions,
i.e., annealing steps ($T$),
which reduces the gap between each subsequent distribution
along the trajectory.
As we showed in \cref{sec:main-results}, this
also yields a consistent estimator as $T\to\infty$.
Finally, one could also replace the single step kernel
$K_\beta$ at each annealing step with an $M$-step composition kernel
$K_\beta^{(M)}$, that produces less correlated samples
closer in distribution to $\tilde \gamma_\beta$.
However, AIS is not consistent if only $M\to\infty$,
since the variance of an estimator based on 
finitely many perfect samples is still non-zero.

Before considering how
the choice of $N$, $T$ and $M$
affects the error, we
discuss how it determines the computational cost in terms of
runtime.
In the standard implementation of AIS, $T$ and $M$ are sequential axes,
meaning that doubling either of them
increases the runtime by 2
(we show how to parallelize over $T$ in \cref{sec:pit}).
Particles, on the other hand, 
are \emph{embarrassingly parallel},
meaning they can be run independently and 
identically in parallel across different processors.
However, additional particles are free only
until saturation---once every processor 
has at least one particle,
doubling the number of particles also
doubles the runtime.
Assuming every processor is independent and identical,
we conduct our analysis in the case where we have a single
processor. Our budget allocation guidelines can then be replicated 
identically across each available processor.
On a single processor, we can use the cumulative number of kernel steps across particles and annealing steps
as a proxy for the expected runtime.
For $N$ particles each with a trajectory of $T$ annealing steps,
where each annealing step involves $M$ steps of a Markov kernel,
the cost measured in terms of total number of kernel steps is $NTM$.

We now investigate the best way to allocate 
a fixed budget $NTM = B$ across these three channels
so that the error is minimized.
The previous section discussed the effect of increase in $T$
on the error, and we now consider the effect of the
 other budget parameters relative to $T$.
We first consider $N$, which
is conventionally treated as the primary budget
axis of AIS, with $T$ and $M$ serving as auxiliary
axes for reducing the $N$ requirement.
This is due to several reasons.
First, increasing $N$ provides a provably 
consistent estimator, while analogous guarantees 
did not previously exist for $T$ (or $M$).
AIS is also interpretable as an importance sampling estimator
along an augmented state space \citep{neal2001annealed},
transferring intuitions from simple importance sampling
which solely relies on $N$.
Further, $N$ is also easily scalable 
using parallel hardware.

Let $\hat Z_{T, n}$ for $n=1,\dots, N$ be independent AIS particle estimators.
Since each of these is 
unbiased and independent,
the $N$-particle average 
\(
\bar Z_{T, N} = \frac{1}{N} \sum_{n=1}^N \hat Z_{T, n}
\), 
has variance (and MSE) decaying as
\(
\operatorname{Var}[\bar Z_{T, N}] = \frac{1}{N} \operatorname{Var}[\hat Z_{T, 1}].
\)
As shown in \cref{sec:main-results}, 
scaling $T$ yields a ${1}/{{T}}$ 
rate of decay in the MSE of $\log \hat Z$.
However, this log-scale MSE rate
is not directly comparable to the
$1/{N}$ rate in particles, which 
describes the MSE of $\hat Z$ instead.
To conduct an apples-to-apples comparison,
we use the central limit theorem (\cref{thm:clt}) as
a principled performance model.

By \cref{thm:clt}, for large enough $T$, each $\log \hat Z_{T, n}-\log Z$
is approximately normally distributed with variance ${\mathbb V(\mathcal A)}/{T}$.
Its exponentiation $\hat Z_{T,n}/Z$ is thus approximately log-normal.
By the unbiasedness of $\hat Z_{T,n}$ \citep{neal2001annealed}, it also has mean $1$.
Using the formula for a log-normal's variance, we have
\(
\operatorname{Var}\left[{\hat Z_{T,n}}/{Z}\right] \approx \exp({\mathbb V(\mathcal A)}/{T})-1.
\)
Since $\hat Z_{T,n}$s are unbiased and \iid, the relative error of $\bar Z_{T,N}$ is described by
\[
\operatorname{MSE}\left[{\bar Z_{T,N}}/{Z}\right] \approx \frac{\exp \left(\tfrac{\mathbb V(\mathcal A)}{T}\right)-1}{N}.\label{eq:saif}
\]
Assume that $T \ll \mathbb V(\mathcal A)$, while still being large enough for 
the CLT to approximately hold. 
Doubling $N$ leads to a $2$-fold reduction in the relative error.
On the other hand, if $T$ is doubled keeping $N$ fixed,
the MSE reduction factor is approximately
\(
\exp\left({\mathbb V(\mathcal A)}/{2T}\right).
\)
However, for sufficiently dense annealing, i.e., $T \gg \mathbb V(\mathcal A)$, 
$N$ and $T$ are equivalent, since
\(
\operatorname{MSE}\left[{\bar Z_{T,N}}/{Z}\right] \approx {\mathbb V(\mathcal A)}/{TN}.
\)
The same comparison can also be conducted in log-scale.
Using the Fenton--Wilkinson approximation \citep{Fenton1960TheSO}
along with the unbiasedness of $\bar Z_{T,N}$,
we approximately have
\[
\log \bar Z_{T,N} -\log Z \sim \mathcal N\left( -\frac{\sigma^2}{2}, \sigma^2\right), \quad \text{where } \sigma^2 = \log\left(\frac{\exp\left({\tfrac{\mathbb V(\mathcal A)}{T}}\right)-1}{N}+1\right).\label{eq:log-saif}
\]
For a single particle, this gives a bias of $-\mathbb V(\mathcal A)/(2T)$ for $\log \hat Z_T$.
For $T \gg \mathbb V(\mathcal A)$, $\sigma^2 \approx \mathbb V(\mathcal A)/(TN)$, which is again symmetric in $N$ and $T$.
For $N>1$ and $T \ll \mathbb V(\mathcal A)$, the approximation in \cref{eq:log-saif} may be inaccurate.

\begin{table}[t]
  \centering
  \caption{Contributions of path and kernel family to the 
  optimal schedule 
  annealing complexity of different problems.
    The squared path length $\Lambda^2 = (\int_0^1 \sqrt{\delta(\beta)}d\beta)^2$ 
    measures inefficiency of the path while
    the cumulative kernel family inefficiency
  $(\int_0^1 \sqrt{\tau(\beta)}d\beta)^2$, represents inefficiency of the kernel family.}
  \label{tab:complexity}
  \begin{tabular}{lrrr}
    \toprule
    problem & $\mathbb{V}(\ell^*)$ & $\Lambda^2 = (\int \sqrt{\delta})^2$ & $(\int \sqrt{\tau})^2$ \\
    \midrule
    eight schools & 88.2 & 16.5 & 5.74 \\
    bimodal4 & 134 & 9.46 & 38.1 \\
    Ising & 22680 & 2436 & 5.37 \\
    synthetic200 & 25380 & 131 & 123 \\
    funnel10 & 98300 & 58.4 & 1347 \\
    sonar & 122300 & 419 & 496 \\
    \bottomrule
  \end{tabular}
\end{table}

\cref{eq:saif} matches the form of the expressions derived by
\citet[Section~4]{neal2001annealed} and
\citet[Eq.~18]{syed2025optimizedannealedsequentialmonte}
under perfect transitions
and ELE models respectively.
This form naturally suggests that allocation of budget to $T$
has an asymmetric advantage
over $N$ until a certain threshold,
beyond which they are equivalent.
\citet[Section~5.3]{syed2025optimizedannealedsequentialmonte}
posits a cutoff of $\Theta(\Lambda^2)$ annealing steps
where $\Lambda= \int_0^1 \sqrt{\delta(\beta)}d\beta$,
while our analysis, accounting for imperfect mixing, suggests
$\Theta(\mathbb V(\mathcal A)) \sim (\int_0^1 \sqrt{\delta(\beta)\tau(\beta)}d\beta )^2$ instead (\cref{thm:optimal-schedule}).
Consideration of $\tau(\beta)$ leads to a
large disparity between these two complexity 
measures, observed empirically in \cref{tab:complexity}. 
Our analysis thus suggests that the advantage of $T$ over $N$ 
in error reduction persists until much higher values of $T$.
This strongly supports the case for 
preferential scaling of $T$ over $N$
in early rounds of round-based schemes (at least until $T \approx \mathbb V(\mathcal A)$), which 
\cite{syed2025optimizedannealedsequentialmonte} 
did not use in part because their adaptive scheme relied on large $N$ 
asymptotics. 

We next consider the effect of multiple kernel steps per 
annealing step, i.e., using a $M$-step composition
kernel $K_{\beta}^{(M)}$ instead
of $K_\beta$. 
One argument
in favour of setting $M>1$
is that this could help approximate the
perfect transitions/ELE model in order to get more predictable estimator
behaviour \citep{neal2001annealed,syed2025optimizedannealedsequentialmonte}. However, our analysis removes the need for this by describing
estimator behaviour under realistic, imperfect kernels.
Nevertheless, an $M$-step composition usually mixes faster
than a single-step kernel, and thus
has a lower kernel inefficiency $\tau(\beta)$ along the path.
Consequently, it will also have lower annealing complexity.
In fact, since $\mathbb V(\mathcal A)$
is an integral over stationary Markov chain asymptotic variances, we are 
able to exactly quantify the benefit of setting $M>1$.
This is done by transferring the
analysis of thinning done in the context of MCMC
\citep{geyer_practical} to AIS, suggesting that 
while multiple kernel steps do reduce annealing complexity via better mixing,
the reduction is less than the increase in computational cost.
Define $\mathbb V(K_{\beta})$ to be the annealing
complexity as a function of the kernel family, 
with the rest of the configuration
being fixed.

\begin{figure}[t]
    \centering
    \includegraphics[width=0.9\linewidth]{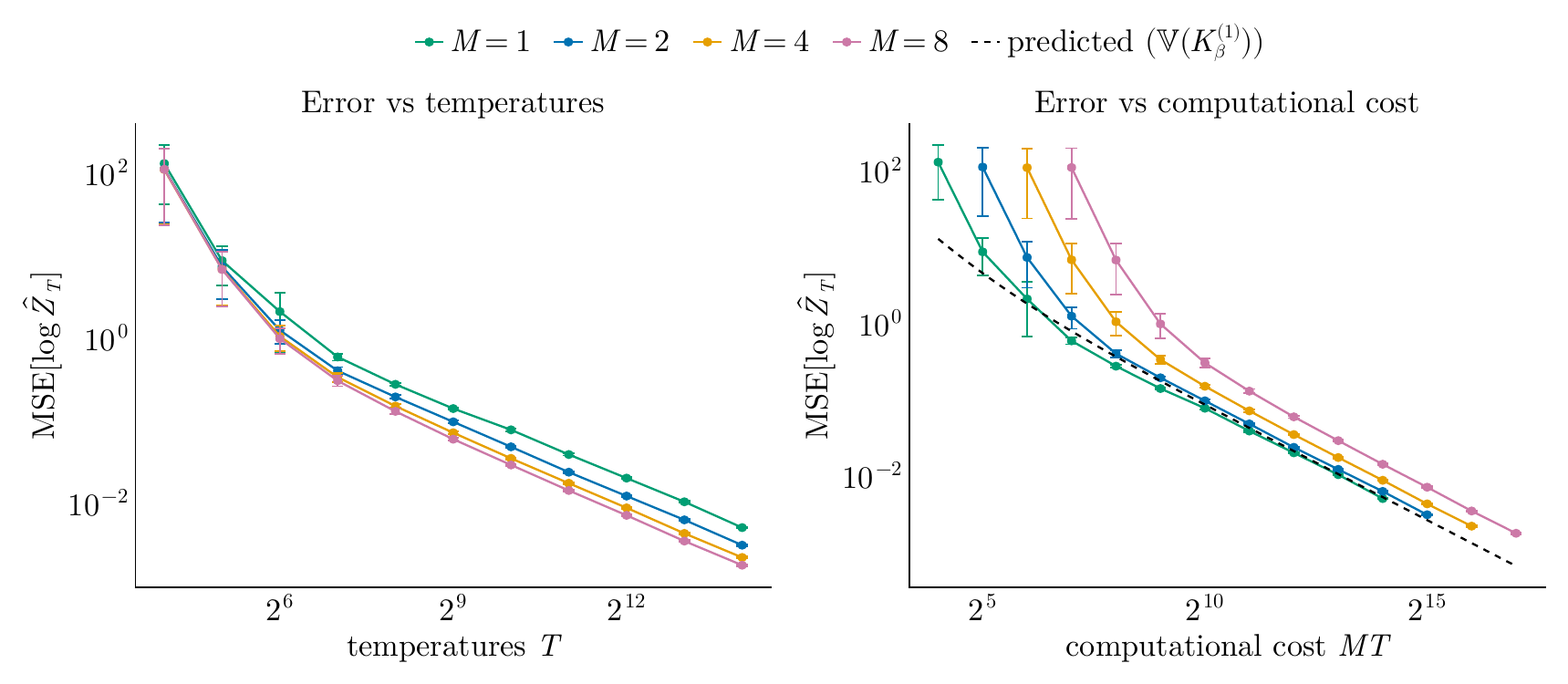}
    \caption{Thinning on the eight schools posterior:
    Empirical MSE of $\log \hat Z_T$ for $M$ kernel steps
    per annealing step, against the number of annealing steps $T$ (left) and the computational cost
    $MT$ (right). The dashed line is the predicted MSE for $M = 1$.
    For fixed $T$, increasing $M$ reduces the error,
    however for a fixed computational budget $MT$,
    $M=1$ is optimal.
    }
    \label{fig:thinning}
\end{figure}

\begin{restatable}[Suboptimality of thinning for AIS]{proposition}{propthinning}\label{prop:thinning}
    Let the annealing configuration be $V$-regular (\cref{cond:v-reg}). 
    Let $M>1$ and let $\delta(\beta)>0$ for all $\beta \in [0,1]$. For a reversible, irreducible kernel family $K_{\beta}$, where $K_{\beta}^{(M)}$ is the kernel family consisting of
    $M$-step compositions of $K_\beta$ and $0<\mathbb V(K_{\beta})<\infty$,
     $$
        \frac{1}{M}\mathbb V(K_{\beta}) < \mathbb V\left(K_{\beta}^{(M)}\right).
     $$
\end{restatable}
For fixed budget $B = MT$,
\(\frac{1}{B}\mathbb V(K_{\beta}) < \frac{1}{T}\mathbb V\left(K_{\beta}^{(M)}\right)\), i.e., allocating the entire budget to annealing steps
asymptotically achieves lower 
error than splitting it between annealing steps and additional kernel steps.
This suboptimality of thinning was previously
hypothesised in \citet[Section~4]{neal2001annealed},
and we empirically verify it in \cref{fig:thinning}.
We thus conclude that for targets that are
difficult ($\mathbb V(\mathcal A) \gg 1$)
yet reasonably well-behaved (CLT threshold $\ll \mathbb V(\mathcal A)$),
the serial computational budget of AIS should be channelled towards $T$ in order to minimize the error.
However, we note that there 
are other considerations that may support using
$N>1$ or $M>1$ in some cases.
One is uncertainty quantification: with $N>1$, the standard error can be estimated from
the suitably scaled sample standard deviation of the estimators, while with a single particle, $M>1$ can be used
to improve the AR(1) approximation of $\mathbb V(\mathcal A)$ (\cref{section:algorithm}).
Moreover, for extremely slow mixing targets,
the threshold for the CLT to kick in might
be extremely high, which may render our analysis inapplicable.
\subsection{The true optimal schedule for dense annealing}\label{sec:schedule-tuning}

The performance gains of annealing 
are well known to be
strongly contingent on the quality of the
annealing schedule \citep{gelman_simulating_1998, grosse}.
Ideally, sampling effort is allocated
to regions of the path in proportion to the estimation difficulty,
measured by the local divergence
$\delta(\beta)$ 
under perfect transitions or ELE
\citep{syed2025optimizedannealedsequentialmonte}.
Our analysis instead suggests the local asymptotic variance
$\delta(\beta)\tau(\beta)$
as a better measure
of local difficulty
that also captures
the contribution of imperfect kernel mixing.
We thus recover kernel-aware budget allocation
as a feature of the asymptotically optimal schedule 
density minimizing the annealing complexity
for a given path and kernel family.
We define $\mathbb V(\ell)$ to be the annealing
complexity as a function of the schedule density, 
keeping the other elements of the configuration
fixed. 

\begin{table}[t]
  \centering
  \caption{Ratio of annealing complexity of candidate schedule densities
  to optimal schedule density $\ell^* \propto \sqrt{\delta\tau}$ (\cref{thm:optimal-schedule}).
  We consider uniform
  ($\ell_u=1$),
   divergence-based ($\ell_\delta \propto \sqrt{\delta}$) and 
   AR(1) ($\ell_\rho \propto \sqrt{\delta(1+\rho)/(1-\rho)}$)
   candidates.
   All schedule densities are computed from MCMC estimates of $\delta, \tau, \rho$, and the ratio is computed as $1+\chi^2(\ell^* \| \hat \ell)$ (\cref{thm:optimal-schedule}).
  }
  \label{tab:suboptimality}
  \begin{tabular}{lrrr}
    \toprule
    problem & $\mathbb{V}(\ell_u)/\mathbb{V}(\ell^*)$ & $\mathbb{V}(\ell_{\delta})/\mathbb{V}(\ell^*)$ & $\mathbb{V}(\ell_{\rho})/\mathbb{V}(\ell^*)$ \\
    \midrule
    eight schools & 5.12 & 1.74 & 1.07 \\
    bimodal4 & 1.03 & 1.72 & 1.33 \\
    Ising & 5.96 & 3.36 & 1.74 \\
    synthetic200 & 2.92 & 1.06 & 1.00 \\
    funnel10 & 17.6 & 5.46 & 1.30 \\
    sonar & 5.06 & 1.11 & 1.03 \\
    \bottomrule
  \end{tabular}
\end{table}

\begin{restatable}[Optimal schedule density]{theorem}{thmoptimal}\label{thm:optimal-schedule}
    Fix a path and kernel family. The schedule density minimizing the annealing complexity $\mathbb V(\ell)$ is
    $$\ell^*(\beta)\propto \sqrt{\delta(\beta)\tau(\beta)},$$ with 
     corresponding optimal complexity $\mathbb{V}(\ell^*) =  \left(\int \sqrt{\delta(\beta)\tau(\beta)} d\beta\right)^2$. 
     Further, for any given schedule density $\hat\ell$,
    $$\mathbb{V}(\hat \ell) = \mathbb{V}(\ell^*) \cdot \Big(1 + \chi^2(\ell^* \| \hat\ell)\Big).$$
\end{restatable}

Under perfect transitions, i.e., $\tau(\beta) = 1$, 
a purely divergence-based schedule density proportional to 
$\sqrt{\delta(\beta)}$ is optimal. 
However, this approach is suboptimal whenever
$\tau(\beta)$ is non-uniform across the path,
making the shape of $\delta\tau$ differ from that of $\delta$.
\cref{tab:suboptimality} contains estimated suboptimality factors 
for the divergence-based schedule generator
for some problems.
For complex targets, e.g., funnel10 (\cref{fig:curves-bench-funnel10}), 
autocorrelation times near $\beta = 1$ may be
far greater than near $\beta = 0$, and a suboptimal schedule
that does not account for kernel inefficiency 
could inflate the required budget arbitrarily.

\subsection{Algorithm}\label{section:algorithm}

\begin{algorithm}[t]
    \caption{Schedule tuning (TuneSchedule)} \label{alg:tune-schedule}
    \begin{algorithmic}
        \Require bin accumulators $\{(\bar\beta_b, m_b, p_b, q_b, c_b, n_b)\}_{b=1}^B$
        \State $\mathcal L_0 \gets 0$
        \For{$b = 1, \dots, B$}
        \State $(\bar\beta_b, m_b, p_b, q_b, c_b) \gets (\bar\beta_b, m_b, p_b, q_b, c_b)/n_b$ \Comment{divide by bin count to get average} 
        \State $\hat \delta_b \gets ( q_b - m_b^2)$ \Comment{estimate of $\delta(\bar\beta_b)$; drop bin $b$ if $0$}
        \If{$n_b<16$} \Comment{insufficient samples in bin}
        \State  $\hat \rho_{b} \gets 0$
        \Else
        \State $\hat \rho_{b} \gets \frac{ c_b -  m_b\cdot p_b}{ q_b -  m_b^2}$ \Comment{lag-1 autocorrelation}
        \State $\hat \rho_{b} \gets -0.99 \vee ( 0.999 \wedge \hat \rho_{b})$ \Comment{clamp for numerical stability}
        \EndIf
        \State $\hat \tau_b \gets \frac{1+ \hat \rho_{b}}{1-\hat \rho_{b}}$ \Comment{AR(1) approximation of IACT}
        \State $\hat \delta_0 \gets \hat\delta_1, \hat \tau_0 \gets \hat \tau_1, \bar \beta_0\gets 0$ 
        \State $\mathcal L_b \gets \mathcal L_{b-1} + \frac{1}{2}\left(\bar \beta_{b} -\bar \beta_{b-1}\right)\left({\sqrt{\hat \delta_{b-1}\hat \tau_{b-1}} + \sqrt{\hat \delta_{b}\hat \tau_b}}\right)$  \Comment{estimate of $\int_0^{\bar\beta_b}\! \sqrt{\delta\tau_\rho}\,d\beta$}
        \EndFor
        \State $\mathcal L_{B+1} \gets \mathcal L_B + (1-\bar\beta_B)\sqrt{\hat\delta_B\hat\tau_B}$ \Comment{extend last bin to $\beta=1$}
        
        \State $\hat \varphi \gets \operatorname{MonotoneSpline}\{ (0,0), ( \tfrac{\mathcal L_1}{\mathcal L_{B+1}}, \bar\beta_{1}), \dots, ( \tfrac{\mathcal L_{B}}{\mathcal L_{B+1}}, \bar \beta_{B} ), (1, 1)  \} $ \Comment{fit spline on inverse, \cref{eq:schedgen}}
        \State \Return $\hat \varphi$
    \end{algorithmic}
\end{algorithm}

\begin{algorithm}[t]
    \caption{One round of DAIS (DAISRound)} \label{alg:one-round-dais}
    \begin{algorithmic}[1]
        \Require $\pi, \eta, K_{\beta}, \varphi$,
        number of annealing steps $T$, 
        bin width $w$
        
        \State $B \gets \lfloor T / w \rfloor$\Comment{number of bins}

        \State Sample $Y_{0} \sim \eta$, $s_{\text{prev}}\gets \log \frac{\pi}{\eta}(Y_0)$, $\log \hat Z_{0} \gets 0$ \Comment{initialize}
        \State $(\bar \beta_b, m_b, q_b, p_b, c_b, n_b)\gets 0$ for $b = 1,\dots, B$
        
        \For{$t = 1, \dots, T$}
        \State $\beta_t \gets \varphi(\tfrac{t}{T})$
        \State Sample $Y_{t}|Y_{t-1} \sim K_{\beta_t}(Y_{t-1}, \cdot)$
        \State $\log \hat Z_{t} \gets  \log \hat Z_{t-1} +  (\beta_t- \beta_{t-1})s_{\text{prev}}$

        \State $s\gets \log \tfrac {\pi}{\eta}(Y_{t})$
        \State $b \gets \lceil tB/T \rceil$ \Comment{bin index}
        \State $(\bar\beta_b, m_{b}, p_b,  q_{b}, c_{b}, n_b) \gets \left(\bar\beta_b+\beta_t,\, m_{b} + s, \, p_b + s_{\text{prev}}, \,  q_{b} + s^2, \,
        c_{b} + s \cdot s_{\text{prev}}, n_b +1\right) $ \label{step:moments}
        
        \State $s_{\text{prev}} \gets s$
        \EndFor

        \State $\hat \varphi \gets \operatorname{TuneSchedule}(\{(\bar\beta_b, m_b, p_b, q_b, c_b, n_b)\}_{b=1}^B)$

        \State \Return $\log \hat Z_{T}, \hat \varphi$
    \end{algorithmic}
\end{algorithm}

\begin{algorithm}[t]
    \caption{Densely annealed importance sampling} \label{alg:dais}
    \begin{algorithmic}
        \Require $
        \{\pi, \eta, K_{\beta} \}$, number of rounds $I$,
        initial budget $T_1$ (default $T_1 =64$),
        bin width exponent $0<a<1$ (default $a=\tfrac{1}{2}$).

        \State $\varphi_{1} \gets (u \mapsto  u)$
        \For{$i = 1, \dots, I$}
        \State $\log \hat Z_{i}, \varphi_{i+1} \gets \operatorname{DAISRound}(\pi, \eta, K_{\beta}, \varphi_i$,
        $T_i$, $\lfloor T_i^a \rceil$) \Comment{$\lfloor \cdot \rceil$: round to nearest integer}
        \State $T_{i+1} \gets 2 \cdot T_{i}$ \Comment{Double number of annealing steps}
        \EndFor
        
        \State \Return $\log \hat Z_I$
    \end{algorithmic}
\end{algorithm}

Our algorithm (\cref{alg:dais}) combines the insights from
\cref{sec:budget-scaling} and \cref{sec:schedule-tuning}, 
allocating serial budget to $T$
as well as implementing kernel-aware schedule tuning.
Fixing the path to be geometric for simplicity,
we run single-particle AIS
with a round-based
scheme adopted from \cite{syed2025optimizedannealedsequentialmonte}.
In accordance with \cref{sec:budget-scaling},
we only double $T$ every round
instead of increasing both $N$ and $T$ as
recommended in \cite{syed2025optimizedannealedsequentialmonte}.

The true optimal schedule (\cref{thm:optimal-schedule})
requires estimating the full IACT via the asymptotic variance,
which is expensive in terms of memory and compute.
We thus use an AR(1) approximation instead,
$\tau_\rho(\beta) = \tfrac{1+\rho(\beta)}{1-\rho(\beta)}$,
where $\rho(\beta)= \operatorname{Corr}[S(X_{\beta, 0}), S(X_{\beta, 1})]$ is the one-step autocorrelation,
and approximate the optimal schedule density 
$\ell^*(\beta) \propto \sqrt{ \delta(\beta) \tau(\beta)}$ with
$\ell_\rho(\beta) \propto \sqrt{ \delta(\beta) \tau_\rho(\beta)}$.
The near-optimality of this AR(1) schedule density
and its advantage over divergence-based tuning
is illustrated by \cref{tab:suboptimality},
which measures the asymptotic variance ratio relative to
the optimal schedule density.
One-step autocorrelation-based tuning was
previously also explored in the context of
simulated tempering in \cite{biron-lattesAutomaticRegenerativeSimulation2024}.

A naive approach to estimating the autocorrelation would require the use
of multiple kernel steps at every annealing step, i.e., $M>1$,
in order to estimate the first, second and one-step cross moments 
$\mathbb E[S_\beta(X_\beta)]$, $\mathbb E[S_\beta(X_\beta)^2]$
and $\mathbb E[S_\beta(X_{\beta,0}) S_\beta(X_{\beta,1})]$ respectively using 
sample moments.
However, refining estimates would require an increasing $M$,
which we established in \cref{sec:budget-scaling} is suboptimal error-wise.
We circumvent this using local stationarity, which
entails the convergence of segments of the annealed process
to the corresponding stationary chain.
Thus, instead of setting $M \gg 1$ to simulate samples from 
the stationary chains,
we can directly use AIS samples within a local stationarity window
around the annealing parameter $\beta$
to estimate $\mathbb E[S_\beta(X_\beta)]$, $\mathbb E[S_\beta(X_\beta)^2]$
and $\mathbb E[S_\beta(X_{\beta,0}) S_\beta(X_{\beta,1})]$.
Specifically, we split the trajectory into $B$ bins. After dividing by the bin count $n_b$,
the accumulators $m_b$, $q_b$ and $c_b$ in \cref{alg:one-round-dais,alg:tune-schedule} estimate
these three expectations at the average annealing parameter $\bar\beta_b$ of bin $b$,
while $p_b$ is the lagged counterpart of $m_b$.
The procedure to transform these moment estimates
into the schedule generator corresponding to $\ell_\rho$
is specified in \cref{alg:tune-schedule}.
The local stationarity window-based estimation method
we use above is shown to be consistent 
for general stationary chain functionals $\theta(\beta) = f\left( X_{\beta, 0}, X_{\beta, 1}, \dots\right)$ as 
$T\to\infty$ in \cref{thm:ls-consistency} (\cref{app:methods}).
In \cref{thm:local-stat},
we proved the existence of polynomial-in-$T$
local stationarity windows 
under \crefrange{cond:v-reg}{cond:geom-erg}.
While using windows of width
$o(T^{1/3})$ would guarantee
consistent estimates under these conditions, 
we find bins of width $\Theta(T^{1/2})$ work better in practice
for schedule estimation.

In addition to accounting for kernel inefficiency,
our local stationarity-based schedule tuning method 
is also essential for implementing the budget scaling guidelines
of \cref{sec:budget-scaling}.
Since existing tuning methods \citep{syed2025optimizedannealedsequentialmonte, 
zhou_towards_2015} depend on cross-particle averages
to estimate $\delta(\beta)$ or related quantities,
they may fail to converge to a stable schedule
if the number of particles is insufficient,
making a purely $T$-scaling approach infeasible.
In contrast to such methods,
our method pools information
from samples along the annealing process,
and is thus consistent in $T$.
This allows us to tune the schedule well
with any given number of particles---even one---allowing
us to focus the entire serial computational budget on $T$.
Since local stationarity window estimators are consistent for general functionals, 
they could also be used 
to tune the kernels to achieve the optimal acceptance rate as in MCMC 
\citep{robertsWeakConvergenceOptimal1997, robertsOptimalScalingVarious2001}, and to tune the reference
by estimating target moments for minimizing the forward KL
\citep{surjanovic2023paralleltemperingvariationalreference}.

\cref{alg:dais} presents the pseudocode for 
a single-particle version of our algorithm.
It is simple to extend this to the multiple-particle
setting by averaging the estimators 
and moment accumulators.
The algorithm's time complexity is $O(T)$ kernel steps.
Let $c_E$ denote the memory required to store a single particle, i.e., a state $x \in E$.
The memory complexity is $O(c_E + T^{1/2})$, which remains the same with multiple particles
if they are simulated sequentially \citep[Section~6.1.2]{syed2025optimizedannealedsequentialmonte}.

\subsection{Parallel-in-time DAIS}\label{sec:pit}
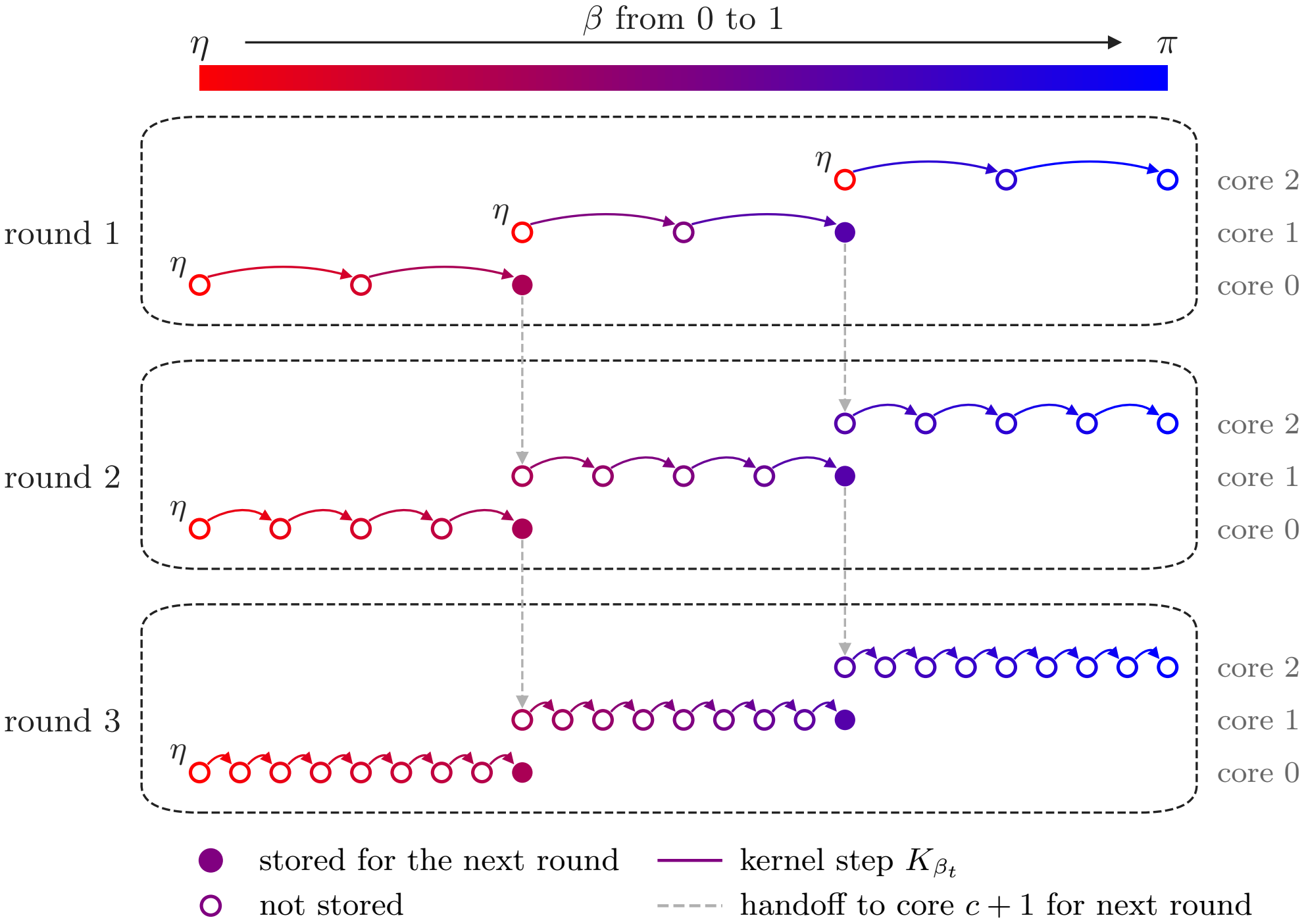
\begin{figure}[t]
    \centering
    \resizebox{0.9\linewidth}{!}{\begin{tikzpicture}[x=258.25bp, y=1bp, line width=0.6bp,
    kernelstep/.style={-{Triangle[length=3.2bp, width=3bp]}},
    handoff/.style={handoffgrey, dash pattern=on 2.22bp off 0.96bp},
    lab/.style={ink, inner sep=0pt, font=\small}]
  \definecolor{ink}{HTML}{222222}
  \definecolor{handoffgrey}{HTML}{B0B0B0}
  \definecolor{coregrey}{HTML}{666666}
  \def\ncores{3}
  \def\rowsep{14.05}       %
  \def\roundsep{65.06}     %
  \def\offset{2.156bp}     %
  \def\cx{0.02} \def\cy{2.444}

  \shade[left color=red, right color=blue] (0,16.8) rectangle (1,23.52);
  \node[lab, anchor=base, font=\normalsize] at (0,26.8) {$\eta$};
  \node[lab, anchor=base, font=\normalsize] at (1,26.8) {$\pi$};
  \draw[ink, -{Triangle[length=3.8bp, width=3.6bp]}] (0.047,29.63) -- (0.953,29.63);
  \node[lab, anchor=south] at (0.5,31.16) {$\beta$ from 0 to 1};

  \foreach \T [count=\i] in {2,4,8} {  %
    \pgfmathsetmacro{\ytop}{-(\i-1)*\roundsep}
    \pgfmathsetmacro{\yb}{\ytop-45.82} \pgfmathsetmacro{\yt}{\ytop+9.77}
    \draw[ink, dash pattern=on 2.22bp off 0.96bp]
      (0,\yb) -- (0.97,\yb) .. controls (1.03-\cx,\yb) and (1.03,\yb+\cy) .. (1.03,\yb+3*\cy)
      -- (1.03,\yt-3*\cy) .. controls (1.03,\yt-\cy) and (1.03-\cx,\yt) .. (0.97,\yt)
      -- (0,\yt) .. controls (-0.06+\cx,\yt) and (-0.06,\yt-\cy) .. (-0.06,\yt-3*\cy)
      -- (-0.06,\yb+3*\cy) .. controls (-0.06,\yb+\cy) and (-0.06+\cx,\yb) .. (0,\yb) -- cycle;
    \node[lab, anchor=east] at (-0.08,\ytop-1.5*\rowsep) {round \i};
    \foreach \c in {0,1,2} {
      \pgfmathsetmacro{\y}{\ytop-(\ncores-\c-0.5)*\rowsep}
      \node[lab, anchor=west, coregrey, font=\footnotesize] at (1.05,\y) {core \c};
      \pgfmathsetmacro{\start}{\c/\ncores}
      \pgfmathtruncatemacro{\fresh}{(\i==1) || (\c==0)}
      \ifnum\fresh=1
        \node[lab, anchor=south east, scale=0.944] at (\start-0.012,\y+1.83) {$\eta$};
      \else
        \draw[handoff, -{Triangle[length=3.5bp, width=3.3bp]}]
          (\start,\y+\roundsep-\rowsep-3) -- (\start,\y+3);
      \fi
      \foreach \t in {1,...,\T} {
        \pgfmathsetmacro{\xa}{(\c+(\t-1)/\T)/\ncores}
        \pgfmathsetmacro{\xb}{(\c+\t/\T)/\ncores}
        \pgfmathsetmacro{\redpct}{100*(1-\xb)}
        \pgfmathsetmacro{\w}{258.25*(\xb-\xa)-4.312}
        \pgfmathsetmacro{\lift}{2/3*min(0.6*\w,5.165)}
        \draw[kernelstep, red!\redpct!blue]
          ([shift={(\offset,\offset)}]\xa,\y)
          .. controls +(\w/3*1bp,\lift*1bp) and +(-\w/3*1bp,\lift*1bp) ..
          ([shift={(-\offset,\offset)}]\xb,\y);
      }
      \foreach \t in {0,...,\T} {
        \pgfmathsetmacro{\x}{(\c+\t/\T)/\ncores}
        \pgfmathsetmacro{\redpct}{100*(1-\x)}
        \ifnum\t=0 \ifnum\fresh=1 \def\redpct{100}\fi\fi
        \pgfmathtruncatemacro{\stored}{(\t==\T) && (\c<\ncores-1)}
        \ifnum\stored=1
          \fill[red!\redpct!blue] (\x,\y) circle (2.74bp);
        \else
          \draw[red!\redpct!blue, fill=white, line width=0.9bp] (\x,\y) circle (2.45bp);
        \fi
      }
    }
  }

  \begin{scope}[every node/.style={inner sep=0pt, anchor=base west, scale=0.944, font=\small}]
    \fill[red!50!blue] (0.0115,-188.7) circle (3.25bp);
    \node at (0.0605,-191.2) {stored for the next round};
    \draw[red!50!blue, line width=0.9bp] (0.0115,-200.8) circle (2.5bp);
    \node at (0.0605,-203.3) {not stored};
    \draw[red!50!blue, line width=0.8bp] (0.473,-188.7) -- (0.540,-188.7);
    \node at (0.557,-191.2) {kernel step $K_{\beta_t}$};
    \draw[handoffgrey, line width=0.8bp, dash pattern=on 2.96bp off 1.28bp] (0.473,-200.8) -- (0.540,-200.8);
    \node at (0.557,-203.3) {handoff to core $c+1$ for next round};
  \end{scope}
\end{tikzpicture}%
}
    \caption{Schematic of the execution of parallel-in-time DAIS (\cref{alg:pit-dais}). For simplicity we use the uniform schedule generator, $\varphi = (u \mapsto u)$. The visualization shows $C = 3$ cores with an initial per-core budget of $T_1 = 2$, doubling at each round. Vertical dashed grey arrows represent the final state $Y_T$ returned by core $c$ (\cref{alg:dais-segment}) being passed to warm start core $c+1$ in the next round. Red circles labelled $\eta$ are fresh draws from the reference. The $M$ warm-up steps applied before each warm-started segment are not shown.}
    \label{fig:pit-chunk}
\end{figure}

In this subsection we demonstrate 
the parallelizability of densely annealed importance
sampling, with multiple processors
sampling over contiguous intervals of the annealing path in parallel.
We use the telescoping property of
log normalizing constant ratios:
for a sequence of 
unnormalized distributions $\gamma^{(c)}$
with $Z_c =\int \gamma^{(c)}(x)dx$,
where $\gamma^{(0)}=\eta$
and $\gamma^{(C)}=\pi$,
\[
\log Z = \sum_{c=0}^{C-1} \log(Z_{c+1}/Z_c).
\]
We set $\gamma^{(c)} = \gamma_{\beta^{(c)}}$
where $\beta^{(c)}= c/C$ to divide the path
into $C$ segments (for simplicity, we describe the case of a non-adaptive, uniform schedule).
We would be able to trivially
run AIS in parallel over 
each segment,
i.e., between $\gamma^{(c)}$ and $\gamma^{(c+1)}$,
if we had exact samples from each
$\gamma^{(c)}$, $c=0,\dots, C-1$.
Since we do not have access to exact 
samples from $\gamma^{(c)}$,
we instead initialize at 
an approximate sample $Y_{t}^{(T)}$
from the annealed process of the previous round
where $t/T \approx \beta^{(c)}$.
The distribution of this approximate initial sample
approaches $\gamma^{(c)}$ as $T\to\infty$,
by local stationarity.
We can additionally apply the kernel $K_{\beta^{(c)}}$ to 
make the initial approximation closer to $\gamma^{(c)}$.
Parallel-in-time DAIS (PIT-DAIS) is illustrated in
\cref{alg:pit-dais},
and a visual schematic is presented in \cref{fig:pit-chunk},
both using non-adaptive schedules for simplicity.

\begin{algorithm}[t]
    \caption{Parallel-in-time DAIS segment (DAIS-Segment)}\label{alg:dais-segment}
    \begin{algorithmic}
        \Require  
        Annealing configuration        
        $\mathcal A= \{\pi, \eta, K_{\beta}, \gamma_\beta, \varphi\}$,
        core index $c$, number of cores $C$,
        initial sample $Y_{0}$ (not necessarily
        from $\gamma^{(c)}$),
        number of annealing steps per core $T$
    
        \State $\log\tilde Z_{c} \gets 0$, $\beta_0 \gets \varphi(c/C)$
        \For{$t = 1, \dots, T$}
        \State $\beta_t \gets \varphi\left(\tfrac{c+ t/T}{C}\right)$ 
        \Comment{core $c$ covers $[\varphi(c/C), \varphi((c+1)/C)]$}

        \State Sample $Y_{t}|Y_{t-1} \sim K_{\beta_t}(Y_{t-1}, \cdot)$
        \State $\log \tilde Z_{c} \gets \log \tilde Z_{c} + 
        \log \frac
        {\gamma_{\beta_{t}}}{\gamma_{\beta_{t-1}}}(Y_{t-1})$
        \EndFor
        
        \State \Return $\log \tilde Z_{c}$, $Y_T$
        \Comment{approximate sample for initialising a segment in the next round}
    \end{algorithmic}
\end{algorithm}

\begin{algorithm}[t]
    \caption{Parallel-in-time DAIS (PIT-DAIS)}\label{alg:pit-dais}
    \begin{algorithmic}
        \Require 
        Annealing configuration        
        $\mathcal A= \{\pi, \eta, K_{\beta}, \gamma_\beta, \varphi\}$,
        number of cores $C$,
        number of rounds $I$,
        initial number of annealing steps per core
        $T_1$,
        warmup budget $M$.

        \For{$i=1, \dots, I$}
            \ParFor{$c = 0, \dots, C-1$}
            \If{$c=0$ \textbf{or} $i=1$}
            \State $Y_{c,i} \sim \eta$
            \Else
                \State $Y_{c,i} \sim K_{\varphi(c/C)}^{(M)}(Y_{c,i}, \cdot)$ \Comment{move sample closer to segment's initial distribution}
            \EndIf
            \State 
            $\log \tilde Z_{c, i}, Y_{c+1, i+1} \gets \operatorname{DAIS-Segment}(\mathcal A, c, C, Y_{c, i}, T_i)$
            \EndParFor
        \State $\log \hat Z_{i} 
        \gets \sum_{c=0}^{C-1} \log \tilde Z_{c,i}$\Comment{parallel sum, depth $O(\log C)$}
        \State $T_{i+1}\gets 2 T_i$ \Comment{double budget}
        \EndFor
        \State \Return $\log \hat Z_{I}$
    \end{algorithmic}
\end{algorithm}

The high-level organization of PIT-DAIS is reminiscent of the parareal algorithm
\citep{lionsResolutionDEDPPar2001}, developed in the numerical analysis literature to 
conduct parallel-in-time simulation of
differential equations. 
Our technique relies on the insensitivity of 
AIS to the starting point, since the Markov chain
forgets it as $T\to \infty$.
As \citet{whiteley2012sequential} shows,
general SMC samplers are also insensitive to 
initialization.
Thus, our roundwise warm-starting technique  
to obtain parallelism-in-time can be easily
extended to the general SMC sampler case by maintaining
multiple particles and conducting resampling.

\section{Experiments}\label{sec:exp}
Details regarding the implementation of experiments
can be found in \cref{sec:details}.

\subsection{Benchmark of adaptive AIS schemes}
\begin{table}[t]
  \centering
  \caption{Characteristics of simulation targets. 
  Problem dimension $d$, 
  kernel family, ground truth value of $\log Z$ ($\pm$ SE if estimated instead of analytical), and annealing complexity of the optimal schedule (\cref{thm:optimal-schedule}), to 3 significant figures.}
  \label{tab:ground-truth}
  \begin{tabular}{lrlrr}
    \toprule
    problem & $d$ & kernel & $\log Z$ & $\mathbb{V}(\ell^*)$ \\
    \midrule
    eight schools & 10 & slice & $7.9503 \pm 0.0001$ & $8.82 \times 10^{1}$ \\
    bimodal4 & 1 & RWMH & $0$ & $1.34 \times 10^{2}$ \\
    Ising & 4096 & heat-bath & $969.5414$ & $2.27 \times 10^{4}$ \\
    synthetic200 & 201 & hit-and-run & $-34.89 \pm 0.01$ & $2.54 \times 10^{4}$ \\
    funnel10 & 10 & RWMH & $0$ & $9.83 \times 10^{4}$ \\
    sonar & 61 & hit-and-run & $-125.46 \pm 0.02$ & $1.22 \times 10^{5}$ \\
    \bottomrule
  \end{tabular}
\end{table}

We first demonstrate the efficiency of our proposed
algorithm (\cref{alg:dais}) by comparing it to 
AIS variants of the
state-of-the-art adaptive SMC methods proposed by
\cite{zhou_towards_2015} (referred to as ZJA)
and \cite{syed2025optimizedannealedsequentialmonte} (OAIS).
In order to separately examine
the benefits of pure $T$-scaling (\cref{sec:budget-scaling})
and schedule tuning (\cref{sec:schedule-tuning}), 
we run two variants of our algorithm,
with and without schedule tuning.
We use the same annealing configurations
across all these methods, and they differ only
in their respective budget scaling
and schedule adaptation strategies.
OAIS scales both $N$ and $T$ by $\sqrt 2$ every round, which we implement equivalently by instead alternating between doubling $N$ and $T$ 
every round.
Our implementation of ZJA alternates between doubling $N$ and
dividing the local incremental divergence 
threshold by 4
(effectively doubling $T$).
Both adaptation schemes use cross-particle 
averages to estimate the local divergence-based schedule.
The selected problems include
both analytical targets
and Bayesian posterior distributions
taken from existing benchmarks \citep{magnusson2024posteriordbtestingbenchmarkingdeveloping, blang}.
\cref{tab:ground-truth} summarizes the ground truth characteristics
of these, including dimension, kernel used, ground truth
value of $\log Z$ and annealing complexity.
The final adaptive algorithm (\cref{alg:dais}) demonstrates large gains on several hard problems.
On the sonar ($\mathbb V(\ell^*) = 1.2 \times 10^5$, \cref{fig:adaptive-sonar}),
synthetic200 ($\mathbb V(\ell^*) = 2.5 \times 10^4$, \cref{fig:adaptive-synthetic200})
and Ising ($\mathbb V(\ell^*) = 2.3 \times 10^4$, \cref{fig:adaptive-ising})
targets, it demonstrates orders-of-magnitude
reduction in MSE (up to $263\times$) relative to existing methods.

\subsection{Gains from pure $T$-scaling}
\begin{figure}[p]
    \centering
    \includegraphics[width=0.8\linewidth]{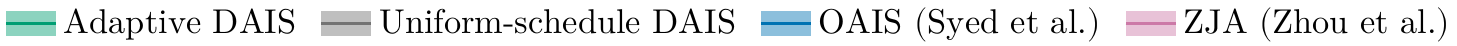}\\[0.5em]
    \begin{subfigure}[t]{0.49\linewidth}
        \centering
        \includegraphics[width=\linewidth]{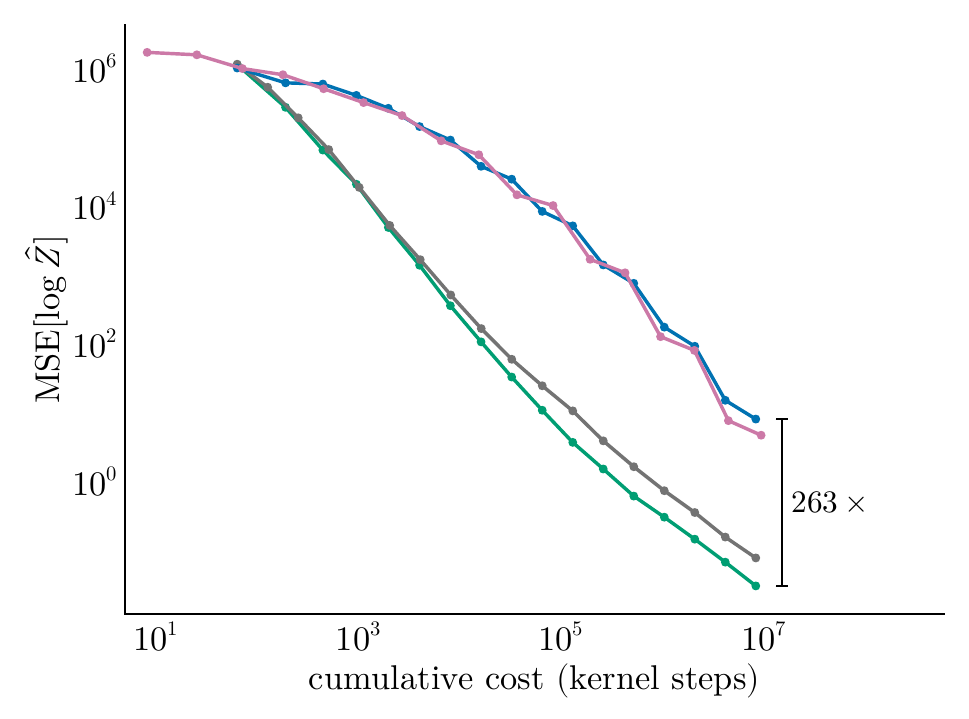}
        \caption{sonar}
        \label{fig:adaptive-sonar}
    \end{subfigure}\hfill
    \begin{subfigure}[t]{0.49\linewidth}
        \centering
        \includegraphics[width=\linewidth]{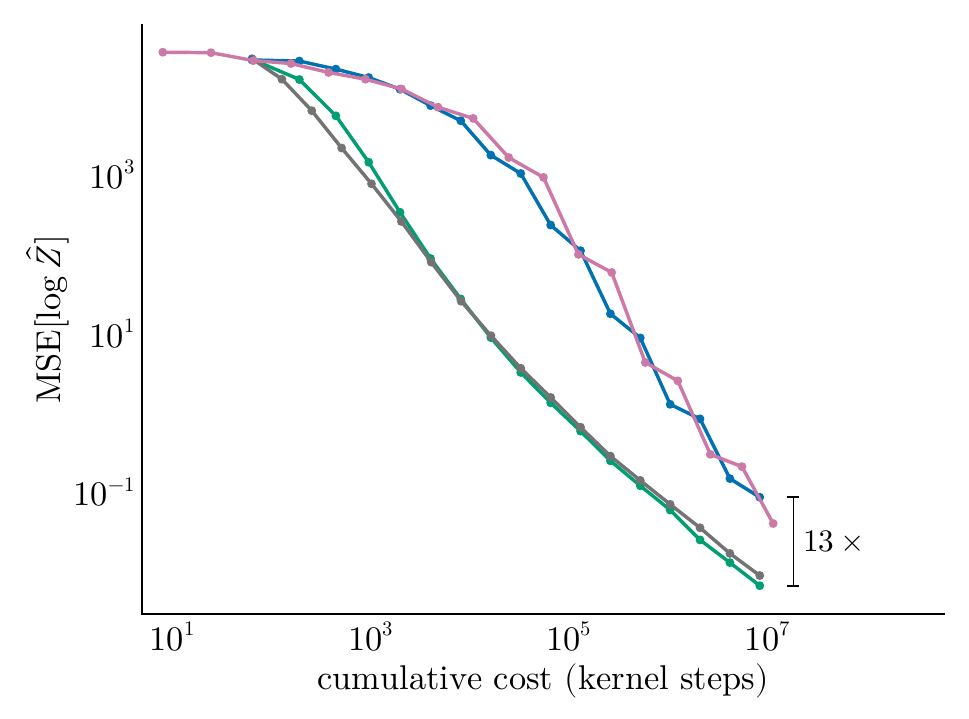}
        \caption{synthetic200}
        \label{fig:adaptive-synthetic200}
    \end{subfigure}\\[0.5em]
    \begin{subfigure}[t]{0.49\linewidth}
        \centering
        \includegraphics[width=\linewidth]{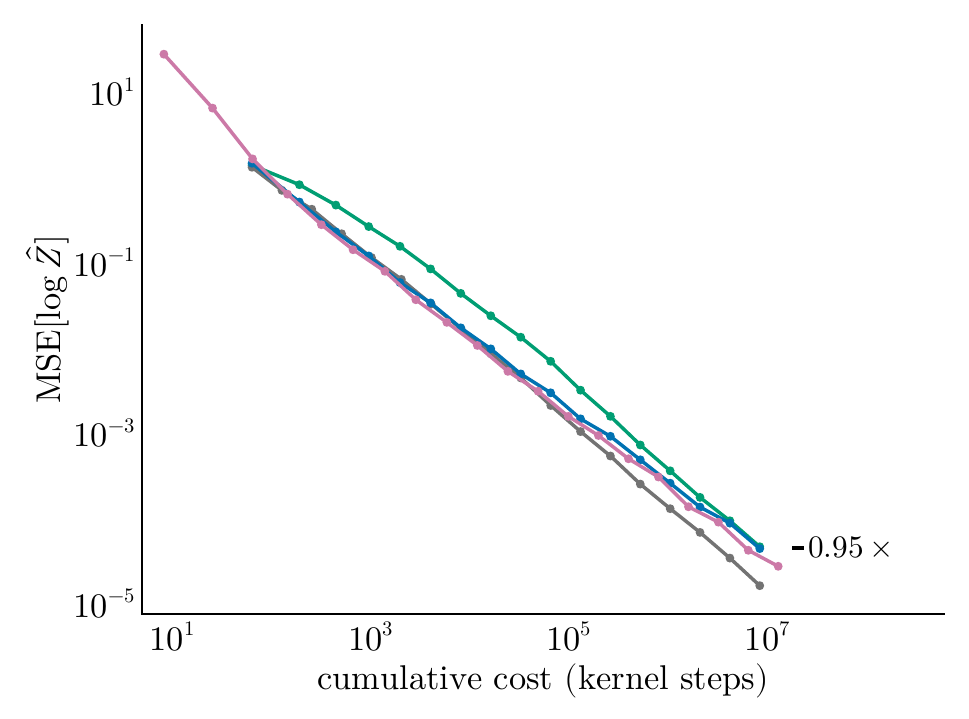}
        \caption{bimodal4}
        \label{fig:adaptive-bimodal}
    \end{subfigure}\hfill
    \begin{subfigure}[t]{0.49\linewidth}
        \centering
        \includegraphics[width=\linewidth]{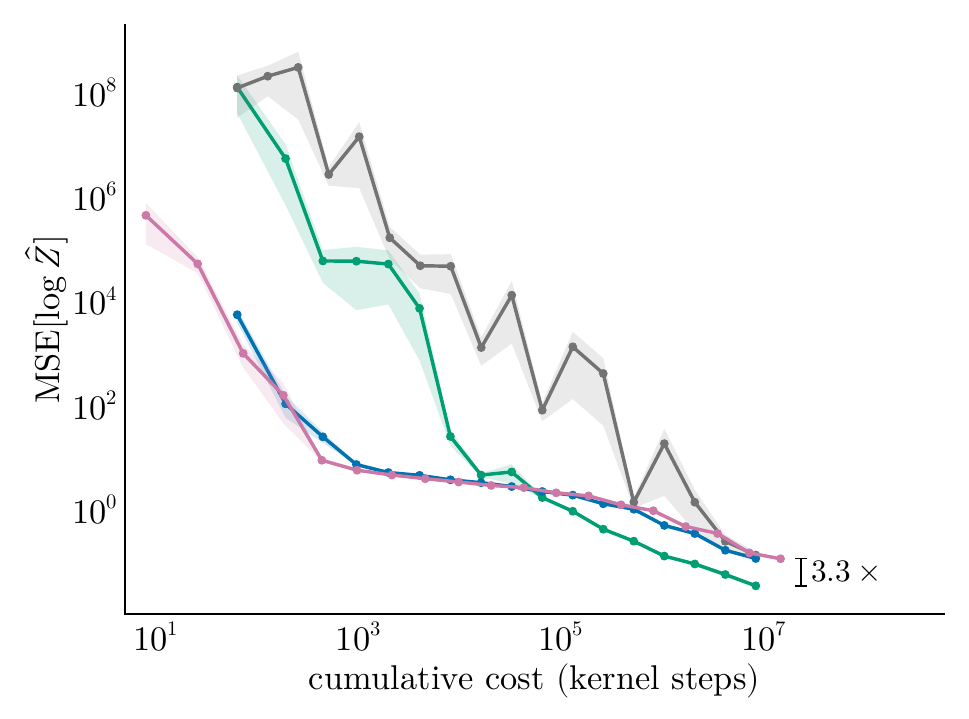}
        \caption{funnel10}
        \label{fig:adaptive-funnel10}
        \end{subfigure}
        \\[0.5em]
    \begin{subfigure}[t]{0.49\linewidth}
        \centering
        \includegraphics[width=\linewidth]{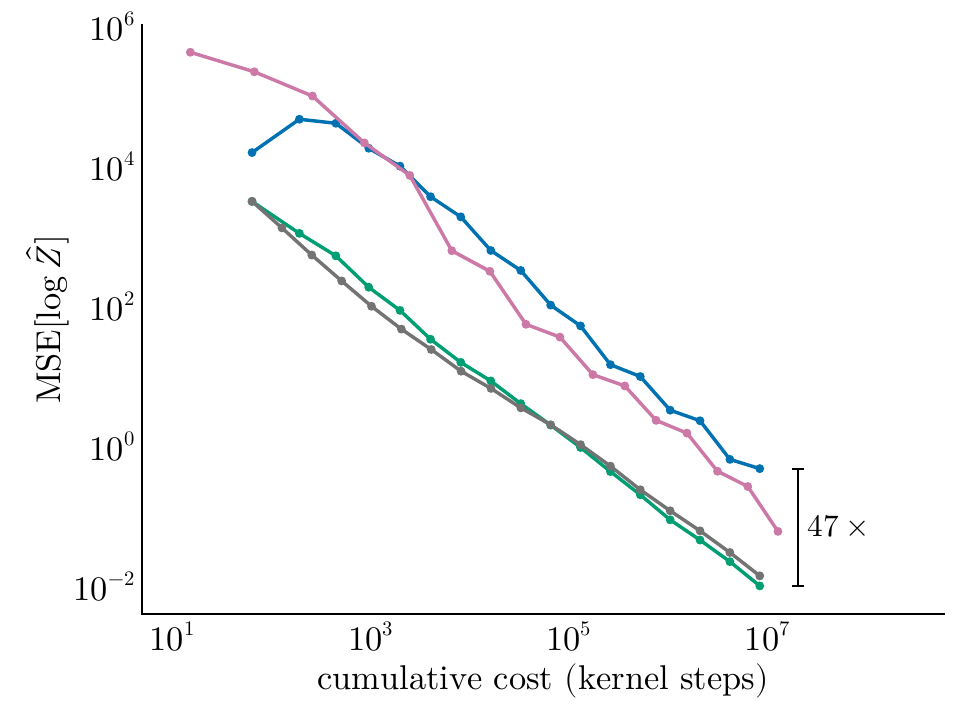}
        \caption{Ising64}
        \label{fig:adaptive-ising}
    \end{subfigure}\hfill
    \begin{subfigure}[t]{0.49\linewidth}
        \centering
        \includegraphics[width=\linewidth]{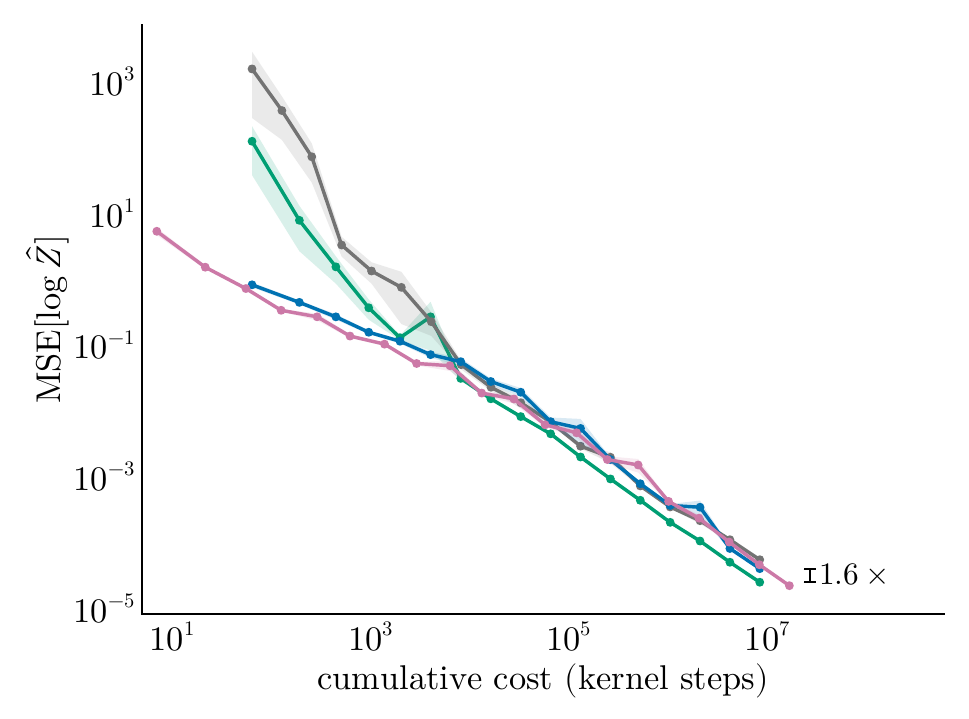}
        \caption{eight schools}
        \label{fig:adaptive-eight-schools}
        \end{subfigure}
    \caption{MSE of round-based adaptive AIS schemes as function of
    cumulative cost (in kernel steps). 
    Adaptive DAIS is \cref{alg:dais},
    Uniform-schedule DAIS is DAIS with a fixed non-adaptive
    uniform schedule generator.
    OAIS and ZJA are round based versions of adaptive AIS variants proposed in 
     \cite{syed2025optimizedannealedsequentialmonte}
     and \cite{zhou_towards_2015} respectively.
     Both aim to estimate the local divergence based schedule,
     and double $N$ and $T$ in alternate rounds.
    The number on bottom right is the ratio of MSE of adaptive OAIS 
    to DAIS in the final round. (960 repetitions)
    }
    \label{fig:adaptive-benchmark}
\end{figure}

\begin{figure}[t]
    \centering
    \includegraphics[width=0.8\linewidth]{figures-adaptiveBenchmark-legend.pdf}\\[0.5em]
    \begin{subfigure}[t]{0.49\linewidth}
        \centering
        \includegraphics[width=\linewidth]{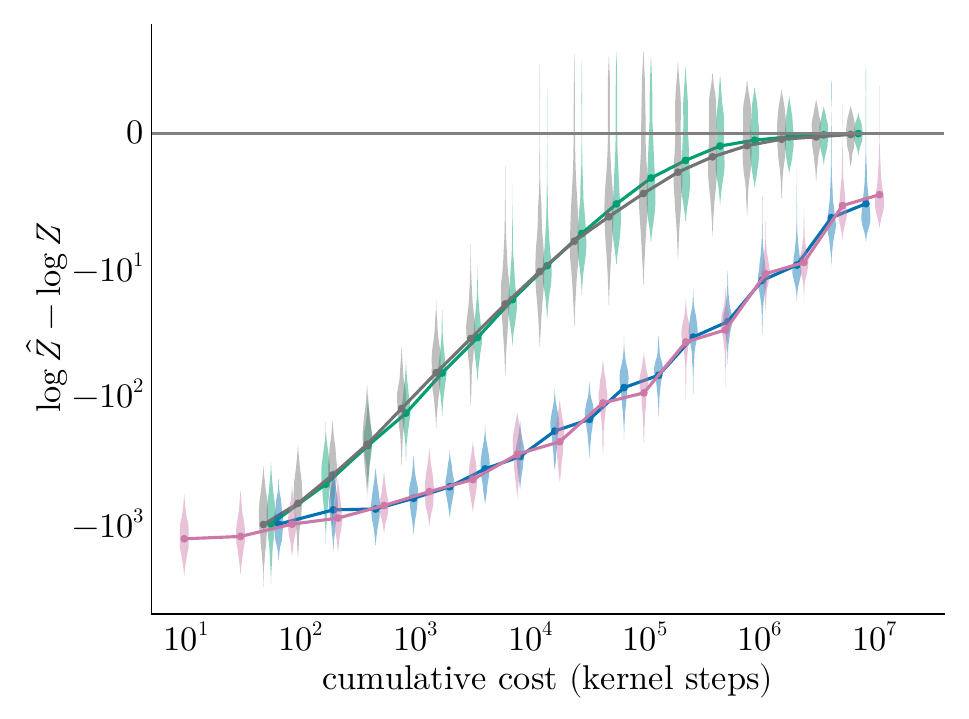}
        \caption{sonar}
        \label{fig:violins-sonar}
    \end{subfigure}\hfill
    \begin{subfigure}[t]{0.49\linewidth}
        \centering
        \includegraphics[width=\linewidth]{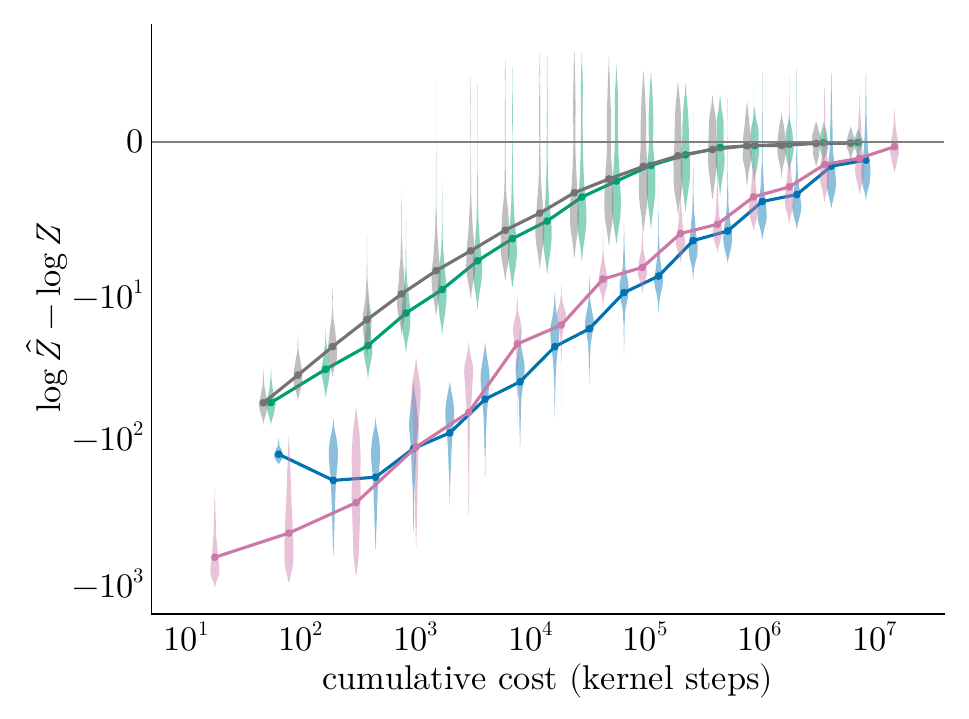}
        \caption{Ising64}
        \label{fig:violins-ising64}
    \end{subfigure}
    \caption{Distribution of $\log \hat{Z} - \log Z$ at each round against cumulative cost
             (960 replicates), with each solid line connecting the mean (bias) at each round.}
    \label{fig:adaptive-violins}
\end{figure}

As demonstrated by the close second performance of 
the uniform-schedule DAIS 
estimator, most of this gain is due
to preferential budget allocation towards $T$,
as predicted in \cref{sec:budget-scaling}.
\cref{fig:adaptive-violins}
further demonstrates the effect on bias, represented by the mean of the violins.
We also observe a staircase pattern for
OAIS and ZJA since the rounds double $N$ and $T$ alternately:
the rounds doubling $T$ lead to larger improvements in MSE
than the $N$ doubling ones.
For easier problems like eight-schools ($\mathbb V(\ell^*) = 88.2$, \cref{fig:adaptive-eight-schools}), we do not
see drastic gains from $T$-scaling since the threshold $\mathbb V(\mathcal A)$ is crossed very early.
Further, we find one example of a hard problem, funnel10 ($\mathbb V(\ell^*) = 9.8 \times 10^4$, \cref{fig:adaptive-funnel10}),
where $T$-scaling does not lead to large gains over the $NT$-scaled estimators,
giving us some insight into the limitations of $T$-scaling.
Most of this problem's difficulty comes from $\tau$
rather than $\delta$ (see \cref{tab:complexity}), and
poor mixing may lead to inapplicability of the CLT and the performance model in \cref{sec:budget-scaling}.

\subsection{Gains from kernel-aware schedule tuning}
\begin{figure}[t]
    \centering
    \begin{subfigure}{\linewidth}
        \centering
        \includegraphics[width=\linewidth]{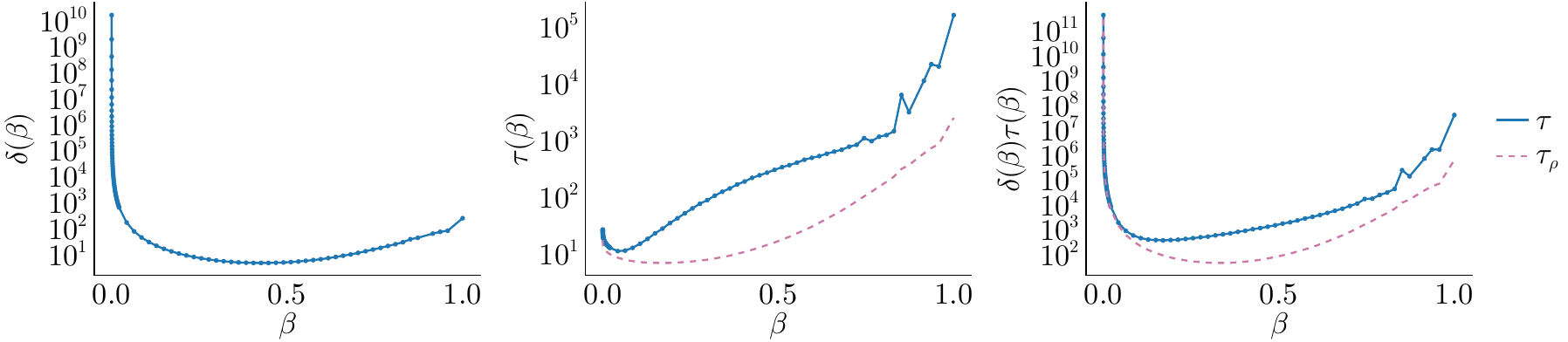}
        \caption{funnel10}
        \label{fig:curves-bench-funnel10}
    \end{subfigure}\\[0.5em]
    \begin{subfigure}{\linewidth}
        \centering
        \includegraphics[width=\linewidth]{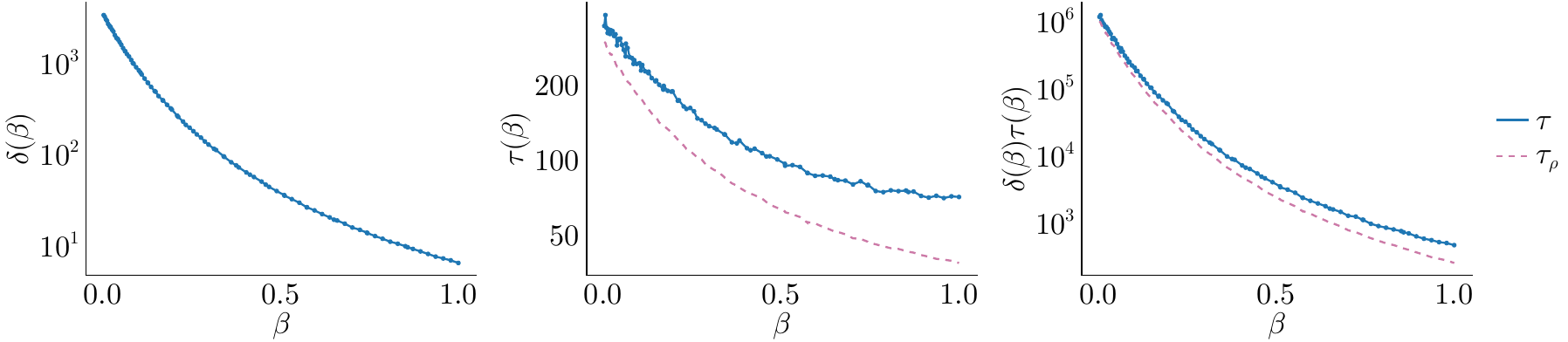}
        \caption{synthetic200}
        \label{fig:curves-bench-synthetic200}
    \end{subfigure}
    \\[0.5em]
    \begin{subfigure}{\linewidth}
        \centering
        \includegraphics[width=\linewidth]{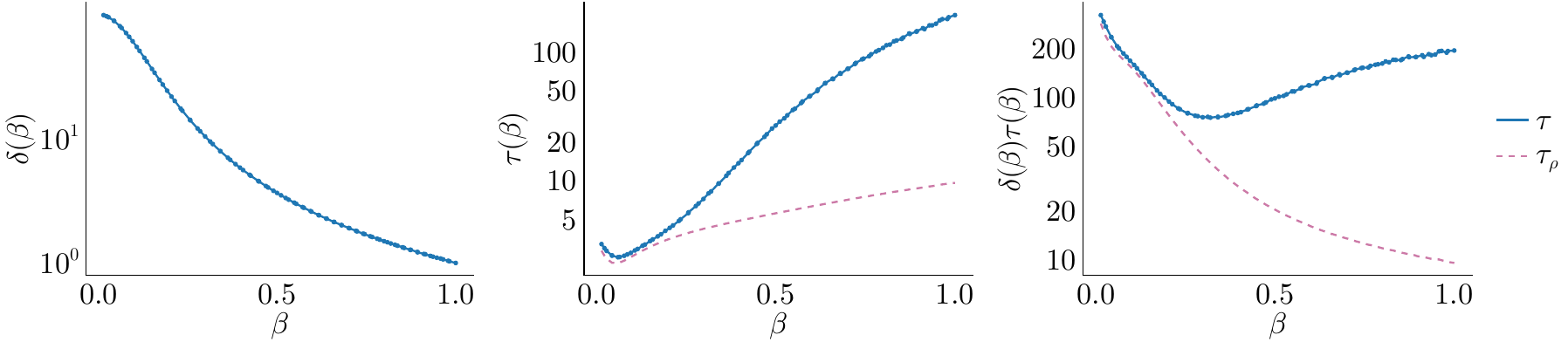}
        \caption{bimodal4}
        \label{fig:curves-bench-bimodal}
    \end{subfigure}
    \caption{Local divergence $\delta(\beta)$, kernel inefficiency $\tau(\beta)$ and local asymptotic
             variance $\tau(\beta)\delta(\beta)$ along the path for the problems of \cref{fig:adaptive-benchmark}.}
    \label{fig:curves-benchmark}
\end{figure}

Our schedule tuning method achieves modest 
but significant MSE reduction relative to the naive
uniform-schedule baseline
even with a single particle, demonstrating its robustness to the number of particles.
While it does not deliver order of magnitude gains 
on the funnel10 problem,
DAIS outperforms
the other methods on account of its kernel-aware schedule tuning.
It reduces the MSE relative to OAIS by a factor of 3.3,
compared to \(\mathbb V(\ell_\delta)/\mathbb V(\ell_\rho) =4.2\) predicted by
\cref{tab:suboptimality}, which tabulates the
effect of different schedule densities on the annealing complexity.
It compares the uniform ($\ell_u=1$), 
divergence-based ($\ell_\delta \propto \sqrt{\delta}$),
and AR(1) ($\ell_{\rho} \propto \sqrt{\delta \frac{1+\rho}{1-\rho}}$)
schedule densities
against the optimal one $\ell^* \propto \sqrt{\delta \tau}$.
The curves of $\delta$, $\tau$ and $\delta \tau$
are shown in \cref{fig:curves-benchmark}.
We observe that in several of them, the local divergence peaks near the
reference end $\beta \approx 0$ while the kernel inefficiency peaks near the target end.
In all but one, this leads to a U-shaped asymptotic variance curve.
The one-step autocorrelation 
method performs worse than the uniform
schedule in the bimodal4 example,
as predicted by 
the curves in \cref{fig:curves-bench-bimodal}
and the predicted ratio in
\cref{tab:suboptimality}.

\subsection{Validation of theoretical predictions}
\begin{figure}[t]
    \centering 
        \includegraphics[width=0.9\textwidth]{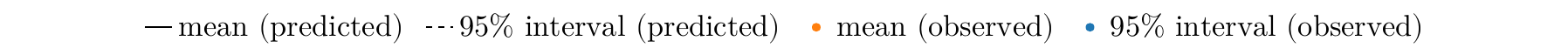}\\[0.3em]
    \begin{subfigure}[t]{0.49\textwidth}
        \centering
        \includegraphics[width=\linewidth]{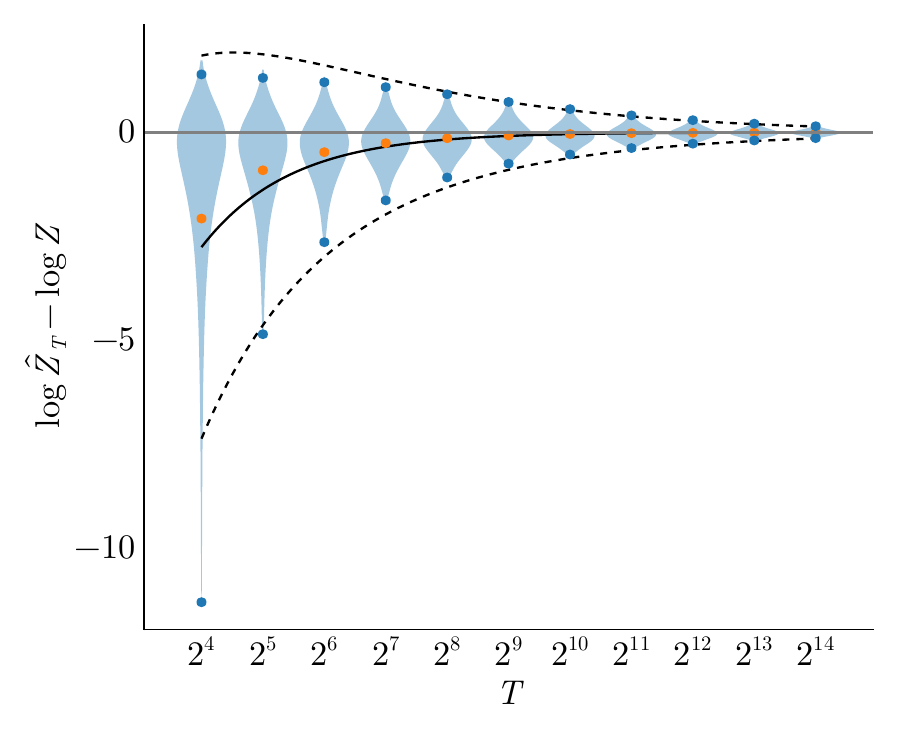}
        \caption{Convergence of $\log \hat Z_T$}
        \label{fig:violin-eight}
    \end{subfigure}\hfill
    \begin{subfigure}[t]{0.49\textwidth}
        \centering
        \includegraphics[width=\linewidth]{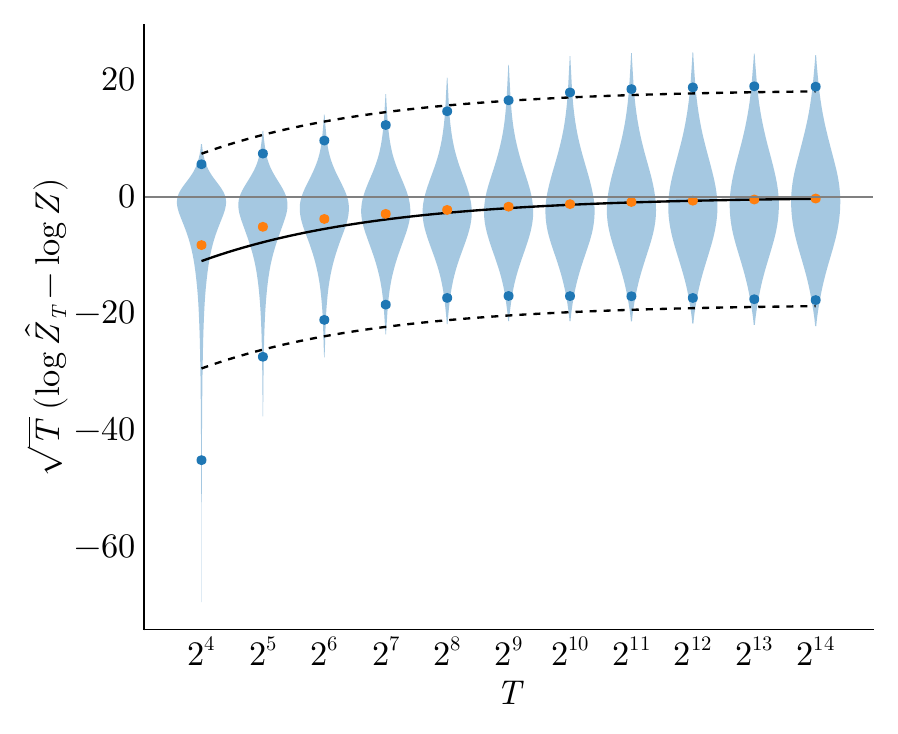}
        \caption{Convergence of $\sqrt{T}\,(\log \hat Z_T - \log Z)$}
        \label{fig:violin-scaled-eight}
    \end{subfigure}\\[0.5em]
        \begin{subfigure}[t]{0.49\textwidth}
        \centering
        \includegraphics[width=\linewidth]{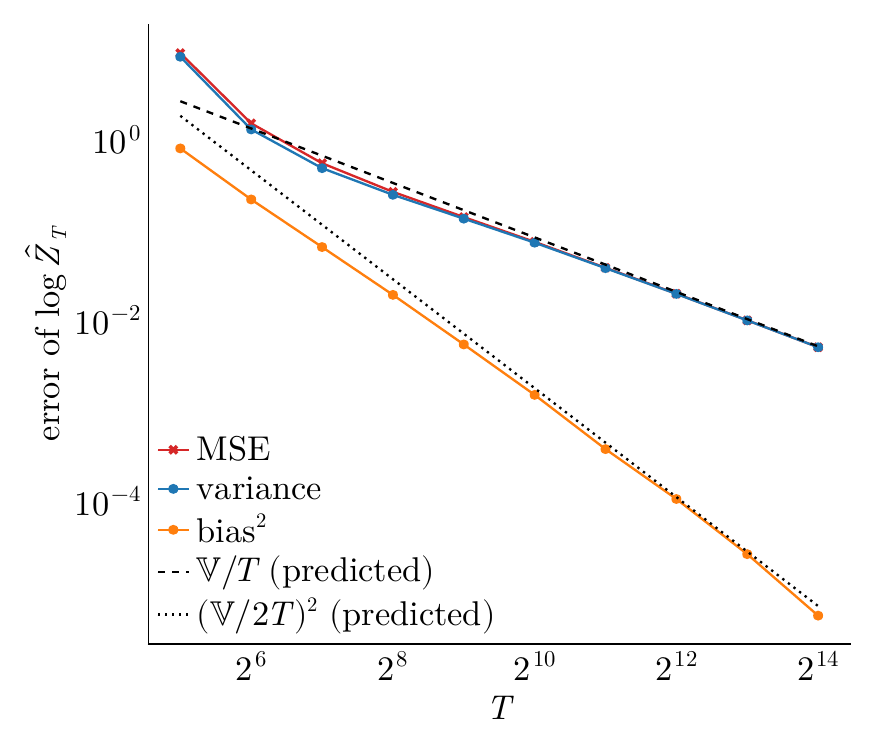}
        \caption{Error decay rates}
        \label{fig:error-eight}
    \end{subfigure}\hfill
    \begin{subfigure}[t]{0.49\textwidth}
        \centering
        \includegraphics[width=\linewidth]{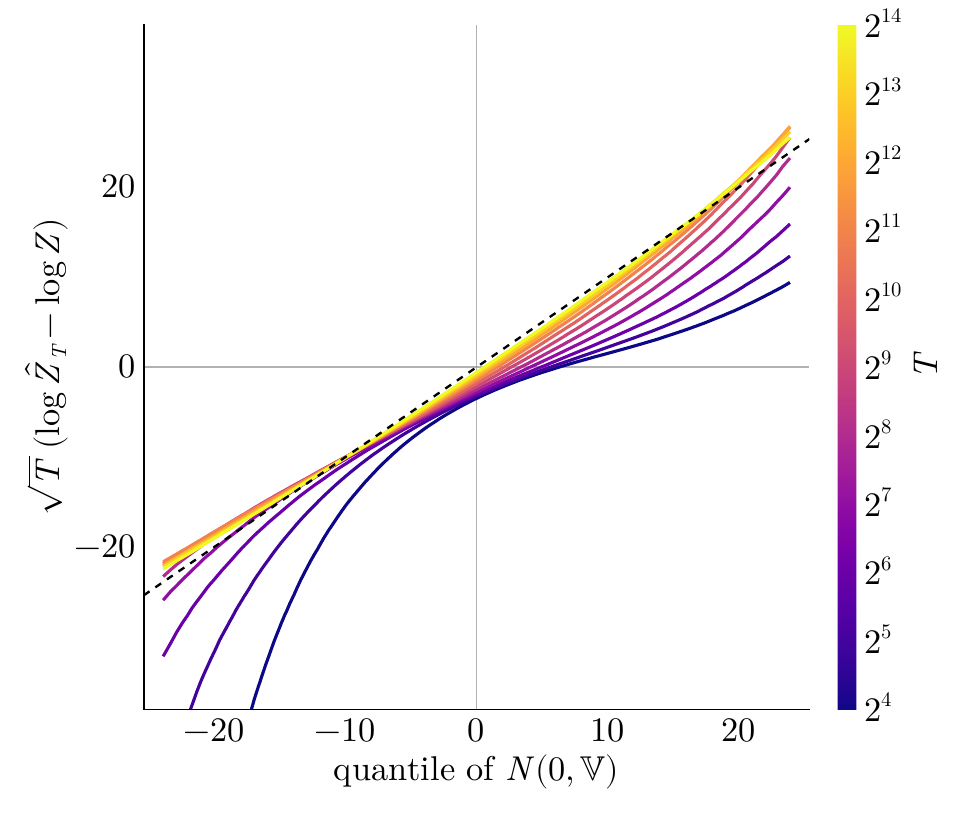}
        \caption{QQ plots against $N(0, \mathbb{V})$}
        \label{fig:qq-eight}
    \end{subfigure}
    \caption{Predicted and observed behaviour of $\log \hat Z_T$: Eight schools posterior.
    The predicted asymptotic variance is $\mathbb V(\mathcal A)/T$ (\cref{thm:clt}) and the predicted bias is $-\mathbb V(\mathcal A)/(2T)$ (\cref{sec:budget-scaling}).}\label{fig:eight}
\end{figure}

Finally, we present simulation results showing that
the observed behaviour of the AIS log-normalizing constant estimator
in practice conforms to the theoretical predictions made in \cref{sec:convergence}. 
Both major predictions concerning the
behaviour of $\log \hat Z_T$ as $T$ increases stand vindicated:
consistency with $1/T$ MSE decay rate (\cref{fig:violin-eight}, \cref{fig:error-eight})
and asymptotic normality (\cref{fig:violin-scaled-eight}, \cref{fig:qq-eight}).
We choose the eight schools target to demonstrate these on account of its 
low annealing complexity, and thus faster onset of asymptotics.
These plots demonstrate the predictive
power of our theoretical results on a 
realistic Bayesian posterior. 

\section*{Acknowledgements}
The authors acknowledge support from CANSSI 
via CRT Project 27 (Fast, Distributed Bayes for Everyone).
We thank Saifuddin Syed for
helpful discussions.
Numerical experiments
were run on
Alliance Canada's Fir and Rorqual clusters
and UBC ARC's Sockeye.

\section*{AI use disclosure}
Claude Opus 5.5 and
Claude Fable 5 were used for technical assistance
with programming experiments, creating figures 
and formulating proofs of mathematical results.
All machine-generated technical content 
was carefully scrutinized
and digested prior to use.
LLMs were not used to write any part
of the main text of the paper.
The authors take full responsibility for
accuracy and correctness.
\bibliographystyle{plainnat}
\bibliography{references}

\appendix
\crefalias{section}{appendix}
\crefalias{subsection}{appendix}

\section{Proofs of convergence results}

\subsection{Technical lemmas for convergence proofs}\label{sec:conv-lemmas}

We first define a few quantities that are used
in multiple lemmas.
First, we define the reparametrized score $s(u,x) = \varphi'(u) S_{\varphi(u)}(x)$
and its stationary expectation $\bar s(u) = \mathbb E[s(u, X_{\varphi(u)})]$ where $X_\beta \sim \tilde\gamma_\beta$.
Define the distributional bias
\[
B_T = \frac{1}{ T}\sum_{t=0}^{T-1}  \bigg(s(\tfrac{t}{T}, Y_{t}^{(T)}) 
        - \mathbb E \left[s\left(\tfrac{t}{T}, X_{\varphi(t/T)} \right)\right] \bigg),
\]
the score-weight mismatch
\[
W_T = \frac{1}{T} \sum_{t=0}^{T-1}\left( 
 \int_{t}^{t+1}  s(\tfrac{v}{T}, Y_{t}^{(T)}) \, dv  
 - s( \tfrac t T, Y_{t}^{(T)})  \right),
\]
and the quadrature discretization error
\[
q_T = \frac{1}{T} \sum_{t=0}^{T-1} \bar s( \tfrac{t}{T}) - 
\int_{0}^1 \bar s(u) \, du.
\]
Note that the former two are random variables
while the latter is deterministic.

\begin{lemma}[{\citealp[Definition~D.3.1]{douc2018markov}}]\label{lem:v-norm}
Let $\mu, \nu \in \mathcal P( E^d)$. Then
    \[\| \mu - \nu\|_V 
    = \int\left[\sum_{j=1}^d V(x_j)\right]
    \left| \mu - \nu \right| (dx).\]
\end{lemma}
\begin{proof}
    The equivalence of this definition
    with the one we used in \cref{def:v-norm}
    is proven in \citet[Theorem~D.3.2]{douc2018markov}.
\end{proof}

\begin{lemma}[Properties of $Z_\beta$]\label{lem:Z-prop}
Let $\beta, \beta' \in [0,1]$. Define 
\( Z_\beta = \int \gamma_\beta(x)dx \) and $\gamma_\beta[S_\beta] = \int_E \gamma_\beta(x) S_\beta(x)\,dx$.
Then under \cref{cond:v-reg}
\[
Z_{\beta}- Z_{\beta'} &= \int_{\beta'}^{\beta} \gamma_b[S_b]\, db. \label{eq:Z-beta-identity}
\]
Further under the same conditions, $\beta \mapsto Z_\beta$ is Lipschitz:
\[
|Z_{\beta}- Z_{\beta'}| &\leq  (C_S+L_S)C_\gamma |\beta - \beta'|,\label{eq:Z-lipschitz}
\]
and bounded, i.e.,
 \[
0 < Z_{\inf} = \inf_{\beta \in[0,1]} Z_\beta \leq \sup_{\beta \in [0,1]} Z_\beta\leq  C_\gamma. \label{eq:Z-beta-bounded}
\]
\end{lemma}
\begin{proof}    
    The unnormalized density
    $\gamma_\beta(x) = \exp \log \gamma_\beta(x)$ is 
    differentiable in $\beta$ by the differentiability of $\log \gamma_\beta(x)$.
    Differentiating the logarithm yields the expression
    \[S_\beta(x) = \frac{\partial \log \gamma_\beta(x)}{\partial \beta} = \frac{1}{\gamma_\beta(x)} \frac{\partial \gamma_\beta(x)}{\partial \beta}.\]
    or equivalently, $\frac{\partial \gamma_b(x)}{\partial b} = \gamma_b(x) S_b(x)$,
    which is continuous in $\beta$ by continuity of $S_\beta$ (\cref{cond:score-reg}) and $\gamma_\beta$.
    The unnormalized density is thus continuously differentiable in $\beta$ and by the fundamental theorem of calculus,
    \[
    \gamma_{\beta}(x)- \gamma_{\beta'}(x) &= \int_{\beta'}^{\beta} \gamma_b(x) S_b(x) \, db. \label{eq:path-density-diff}
    \]
    We integrate the left side over $E$ to get normalizing constants, and swap the integrals on the right.
    The swapped integral form is finite by \cref{cond:score-reg} and \cref{cond:square-integ}
    (along with $V \geq 1$),
\[
    \gamma_b[|S_b|] &\leq (C_S+L_S) \sup_b \gamma_b[V]  \leq (C_S+L_S)C_\gamma.
\]
Thus $\int_{\beta'}^{\beta} \int_E \gamma_b(x) |S_b (x)| \, dx\, db<\infty$ and
    using Fubini's theorem, we swap the order of integrals to get the required formula,
    \[
    Z_{\beta}- Z_{\beta'}  &= \int_E [\gamma_{\beta}(x)- \gamma_{\beta'}(x)] dx \\
    &= \int_E \int_{\beta'}^{\beta} \gamma_b(x) S_b(x) \, db\,dx\\
    &= \int_{\beta'}^{\beta} \int_E \gamma_b(x) S_b(x) \, dx \, db\\
     &= \int_{\beta'}^{\beta} \gamma_b [S_b] \, db.
    \]
    We further conclude from the bound on $\gamma_b [S_b]$ that $Z_\beta$ is Lipschitz, i.e.,
    \[
    |Z_{\beta}- Z_{\beta'}| &\leq  (C_S+L_S)C_\gamma |\beta - \beta'|.
    \]
    Consequently,  $\beta\mapsto Z_\beta$ is continuous and positive pointwise over the compact domain $[0,1]$.
    It is thus bounded away from 0, i.e., $\inf_\beta Z_\beta >0$.
    Finally, we can prove the supremum's boundedness using \cref{cond:square-integ} and $V\geq 1$,
     \[
     \sup_\beta Z_\beta &= \sup_\beta \int_E \gamma_\beta(x) \, dx \leq \sup_\beta \int_E \gamma_\beta(x) V(x)^2 \, dx = C_\gamma < \infty.
     \]
     Hence the stated properties of $Z_\beta$ all follow from \cref{cond:v-reg}.
\end{proof}

\begin{lemma}\label{lem:path-integ}
    Under \cref{cond:v-reg},
    $\sup_{\beta} \tilde \gamma_\beta[V] \leq \frac{C_\gamma}{Z_{\inf}}.$
\end{lemma}
\begin{proof}
    We conclude this via \cref{cond:square-integ}, $V\geq 1$ and $Z_\beta \geq Z_{\inf}>0$ (\cref{lem:Z-prop}),
    \[
    \tilde \gamma_\beta[V] &= \frac{1}{Z_\beta} \gamma_\beta[V] \leq \frac{1}{Z_{\inf}} \gamma_\beta[V^2] \leq \frac{C_\gamma}{Z_{\inf}}.
    \]
\end{proof}

\begin{lemma}[Lipschitzness of path in $V\!$-norm]\label{lem:lipschitz-path}
Under \cref{cond:v-reg}, there exists $L_\gamma <\infty$ such that for all $\beta, \beta' \in [0,1]$,
    \[ \|\tilde \gamma_{\beta}   -  \tilde \gamma_{\beta'} \|_{V}
     \le L_{\gamma} \,|\beta - \beta'|. \] 
\end{lemma}

\begin{proof}
    We use the equivalent form for $V\!$-norm given in \cref{lem:v-norm}, and separate it 
    into the contributions of the unnormalized density and normalizing constant.
    \[
    \|\tilde \gamma_{\beta}   -  \tilde \gamma_{\beta'} \|_{V} &= \int V(x)
    \left| \tilde \gamma_{\beta}(x) - {\tilde \gamma_{\beta'}} (x)  \right| \, dx \\
    &= \int V(x) \left| \frac{\gamma_{\beta}(x)}{Z_\beta} - \frac{\gamma_{\beta'}(x)} {Z_{\beta'}}   \right| \, dx\\
    &= \int V(x) \left| \frac{\gamma_{\beta}(x)}{Z_\beta} - \frac{\gamma_{\beta'}(x)} {Z_{\beta}} + \frac{\gamma_{\beta'}(x)} {Z_{\beta}}  - \frac{\gamma_{\beta'}(x)} {Z_{\beta'}}   \right| \, dx\\
    &\leq \frac{1}{{Z_{\beta}}}  \int  V(x)\left| {\gamma_{\beta}(x) - \gamma_{\beta'}(x)} \right| dx + \frac{\gamma_{\beta'} [V]}{Z_{\beta}Z_{\beta'}} |Z_{\beta'} - Z_{\beta}| \label{eq:vnormdecomp}.
    \]
    Recall \cref{eq:path-density-diff} in \cref{lem:Z-prop},
    \[
    \gamma_{\beta}(x) - \gamma_{\beta'}(x) &= \int_{\beta'}^{\beta} \gamma_{b}(x) S_b(x) \, db.
    \]
    This identity allows us to bound the first term using 
    \crefrange{cond:square-integ}{cond:score-reg},
    \[
    \int  V(x)\left| {\gamma_{\beta}(x) - \gamma_{\beta'}(x)} \right| dx &= \int  V(x)\left| \int_{\beta'}^{\beta} \gamma_{b}(x) S_b(x)  db \right| dx \\ 
    &\leq    \int_{\beta'}^{\beta}  \int  \gamma_{b}(x) V(x)|S_b(x)| \, dx  \, db\\
    &\leq    \int_{\beta'}^{\beta}  \int  \gamma_{b}(x) [C_S+L_S] V^2(x) \, dx  \, db  \text{  by }\cref{cond:score-reg}\\
    &\leq  {[C_S+L_S]}  \int_{\beta'}^{\beta}   \sup_b (  \gamma_{b}[ V^2])  \, db\\
    &\leq  {[C_S+L_S]}  C_\gamma |\beta' -\beta| <\infty  \text{  by }\cref{cond:square-integ}. \\
    \]
    Next, for analyzing the second term in \cref{eq:vnormdecomp} we use the Lipschitzness of $Z_\beta$ (\cref{eq:Z-lipschitz} of \cref{lem:Z-prop}) along with $\gamma_{\beta'}
    [V]\leq C_\gamma$.
    For both terms, we use $Z_{\inf} = \inf_\beta Z_\beta > 0$ (\cref{eq:Z-beta-bounded} of \cref{lem:Z-prop}) to ensure finiteness of the Lipschitz constant. Combining,
    \[
    \|\tilde \gamma_{\beta}   -  \tilde \gamma_{\beta'} \|_{V}
    &\leq \frac{1}{{Z_{\beta}}}  \int  V(x)\left| {\gamma_{\beta}(x) - \gamma_{\beta'}(x)} \right| dx + \frac{\gamma_{\beta'} [V]}{Z_{\beta}Z_{\beta'}} |Z_{\beta'} - Z_{\beta}| \\
    &\leq |\beta - \beta'| C_\gamma (C_S+L_S) \left( \frac{1}{Z_{\inf}} + \frac{C_\gamma}{Z_{\inf}^2} \right).
    \]
    Thus, $V$ induces a Lipschitz norm along the path.
\end{proof}

\begin{lemma}[Thermodynamic integration identity]\label{lem:ti}
    Under \cref{cond:v-reg}, for all $\beta, \beta' \in [0,1]$
    \[\log Z_{\beta} -\log Z_{\beta'} &=  \int_{\beta'}^{\beta} \tilde \gamma_b[S_b]db.\]
\end{lemma}
\begin{proof}    
By the Lebesgue differentiation theorem and
the formula for normalizing constant differences
(\cref{eq:Z-beta-identity} of \cref{lem:Z-prop}), the derivative of normalizing constants along the path a.e. follows
\[
\frac{\partial Z_\beta}{\partial \beta} &= \gamma_\beta [S_\beta].\\
\]
We use the chain rule to evaluate the 
derivative of the log-normalizing constant along the path,
\[
\frac{\partial \log Z_\beta}{\partial \beta} &= \frac{1}{Z_{\beta}} \frac{\partial Z_\beta}{\partial \beta} = \tilde \gamma_\beta [S_\beta].\\
\]
We know $\beta \mapsto Z_\beta$ is Lipschitz (\cref{eq:Z-lipschitz} of \cref{lem:Z-prop}) and bounded in $[Z_{\inf}, C_\gamma]$ (\cref{eq:Z-beta-bounded} of \cref{lem:Z-prop}). 
Further $x \mapsto \log x$ is $\tfrac{1}{Z_{\inf}}$-Lipschitz on $[Z_{\inf}, C_\gamma]$.
Thus the composition $\beta \mapsto \log Z_\beta$ is also Lipschitz throughout $[0,1]$.
We can thus apply the fundamental theorem of calculus to get the desired form,
    \[\log Z_{\beta} -\log Z_{\beta'} &=  \int_{\beta'}^{\beta} \tilde \gamma_b[S_b]db.\]
We recover the form stated in the main text by setting $\beta'=0$, $\beta =1$
 and assuming a normalized reference, i.e., $Z_0=1$.
\end{proof}

\begin{lemma}[Lipschitzness of reparametrized score]\label{lem:reparam-score}
    Under \cref{cond:v-reg}, there exists $L_s<\infty$ such that \[|s(u,x) - s(v,x)| \leq L_s V(x) |u-v|.\]
\end{lemma}
\begin{proof} 
We first disentangle the effects of the score and the schedule generator using the triangle inequality:
\[
    |s(u,x) - s(v,x)| &= |\varphi'(u) S_{\varphi(u)}(x) - \varphi'(u) S_{\varphi(v)}(x) + \varphi'(u) S_{\varphi(v)}(x) - \varphi'(v) S_{\varphi(v)}(x) | \\
    &\leq |\varphi'(u)| \, | S_{\varphi(u)}(x) - S_{\varphi(v)}(x) | + | S_{\varphi(v)}(x)|\, |\varphi'(u)- \varphi'(v) |.
\]    
We bound the first term using the Lipschitz continuity of the score (\cref{cond:score-reg}) and schedule generator (\cref{cond:sched-reg}), yielding
\[
|\varphi'(u)| \, | S_{\varphi(u)}(x) - S_{\varphi(v)}(x) | &\leq L_\varphi L_S V(x) |\varphi(u) - \varphi(v)| \leq L_\varphi^2 L_S V(x) |u - v|.
\]
To bound the second term, we use the Lipschitz differentiability of the schedule generator (\cref{cond:sched-reg}) 
and the domination of the score by $V$ (\cref{cond:score-reg}), obtaining
\[ 
|S_{\varphi(v)}(x)|\, |\varphi'(u)- \varphi'(v) | &\leq L_{\varphi'}|u- v| |S_{\varphi(v)}(x)| \leq L_{\varphi'} (C_S+L_S) V(x)|u- v|.
\]
Thus, $s$ is Lipschitz with constant
\[
L_s &= L_{\varphi'} (C_S+L_S) + L_\varphi^2 L_S.
\]
\end{proof}

\begin{lemma}[Lipschitzness of expected reparametrized score]\label{lem:zdot-lipschitz}
    Under \cref{cond:v-reg}, there exists $L_{\bar s}<\infty$ such that \[|\bar s(u) - \bar s(v)| \leq L_{\bar s} |u-v|.\]
\end{lemma}

\begin{proof}
Using the triangle inequality, we decompose the difference as
\[
|\bar s (u)- \bar s (v)| &\leq |\mathbb E[s(u, X_{\varphi(u)})- s(v, X_{\varphi(u)})]| + |\mathbb E[s(v, X_{\varphi(u)})- s(v, X_{\varphi(v)})]|.
\]
We can use the Lipschitzness of the reparametrized score
(\cref{lem:reparam-score}) along with $\sup_\beta \tilde \gamma_{\beta}[V] <\infty$ (\cref{lem:path-integ}) 
to bound the first term,
\[
|\mathbb E[s(u, X_{\varphi(u)})- s(v, X_{\varphi(u)})]| &\leq L_s |u-v| \mathbb E[ V(X_{\varphi(u)})] 
\leq  \frac{L_s C_\gamma}{Z_{\inf}} \,|u-v|.
\]
In the second term, we first extricate and bound the $\varphi'$ factor using \cref{cond:sched-reg},
\[
|\mathbb E[s(v, X_{\varphi(u)})- s(v, X_{\varphi(v)})]| &= |\varphi'(v)| |\mathbb E[S_{\varphi(v)}(X_{\varphi(v)})- S_{\varphi(v)}(X_{\varphi(u)}) ]|\\
&\leq L_\varphi |\mathbb E[S_{\varphi(v)}(X_{\varphi(v)})- S_{\varphi(v)}(X_{\varphi(u)}) ]|.
\]
Next, since $\sup_\beta |S_{\beta}|_V \leq C_S+L_S$ by \cref{cond:score-reg}, we bound the
difference of expectations in terms of the $V\!$-norm (\cref{def:v-norm}),
\[
|\mathbb E[S_{\varphi(v)}(X_{\varphi(v)})- S_{\varphi(v)}(X_{\varphi(u)}) ]| &\leq (C_S+L_S) \|\tilde \gamma_{\varphi(v)} - \tilde \gamma_{\varphi(u)} \|_V.\]
The $V\!$-norm in turn is bounded by the Lipschitzness of the path (\cref{lem:lipschitz-path}) and schedule generator (\cref{cond:sched-reg}),
\[
\|\tilde \gamma_{\varphi(v)} - \tilde \gamma_{\varphi(u)} \|_V&\leq L_\gamma |\varphi(v) - \varphi(u) | \leq L_\gamma L_\varphi  |u- v |.
\]
Combining and adding, we obtain the Lipschitzness of $u \mapsto \bar s(u)$ with Lipschitz constant
\[
L_{\bar s} &= \frac{L_s C_\gamma}{Z_{\inf}} + L_{\gamma} L_{\varphi}^2 (C_S + L_S).
\]
\end{proof}

\begin{lemma}[Error decomposition of $\log \hat Z_T$]\label{lem:error-decomp}
Let the ground truth be $Z = \int \pi(x)\, dx$.
Then under \cref{cond:v-reg}, the error of the AIS estimator $\log \hat Z_T$ (\cref{alg:ais}) follows
\[
\log \hat Z_T - \log Z = B_T + W_T + q_T.
\]
\end{lemma}

\begin{proof}
First, we apply the thermodynamic integration identity 
(\cref{lem:ti}) by \cref{cond:v-reg} and reparametrize,
\[
\log Z &= \int_{0}^1 \mathbb E[ S_{\beta} (X_\beta)] \, d\beta 
= \int_{0}^1 \mathbb E[ \varphi'(u)S_{\varphi(u)} (X_{\varphi(u)})] \, du 
= \int_{0}^1 \bar s(u) \, du.
\]
For the estimator, we rewrite stepwise log-density differences
as local integrals of the score, and then reparametrize.
\[
\log \hat Z_T &= \sum_{t=0}^{T-1} [\log \gamma_{\beta_{t+1}}(Y_{t}^{(T)}) -\log \gamma_{\beta_{t}} (Y_{t}^{(T)})]\\
&=\sum_{t=0}^{T-1} \int_{\beta_{t}}^{\beta_{t+1}} S_{\beta}(Y_{t}^{(T)}) \ d\beta \\
    &= \sum_{t=0}^{T-1} \int_{t/T}^{(t+1)/T}  \varphi'\left(u \right) \cdot S_{\varphi\left(u\right)}(Y_{t}^{(T)}) \ du \\
    &= \frac{1}{T}\sum_{t=0}^{T-1} \int_{t}^{t+1}  s(\tfrac{v}{T}, Y_{t}^{(T)}) \ dv.
\]    
Using these identities, we rewrite the three terms.
\[
B_T &= \frac{1}{ T}\sum_{t=0}^{T-1}  \bigg(s(\tfrac{t}{T}, Y_{t}^{(T)}) 
        - \mathbb E \left[s\left(\tfrac{t}{T}, X_{\varphi(t/T)} \right)\right] \bigg) =
         \frac{1}{T}\sum_{t=0}^{T-1} s(\tfrac{t}{T}, Y_{t}^{(T)}) -  \frac{1}{T} \sum_{t=0}^{T-1} \bar s(\tfrac{t}{T}),\\
W_T &= \frac{1}{T} \sum_{t=0}^{T-1}\left( 
 \int_{t}^{t+1}  s(\tfrac{v}{T}, Y_{t}^{(T)}) \, dv  
 - s( \tfrac t T, Y_{t}^{(T)})  \right) = \log \hat Z_T - \frac{1}{T}\sum_{t=0}^{T-1} s(\tfrac{t}{T}, Y_{t}^{(T)}),\\
q_T &= \frac{1}{T} \sum_{t=0}^{T-1} \bar s( \tfrac{t}{T}) - 
\int_{0}^1 \bar s(u) \, du =  \frac{1}{T} \sum_{t=0}^{T-1} \bar s(\tfrac{t}{T}) - \log Z.
\]
Adding the three terms yields the stated decomposition.
\[
B_T + W_T + q_T = \log \hat Z_T - \log Z .
\]
\end{proof}

\begin{lemma}[Decay of quadrature discretization error and score-weight mismatch]\label{lem:quadrature-error}\label{lem:weighting-error}
    If the annealing configuration is $V\!$-regular
    (\cref{cond:v-reg}) and the annealed process is $V$-locally stationary (\cref{def:local-stat}),
    then for all $T\geq 1$,
      \[|q_T| + \mathbb E|W_T| \leq \frac{1}{T}\bigg( L_s  m_{T}(1, 0) + L_s(\tfrac{2C_\gamma}{Z_{\inf}})  + L_\gamma L_\varphi^2 (C_S+L_S)   \bigg).\]
      where $Z_{\inf}$ and $L_s$ are as defined in \cref{lem:Z-prop} and \cref{lem:reparam-score} respectively.
\end{lemma}
\begin{proof}
The two terms are bounded individually.
The first term $|q_T|$ is the error of a left Riemann sum of
the function $\bar s(u) = \mathbb E[s(u, X_{\varphi(u)})]$,
which is $L_{\bar s}$-Lipschitz by \cref{lem:zdot-lipschitz}.
The error of the left Riemann sum of an $L_{\bar s}$-Lipschitz function 
with $T$ equal subintervals over $[0,1]$ is bounded above by 
$\frac{L_{\bar s}}{T}$, as shown below.
\[
\left| \frac{1}{T} \sum_{t=0}^{T-1} \bar s (\tfrac t T) -  \int_{0}^1 \bar s(u) du \right|
&\leq \sum_{t=0}^{T-1} \int_{\tfrac{t}{T}}^{\tfrac{t+1}{T}} \left|  \bar s (\tfrac t T) -   \bar s(u) \right| \, du\\
&\leq  \sum_{t=0}^{T-1} \int_{\tfrac{t}{T}}^{\tfrac{t+1}{T}} L_{\bar s} |\tfrac t T - u | du\\
&\leq  \sum_{t=0}^{T-1} \int_{\tfrac{t}{T}}^{\tfrac{t+1}{T}} \frac{L_{\bar s}}{T}  du\\
&\leq \frac{L_{\bar s}}{T}.
\]
Thus $|q_T| \leq \tfrac{L_{\bar s}}{T}$. 
We now consider the score-weight mismatch $W_T$,
whose modulus we bound using the Lipschitzness of $s$ (\cref{lem:reparam-score}) under
\cref{cond:v-reg}.
\[
|W_T| &= \left| \frac{1}{T} \sum_{t=0}^{T-1}\left( 
 \int_{t}^{t+1}  s(\tfrac{v}{T}, Y_{t}^{(T)}) \, dv  
 - s( \tfrac t T, Y_{t}^{(T)})  \right) \right|
  \leq \frac{1}{T}  \sum_{t=0}^{T-1} \frac{L_s}{T} V(Y_{t}^{(T)}).
\]
We can then use local stationarity to analyze the 
expectation of the bounding expression.
\[
\sum_{t=0}^{T-1} \mathbb E[V(Y_{t}^{(T)})] &\leq \sum_{t=0}^{T-1} 
\mathbb E[V(X_{\beta_{t}})] + \sum_{t=0}^{T-1} |
 \mathbb E[V(X_{\beta_{t}})] - \mathbb E[V(Y_{t}^{(T)})]|.\]
 By \cref{lem:path-integ}, for each $t< T$,
 \(
\mathbb E[V(X_{\beta_{t}})] \leq \frac{C_\gamma}{Z_{\inf}}.
\)
Further, by \cref{def:v-norm} and \cref{def:local-stat}, for each $t< T$,
\[
 | \mathbb E[V(X_{\beta_{t}})] - \mathbb E[V(Y_{t}^{(T)})] | \leq 
  \| \operatorname{Law}(X_{\beta_{t}}) - \operatorname{Law}(Y_{t}^{(T)}) \|_V 
\leq m_{T}(1, 0).
\]
Summing over all $t$, we obtain
\[
\mathbb E|W_T| &\leq \frac{L_s}{T} \left(\frac{C_\gamma}{Z_{\inf}} +  m_{T}(1, 0)\right).
\]
Combining the two terms, we have
\[
|q_T| + \mathbb E|W_T| \leq \frac{1}{T}\bigg( L_s  m_{T}(1, 0) + L_s(\tfrac{2C_\gamma}{Z_{\inf}})  + L_\gamma L_\varphi^2 (C_S+L_S)   \bigg).
\]
\end{proof}

\subsection{\autoref{thm:consistency}: \nameref*{thm:consistency}}
\begin{lemma}[Regularity of centred reparametrized score]\label{lem:centred}
Define the centred reparametrized score $h(u, x) = s(u, x) - \mathbb E[s(u, X_{\varphi(u)})]$.
Under \cref{cond:v-reg},
$\sup_{u\in[0,1]} |h(u, \cdot)|_V<\infty$ and there exist constants $a, c<\infty$ such that
\[
|h(u,x) - h(v,x)| \leq (a V(x)+ c) |u-v|.
\]
\end{lemma}
\begin{proof}
Under \cref{cond:v-reg}, we know $u \mapsto s(u,x)$ and $u \mapsto \bar s(u)$ are Lipschitz
    (by \cref{lem:reparam-score} and \cref{lem:zdot-lipschitz} respectively). Let the latter's Lipschitz constant be denoted $L_{\bar s}$. 
     \[|h(u,x) - h(v,x)| &\leq |s(u,x) - s(v,x)| + |\bar s(u)-\bar s(v)| \\
     &\leq (L_s V(x)+ L_{\bar s}) |u-v|.\]
    Further, we can also show that $h$ is dominated by $V$.
    \[
    \sup_{u\in[0,1]} |h(u,\cdot)|_V &\leq \sup_{u\in[0,1], x\in E} \left( \frac{|s(u, x)|}{V(x)}+ \frac{|\bar s(u)|}{V(x)}\right)\\
     &\leq \sup_{u\in[0,1], x\in E} \varphi'(u) \frac{|S_{\varphi(u)}(x)|}{V(x)} + \sup_{u \in [0,1]} |\bar s(u)|.
    \]
  We use \cref{cond:v-reg} to bound both these terms.
  First, by \cref{cond:sched-reg} and \cref{cond:score-reg},
    \[ \sup_{u\in[0,1], x\in E} \varphi'(u) \frac{|S_{\varphi(u)}(x)|}{V(x)} \leq L_{\varphi} \sup_{\beta \in[0,1]} |S_{\beta}|_V  &\leq L_{\varphi} (L_S+C_S).
    \]
    Further, by \cref{cond:sched-reg}, \cref{cond:score-reg} and \cref{lem:path-integ},
    \[ 
    \sup_{u} |\bar s(u)| &\leq L_{\varphi} \sup_{\beta} \mathbb E[ |S_{\beta}(X_{\beta})|] \leq L_{\varphi}(C_S+L_S) \sup_{\beta} \mathbb E[V(X_\beta)] \leq L_{\varphi}(C_S+L_S) \frac{C_\gamma}{Z_{\inf}}.
    \]
Thus $\sup_u |h(u,\cdot)|_V <\infty$.
\end{proof}

\thmconsistency*

\begin{proof}
  Note that the theorem statement assumes $V\!$-regularity (\cref{cond:v-reg}) and
  local stationarity (\cref{def:local-stat}), and thus \crefrange{lem:error-decomp}{lem:centred} all apply.  
  By the error decomposition in \cref{lem:error-decomp} and the triangle inequality,
     \[
     \mathbb E[|\log \hat Z_T - \log Z|] &\leq \mathbb E[|B_T|] + \mathbb E[ |W_T| ] +|q_T|.
     \]
    \cref{lem:quadrature-error} guarantees the latter two terms vanish as $T\to\infty$  so we focus on the first, i.e., the distributional bias.
    Let $h$ be as defined in \cref{lem:centred}. Then, as defined in \cref{lem:error-decomp},
     \[
     B_T &= \frac{1}{ T}\sum_{t=0}^{T-1}  h(\tfrac{t}{T}, Y_{t}^{(T)}). 
     \]
    Let $w_T$ be a local stationarity window for the annealed process.
    We divide the estimator's terms into $P+1$ disjoint windows, 
    $P= \lfloor \frac{T}{w_T} \rfloor$ of size $w_T$ and the last containing the remainder.
    Let the indexing set of the $b$th block be $J_p$.
    Let $u_p = (p-1) w_T/T$ be the anchor time for each block
    and let the average at this anchor time for $p=1,\dots, P$ be
     \[H_p = \frac{1}{w_T} \sum_{t\in J_p} h(u_p, Y_{t}^{(T)}).\]
     Then, we can split the distributional bias term as
    \[
    B_T = \frac{1}{T} \left( w_T \sum_{p=1}^P  H_p + \sum_{p=1}^P \sum_{t\in J_p}(h(\tfrac{t}{T}, Y_{t}^{(T)}) - h(u_p, Y_{t}^{(T)})) + \sum_{t\in J_{P+1}} h( \tfrac{t}{T}, Y_{t}^{(T)} ) \right) \label{eq:dist-decomp}.
    \]

    We show the convergence of each of these terms separately to zero.
  Starting with the first term, we note $H_p$ is
  an ergodic average of the test function $h(u_p, \cdot)$ over an annealed process segment.
  Define the stationary averages for $p =1, \dots , P$ as
\[ H_p^* = \frac{1}{w_T} \sum_{k=1}^{w_T} h(u_p, X_{\varphi(u_p),k})
= \frac{\varphi'(u_p)}{w_T} \sum_{k=1}^{w_T}  \left( S_{\varphi(u_p)}(X_{\varphi(u_p),k})- \mathbb E[S_{\varphi(u_p)}(X_{\varphi(u_p),k})]\right)
. \]
By the ergodicity assumption, as $T\to\infty$ and $w_T\to\infty$, these stationary averages uniformly converge.
    \[
    \max_{p\leq P} \mathbb E[|H_p^*|] &\leq \sup_{\beta} L_{\varphi} \mathbb E\left|\frac{1}{w_T} \sum_{k=1}^{w_T}  S_{\beta}(X_{\beta,k})
    - \mathbb E[S_{\beta}(X_{\beta,k})]\right| \to 0. \label{eq:ergodic}
    \]    
  By local stationarity (\cref{def:local-stat}), the annealed process ergodic averages $H_p$ uniformly
  converge to the stationary chain average $H_p^*$.
Using \cref{def:v-norm},
  \[
\mathbb E[|H_p|] - \mathbb E[|H_p^*|]
&= \int \left|\frac{1}{w_T}\sum_{k=1}^{w_T} h(u_p, x_k)\right|
\left(\operatorname{Law}\big(Y^{(T)}_{(p-1)w_T}, \dots, Y^{(T)}_{p w_T-1}\big)
- \operatorname{Law}\big(X_{\varphi(u_p),0}, \dots, X_{\varphi(u_p),w_T-1}\big)\right)(dx)\\
&\leq 
\left|\frac{1}{w_T}\sum_{k=1}^{w_T} h(u_p, x_k)\right|_V\!
\cdot \big\|\operatorname{Law}\big(Y^{(T)}_{(p-1)w_T}, \dots, Y^{(T)}_{p w_T-1}\big)
- \operatorname{Law}\big(X_{\varphi(u_p),0}, \dots, X_{\varphi(u_p),w_T-1}\big)\big\|_V.
\]
Local stationarity (\cref{def:local-stat}) implies
\[
\big\|\operatorname{Law}\big(Y^{(T)}_{(p-1)w_T}, \dots, Y^{(T)}_{p w_T-1}\big)
- \operatorname{Law}\big(X_{\varphi(u_p),0}, \dots, X_{\varphi(u_p),w_T-1}\big)\big\|_V
&\leq m_T\big(w_T, |\varphi(u_p) - \beta_{(p-1)w_T}|\big)= m_T(w_T, 0).
\]
The first factor is controlled by $|h(u, \cdot)|_V$, which is bounded by \cref{lem:centred},
\[
\left|\frac{1}{w_T}\sum_{k=1}^{w_T} h(u_p, x_k)\right|_V
= \sup_{x\in E^{w_T}} \frac{\left|\frac{1}{w_T}\sum_{k=1}^{w_T} h(u_p, x_k)\right|}{\sum_{j=1}^{w_T} V(x_j)} 
\leq \frac{1}{w_T}\sup_{x\in E^{w_T}} \frac{\sum_{k=1}^{w_T} |h(u_p,\cdot)|_V\, V(x_k)}{\sum_{j=1}^{w_T} V(x_j)}
= \frac{|h(u_p,\cdot)|_V}{w_T}.
\]
Since $\sup_{u} | h(u, \cdot) |_V<\infty$ by \cref{lem:centred}, the annealed process
ergodic averages $|H_p|$ uniformly converge by local stationarity (\cref{def:local-stat})
to the stationary averages $|H_p^*|$, which in turn uniformly converge to zero (\cref{eq:ergodic}),
    \[\max_{p \leq P} \mathbb E[|H_p|] &\leq \max_{p \leq P} \mathbb E[|H_p^*|]+ \frac{(\sup_{u} | h(u, \cdot) |_V)  m_T(w_T, 0)}{w_T} \to 0.
\]
Thus, the first term in \cref{eq:dist-decomp} vanishes as $T\to\infty$.
    \[
    \frac{w_T}{T}\mathbb E\left|\sum_{p=1}^P H_p \right| \leq \frac{w_T}{T} \sum_{p=1}^P 
    \mathbb E \left| H_p \right|  \leq \frac{P \, w_T}{T} \max_{p\leq P} \mathbb E [|H_p|] \leq  \max_{p\leq P} \mathbb E|H_p|.\]

    We now deal with the second term using the Lipschitzness of $h$ (\cref{lem:centred}).
    For $t\in J_p, |\tfrac{t}{T}- u_p| \leq \tfrac{w_T}{T}$.
    \[
  \frac{1}{T}  \mathbb E \left|
    \sum_{p=1}^P \sum_{t\in J_p}(h(\tfrac{t}{T}, Y_{t}^{(T)}) - h(u_p, Y_{t}^{(T)})) \right|
    &\leq \frac{1}{T} \sum_{p=1}^P \sum_{t\in J_p} | \tfrac t T - u_p| (a \mathbb E[V(Y_{t}^{(T)})]+c)\\
    &\leq \frac{1}{T} \sum_{t=0}^{T-1} \frac{w_T}{T} (a\mathbb E[V(Y_{t}^{(T)})]+c)\\
    &\leq \frac{w_T}{T} \left(a\sup_{t, T}\mathbb E[V(Y_{t}^{(T)})]+c\right).
    \]
We have $\sup_{t, T}\mathbb E[V(Y_{t}^{(T)})] <\infty$ and $V\geq 1$, and by the definition of local stationarity window (\cref{def:local-stat}),
$w_T/T \to 0$. Thus, this term too vanishes as $T\to \infty$.

Finally, we deal with the remainder term using the domination of $h$ (\cref{lem:centred}),
\[
\frac{1}{T} \mathbb E\left|\sum_{t\in J_{P+1}} h(\tfrac{t}{T}, Y_{t}^{(T)})\right| &\leq \frac{1}{T} \sum_{t\in J_{P+1}} \mathbb E\left| h(\tfrac{t}{T}, Y_{t}^{(T)})\right|
\leq \frac{\sup_u | h(u, \cdot) |_V}{T} \sum_{t\in J_{P+1}} \mathbb E[V(Y_{t}^{(T)})].\]
Taking $|J_{P+1}|\leq w_T$, we get 
\[
 \frac{1}{T} \mathbb E\left|\sum_{t\in J_{P+1}} h(\tfrac{t}{T}, Y_{t}^{(T)})\right| &\leq \frac{w_T}{T} \left(\sup_{t,T}\mathbb E[V(Y_{t}^{(T)})]\right) \sup_u | h(u, \cdot) |_V.
\]
This vanishes since $w_T/T \to 0$ as $T\to\infty$.
Thus, recombining the terms, we have shown that
\[
\mathbb E[|B_T|]
\leq 
 \frac{w_T}{T}\mathbb E\left|\sum_{p=1}^P H_p \right|
    +
\frac{1}{T} \mathbb E \left|  \sum_{p=1}^P \sum_{t\in J_p}(h(\tfrac{t}{T}, Y_{t}^{(T)}) - h(u_p, Y_{t}^{(T)})) \right|
+
\frac{1}{T} \mathbb E\left|\sum_{t\in J_{P+1}} h(\tfrac{t}{T}, Y_{t}^{(T)})\right|
\to 0.
\]
Combined with \crefrange{lem:error-decomp}{lem:quadrature-error},
this yields the consistency of $\log\hat Z_T$ in $L^1$. Further, $L^1$ convergence implies convergence in probability.
\end{proof}
\subsection{\autoref{thm:variance-bound}: \nameref*{thm:variance-bound}}\label{app:variance-proof}

\begin{lemma}[Bound and variance of log-density differences]\label{lem:bd-ldd}\label{lem:var-decay}
    For $T\geq 1$, $t\leq T-1$ and $x\in E$, let
    \[f_{t,T}(x) &= \log \gamma_{\varphi((t+1)/T)}(x) - \log \gamma_{\varphi(t/T)}(x).\]
    Under \cref{cond:v-reg}
    and \(C'_\gamma = \sup_{t, T} \mathbb E[V(Y_{t}^{(T)})^{2+\delta}]<\infty\)
    , there exists constant $d_{\gamma}$ such that
    \[ \sup_{t, T} T \cdot |f_{t,T} |_V &\leq {d_{\gamma}},\]
    and a constant $d_v$ such that
    \[
    \sup_{t, T} T^2 \cdot \operatorname{Var}[ f_{t,T} (Y_{t}^{(T)})] &\leq {d_v}.
    \]
\end{lemma}

\begin{proof}
We express the log-density difference as the integral of the score between subsequent annealing parameters,
\[ f_{t,T}(x) &= \log \gamma_{\beta_{t+1}}(x) - \log \gamma_{\beta_{t}}(x) = \int_{\beta_{t}}^{\beta_{t+1}} S_\beta(x) d\beta.\]
Using the Lipschitzness of the score (\cref{cond:score-reg}),
\[
|f_{t,T}(x)| &\leq \int_{\beta_{t}}^{\beta_{t+1}}  [|S_{\beta_{0}}(x)| + L_S V(x)]d\beta.\]
We use the domination of the score (\cref{cond:score-reg}) and
schedule generator Lipschitzness (\cref{cond:sched-reg}) to bound the first term.
\[
\int_{\beta_{t}}^{\beta_{t+1}}  |S_{\beta_{0}}(x)| d\beta 
\leq \int_{\beta_{t}}^{\beta_{t+1}} C_S V(x)d\beta 
\leq (\beta_{t+1}- \beta_{t})C_S V(x) 
\leq \frac{L_{\varphi}  C_S}{T} V(x).
\]
We bound the second term too using the schedule generator's Lipschitzness (\cref{cond:sched-reg}),
\[
\int_{\beta_{t}}^{\beta_{t+1}}  L_S V(x) d\beta 
\leq ({\beta_{t+1}}-{\beta_{t}}) L_S V(x)
 \leq \frac{L_S L_{\varphi}}{T} V(x).
\]
Combining the two terms, the stated bound is obtained with
\[
d_\gamma
= L_{\varphi}(C_S +L_S).
\]

We use this bound along with \(C'_\gamma = \sup_{t, T} \mathbb E[V(Y_{t}^{(T)})^{2+\delta}]<\infty\) to bound the variance.
    \[ 
    \operatorname{Var}[ f_{t,T} (Y_{t}^{(T)})]  &\leq \mathbb E[ |f_{t,T} (Y_{t}^{(T)})|^2 ]
     \leq  |f_{t,T}|_V^2 \,\mathbb E[ V (Y_{t}^{(T)})^2 ]
         \leq \frac{d_\gamma^2 C'_\gamma}{T^2}.
    \]
Thus the statement holds with $d_v = d_\gamma^2 C'_\gamma$.
\end{proof}

\begin{lemma}\label{lem:sigma}
    Define $\Sigma_{t,j,T} = \mathbb E[V(Y_{t+j}^{(T)})| Y_{t}^{(T)}] + \mathbb E[V(Y_{t+j}^{(T)})]$.
    Under \cref{cond:v-reg}
    and \(C'_\gamma = \sup_{t, T} \mathbb E[V(Y_{t}^{(T)})^{2+\delta}]<\infty\),
     $\mathbb E[\Sigma_{t,j,T}^2]\leq 4C'_\gamma$ for all $T$ and $t+j<T$.
\end{lemma}
\begin{proof}
Applying Minkowski's inequality to the random variable $\Sigma_{t,j,T}$, we get
\[
\sqrt{\mathbb E[\Sigma_{t,j,T}^2]} &\leq\sqrt{ \mathbb E\Big[ \big(\mathbb E [V(Y_{t+j}^{(T)})|Y_{t}^{(T)}]\big)^2\Big]} + |\mathbb E[V(Y_{t+j}^{(T)})]|.
\]
We bound the first term using the conditional expectations analogue of Jensen's inequality.
\[
\big(\mathbb E [V(Y_{t+j}^{(T)})|Y_{t}^{(T)}]\big)^2 \leq \mathbb E [(V(Y_{t+j}^{(T)}))^2|Y_{t}^{(T)}] \implies \mathbb E\Big[ \big(\mathbb E [V(Y_{t+j}^{(T)})|Y_{t}^{(T)}]\big)^2\Big] \leq \mathbb E[V(Y_{t+j}^{(T)})^2].
\]
By Jensen's inequality,
\[|\mathbb E[V(Y_{t+j}^{(T)})]| \leq \sqrt{\mathbb E[V(Y_{t+j}^{(T)})^2]}.\]
We combine the two, and apply the $2+\delta$ integrability condition to obtain the stated bound.
\[
\sqrt{\mathbb E[\Sigma_{t,j,T}^2]} &\leq \sqrt{\mathbb E[V(Y_{t+j}^{(T)})^2]} + \sqrt{\mathbb E[V(Y_{t+j}^{(T)})^2]}\\
\mathbb E[\Sigma_{t,j,T}^2] &\leq 4 {\mathbb E[V(Y_{t+j}^{(T)})^2]} \leq 4 {\mathbb E[V(Y_{t+j}^{(T)})^{2+\delta}]}  \leq 4 C'_\gamma.
\]
\end{proof}

\begin{lemma}[Covariance of log-density differences]\label{lem:cov-decay}
    Let $f$ be as defined in \cref{lem:bd-ldd}.
    Under $V\!$-regularity (\cref{cond:v-reg}) and geometric beta-mixing in the $V\!$-norm (\cref{def:beta-mix}),
    along with \(C'_\gamma = \sup_{t, T} \mathbb E[V(Y_{t}^{(T)})^{2+\delta}]<\infty\), 
    there exist $d_c<\infty$ and $\tilde \rho<1$ such that for all $T\geq 1 , t+j \leq T-1$
    \[
        | \operatorname{Cov}[ f_{t,T} (Y_{t}^{(T)}), f_{t+j,T} (Y_{t+j}^{(T)})]| &\leq \frac{d_c \tilde\rho^{j}}{T^2}.
    \]
\end{lemma}

\begin{proof}

We rephrase the covariance in terms of conditional 
expectation using the tower property and conditional
 determinism (``pull-out property''). For random variables 
 $X, Z$ and functions $g,h$, the covariance can be written as follows:
    \[
    \operatorname{Cov}[h(X), g(Z)] &= \mathbb E[( h(X) -\mathbb E [h(X)])( g(Z) -\mathbb E [g(Z))] ]\\
    &= \mathbb E[h(X) ( g(Z) -\mathbb E [g(Z)]) ]\\
     &= \mathbb E[ h(X)  ( \mathbb E[ g(Z)|X] -\mathbb E [g(Z)]) ].
    \]
We apply this to log-density differences along the annealed process, and use \cref{lem:bd-ldd} (which holds under \cref{cond:v-reg})
to bound the covariance.
\[
    |\operatorname{Cov}[ f_{t,T} (Y_{t}^{(T)}), f_{t+j,T} (Y_{t+j}^{(T)})] |
    &\leq \mathbb E\bigg[ |f_{t,T} (Y_{t}^{(T)})| \, |\mathbb E[ f_{t+j,T} (Y_{t+j}^{(T)})|  Y_{t}^{(T)} ] - \mathbb E[ f_{t+j,T} (Y_{t+j}^{(T)})]| \bigg]\\
    &\leq \frac{d_\gamma^2}{T^2} \mathbb E\bigg[ V(Y_{t}^{(T)})  \, \| \operatorname{Law}(Y_{t+j}^{(T)}|  Y_{t}^{(T)} ) - \operatorname{Law}(Y_{t+j}^{(T)})\|_V \bigg].
\]
Let $\Delta_{t,j,T} =\| \operatorname{Law}(Y_{t+j}^{(T)}|  Y_{t}^{(T)} ) - \operatorname{Law}(Y_{t+j}^{(T)})\|_V$.
For probability measures $\mu, \nu$ and every $|g| \leq V$, we have \[ |\mu[g]-\nu[g]|\leq |\mu[g]|+|\nu[g]|\leq |\mu[V]|+|\nu[V]|.\]
Thus, by the definition of $V\!$-norm (\cref{def:v-norm}),
\[
\Delta_{t,j,T} = \| \operatorname{Law}(Y_{t+j}^{(T)}|  Y_{t}^{(T)} ) - \operatorname{Law}(Y_{t+j}^{(T)})\|_V  
&\leq  
\mathbb E[V(Y_{t+j}^{(T)})| Y_{t}^{(T)}] + \mathbb E[V(Y_{t+j}^{(T)})]= \Sigma_{t,j,T}.
\]
Thus for all $p \in[0,1]$, $\Delta_{t,j,T} \leq \Delta_{t,j,T}^p \Sigma_{t,j,T}^{1-p}$ and
\[
\mathbb E\bigg[ V(Y_{t}^{(T)}) \cdot \Delta_{t,j,T}   \bigg] &\leq \mathbb E\bigg[ V(Y_{t}^{(T)}) \cdot \Delta_{t,j,T}^p \cdot \Sigma_{t,j,T}^{1-p} \bigg].
\]
By generalized H{\"o}lder's inequality, for $\tfrac{1}{a} + \tfrac{1}{b} + \tfrac{1}{c}=1$
\[
\mathbb E\bigg[ V(Y_{t}^{(T)}) \cdot \Delta_{t,j,T}^p \cdot \Sigma_{t,j,T}^{1-p} \bigg] &\leq \bigg(\mathbb E\Big[V(Y_{t}^{(T)})^a\Big]\bigg)^{1/a} \bigg(\mathbb E\Big[\Delta_{t,j,T}^{pb}\Big]\bigg)^{1/b}\bigg(\mathbb E\Big[\Sigma_{t,j,T}^{(1-p)c}\Big]\bigg)^{1/c}.
\]
Since we have bounds on $\mathbb E[V(Y_{t}^{(T)})^{2+\delta}]$, $\mathbb E[\Delta_{t,j,T}]$ (\cref{def:beta-mix}) and $\mathbb E[\Sigma_{t,j,T}^2]$ (\cref{lem:sigma}), we set $a= 2+\delta$, $pb =1$ and $(1-p)c = 2$.
Solving, we get $p= \frac{\delta}{2+\delta}$.

Finally, combining and using geometric beta-mixing (\cref{def:beta-mix}) we get
\[
 |\operatorname{Cov}[ f_{t,T} (Y_{t}^{(T)}), f_{t+j,T} (Y_{t+j}^{(T)})] | &\leq \frac{d_{\gamma}^2}{T^2} (C_\gamma')^{1/(2+\delta)} \cdot (\mathcal B_V(j))^{\delta/(2+\delta)} \cdot (4C_\gamma')^{1/(2+\delta)}\\
 &\leq 
 (4C_\gamma')^{2/(2+\delta)} \, 
 C_b^{\delta/(2+\delta)} \, d_{\gamma}^2
 \frac{\big(\rho^{\delta/(2+\delta)}\big)^j}{T^2}.
\]
Thus we obtain the required expression with $\tilde \rho = \rho^{\delta/(2+\delta)}$.
\end{proof}

\thmvarbound*
\begin{proof}
Under $V\!$-regularity (\cref{cond:v-reg}),
\(C'_\gamma = \sup_{t, T} \mathbb E[V(Y_{t}^{(T)})^{2+\delta}]<\infty\),
and geometric beta-mixing in the $V\!$-norm (\cref{def:beta-mix}), we can use \cref{lem:var-decay} and \cref{lem:cov-decay}
    to bound the variance of $\log \hat Z_T$, a sum of log density differences.
    \[
    \operatorname{Var}\left[\sum_{t = 0}^{T-1} f_{t,T} (Y_{t}^{(T)})\right] &= 
    \sum_{t = 0}^{T-1} \operatorname{Var}[f_{t,T} (Y_{t}^{(T)})] + 2\sum_{t = 0}^{T-1} \sum_{t' = t+1}^{T-1} \operatorname{Cov}[f_{t,T} (Y_{t}^{(T)}), f_{t',T} (Y_{t'}^{(T)})]
    \\
    &\leq \frac{1}{T^2} \left(\sum_{t=0}^{T-1} d_v+ 2\sum_{t=1}^T \sum_{j=0}^{T-1-t} d_c \tilde\rho^{j} \right)\\
    &\leq \frac{1}{T^2} \left(\sum_{t=0}^{T-1} d_v+ 2\sum_{t=1}^T \sum_{j=0}^{\infty} d_c \tilde\rho^{j} \right)\\
    &\leq \frac{1}{T} \left( d_v+  \frac{2 d_c}{1- \tilde \rho} \right).
    \]
Thus we get the stated expression with $c_3 = d_v+  \tfrac{2 d_c}{1- \tilde \rho}$.
\end{proof}

\subsection{\autoref{thm:bias-decay}: \nameref*{thm:bias-decay}}\label{app:bias-proof}
\thmbiasdecay*

\begin{proof}
Define the centred ergodic average of the score as follows:
\[
E_T &= \frac{1}{ T}\sum_{t=0}^{T-1}  \bigg(s(\tfrac{t}{T}, Y_{t}^{(T)}) 
- \mathbb E [s (\tfrac{t}{T}, Y_{t}^{(T)})]\bigg).
\]
Under \cref{cond:v-reg}, we can apply \cref{lem:error-decomp} to split the error in previously defined terms.
\[
\log \hat Z_T -\log Z &= (B_T-E_T)+ E_T + W_T+ q_T \label{eq:bias}\\
\mathbb E[\log \hat Z_T] - \log Z &= \mathbb E[B_T-E_T] + \mathbb E[E_T]  + \mathbb E[W_T] + q_T\\
|\mathbb E[\log \hat Z_T] - \log Z| &\leq \mathbb E|B_T-E_T| + |\mathbb E[E_T]| + \mathbb E|W_T| +|q_T|\label{eq:bias-decomp}.
\]
The second term is zero by the definition of $E_T$. 
Applying \cref{lem:quadrature-error} using \cref{cond:v-reg}, 
we have that the third and fourth terms vanish as $T\to \infty$.

We note that the first term is deterministic:
\[
B_T- E_T &=  \frac{1}{ T}\sum_{t=0}^{T-1}  \bigg(s(\tfrac{t}{T}, Y_{t}^{(T)}) 
        - \mathbb E \left[s\left(\tfrac{t}{T}, X_{\varphi(t/T)} \right)\right] \bigg) 
        - \frac{1}{ T}\sum_{t=0}^{T-1}  \bigg(s(\tfrac{t}{T}, Y_{t}^{(T)}) 
- \mathbb E [s (\tfrac{t}{T}, Y_{t}^{(T)})]\bigg)\\
    &=  \frac{1}{T} \sum_{t=0}^{T-1} \varphi'(\tfrac{t}{T}) \bigg(\mathbb E \left[S_{\varphi(t/T)} (Y_{t}^{(T)}) - S_{\varphi(t/T)}\left(X_{\varphi(t/T)}\right)\right] \bigg).
    \]
By \cref{cond:sched-reg}, $\varphi'(\tfrac{t}{T}) \leq L_{\varphi}$, and by \cref{def:v-norm},
    \[
    \left| \mathbb E \left[S_{\varphi(t/T)} (Y_{t}^{(T)}) - S_{\varphi(t/T)}\left(X_{\varphi(t/T)}\right)\right] \right| 
    \leq |S_{\varphi(t/T)} |_V \|  \operatorname{Law}(Y^{(T)}_{t}) - \operatorname{Law}(X_{\varphi(t/T)}) \|_V .\]
Further, by \cref{cond:score-reg},
    \(
    |S_{\varphi(t/T)} |_V \leq (C_S+L_S)
    \)
    and by \cref{def:local-stat}, \(\|  \operatorname{Law}(Y^{(T)}_{t}) - \operatorname{Law}(X_{\varphi(t/T)}) \|_V\leq m_T(1,0)\).
    Thus,
    \[
    |B_T-E_T| &\leq L_{\varphi} (C_S+L_S)  m_{T}(1, 0) \label{eq:bbd}.\]

Finally, plugging this into \cref{eq:bias-decomp}
and retrieving the constant of decay for the last two terms from \cref{lem:quadrature-error},
we obtain the bound in the theorem statement with the following constants.
\[c_1 &= L_s(\tfrac{2C_\gamma}{Z_{\inf}})  + L_\gamma L_\varphi^2 (C_S+L_S)   \\
c_2 &= L_{\varphi} (C_S+L_S)+ L_s.
\]

\end{proof}

\subsection{\autoref{thm:clt}: \nameref*{thm:clt}}

We use the central limit theorem for partial sums of continuous-in-time functions
of locally stationary process from \cite{truquet}, with $j=1$.

\begin{lemma}[{\citealp[Proposition~4]{truquet}}]\label{lem:truquet-clt}
Let $(Y^{(T)})_{T=1}^\infty$ be a triangular array of Markov chains
locally stationary (\cref{def:local-stat})
and geometrically beta-mixing (\cref{def:beta-mix}) in the $V\!$-norm. 
Let $f:[0,1]\times  E \to \mathbb R$ be a measurable function continuous with respect to its first argument and for some $\delta>0$, 
$$\sup_{u \in [0,1], x\in  E} \frac{|f(u, x)|^{2+\delta}}{V(x)} <\infty.$$
Then
\[
\frac{1}{\sqrt{T}} \sum_{t=0}^{T-1} \left( f(\tfrac{t}{T}, Y^{(T)}_t) -\mathbb E[f(\tfrac{t}{T}, Y^{(T)}_t)] \right) \stackrel{d}{\to} \mathcal N\left(0, \sigma^2_f \right),
\]
where 
\[\sigma^2_f = \int_{0}^1 \sum_{k\in \mathbb Z} \operatorname{Cov}\left[ f\left(u, X_{\varphi(u), 0}\right), f\left(u, X_{\varphi(u),k}\right)\right]du .\]
\end{lemma}

\thmclt*

\begin{proof}
Let $B_T$, $W_T$ and $q_T$ be as defined in \cref{lem:error-decomp} and recall
from the proof of \cref{thm:bias-decay},
\[
E_T &= \frac{1}{ T}\sum_{t=0}^{T-1}  \bigg(s(\tfrac{t}{T}, Y_{t}^{(T)}) 
- \mathbb E [s (\tfrac{t}{T}, Y_{t}^{(T)})]\bigg).
\]
Under \cref{cond:v-reg}, we get the following decomposition of the error via \cref{lem:error-decomp}:
\[
     \log \hat Z_T - \log Z  &= E_T + (B_T-E_T) +W_T + q_T.
\]

    We can apply \citet{truquet}'s CLT (\cref{lem:truquet-clt}) to the ergodic average term $E_T$ by showing
    the test function
    $u \mapsto s(u,x)= \varphi'(u) S_{\varphi(u)}(x)$ is continuous for all $x\in E$ and $u \in [0,1]$.

Since $u \mapsto \varphi(u)$ and $\beta \mapsto S_\beta(x)$ are continuous by \cref{cond:v-reg},
 the composition $u \to S_{\varphi(u)}$ is continuous. By \cref{cond:sched-reg},
$u \mapsto \varphi'(u)(x)$ is continuous too, and hence so is the product $u \mapsto \varphi'(u) S_{\varphi(u)}(x)$. 
Further, by the score domination assumption in the theorem statement,
\[\sup_{u,x} \tfrac{{|s(u,x)|}^{2+\delta}}{V(x)} \leq L_{\varphi}^{2+\delta} \sup_{u,x} \tfrac{|S_{\varphi(u)}(x)|^{2+\delta}}{V(x)} < \infty.
\]
Thus, all conditions of \cref{lem:truquet-clt} are satisfied and
we get the convergence in distribution of the
centred ergodic average,
\[\sqrt{T} E_T \stackrel{d}{\to} \mathcal N(0, \sigma_s^2),\]
where 
\[
    \sigma_s^2 &= \int \sum_{k\in \mathbb Z} \operatorname{Cov}[\varphi'(u) S_{\varphi(u)}(X_{\varphi(u), 0}), \varphi'(u) S_{\varphi(u)}(X_{\varphi(u), k})] du
     = \mathbb V(\mathcal A).
\]

Under $V\!$-regularity (\cref{cond:v-reg}) and local stationarity (\cref{def:local-stat}), \cref{thm:bias-decay} holds.
Using the bound on $|B_T-E_T|$ in \cref{eq:bbd} of the proof of \cref{thm:bias-decay}
and $m_T(1,0) = o(\tfrac{1}{\sqrt T})$,
\[
\sqrt{T} |B_T-E_T| &\to 0.\]
Further, \cref{lem:quadrature-error} applies under \cref{cond:v-reg}, 
guaranteeing convergence in distribution of the last two terms.
\[
\sqrt{T}\mathbb E|W_T| &\to 0 \implies \sqrt{T} W_T \stackrel{d}{\to} 0,\\
\sqrt{T} q_T &\to 0.
\]
By Slutsky's theorem, we add these to the ergodic average term to get
\[\sqrt{T}(\log \hat Z_T - \log Z) \stackrel{d}{\to}  \mathcal N(0, \mathbb V(\mathcal A)).\]

\end{proof}

\section{Proofs for sufficient conditions and examples}
\subsection{\autoref{thm:local-stat} and \autoref{thm:beta-mix}}

We denote the law of the annealed process on $\left( E^{T}, \mathcal E^{\otimes T}\right)$ as
 $\Psi^{(T)}$. For $0\leq t \leq j \leq T$, we denote the law of the subsequence
  $\left(Y^{(T)}_t, Y^{(T)}_{t+1}, \dots, Y^{(T)}_{j}\right)$ by $\Psi^{(T)}_{t:j}$.
  When $t=j$ we denote it by $\Psi_t^{(T)}$.

\cref{thm:local-stat} is an adapted version of \citet[Theorem~3(2.)]{truquet}.
The result in Truquet requires four conditions: assumption F1 ($m$-step 
uniform drift), F2 ($m$-step uniform minorization),  F3 (Lipschitzness of kernel family in $V$-norm), along with
an additional condition requiring the kernel family's Lipschitzness in TV distance.
We use \cref{cond:drift} and \cref{cond:minorization} as stronger, one-step versions of 
assumptions F1 and F2 respectively. 
\cref{cond:kernel-cont-new} simultaneously satisfies both required kernel family Lipschitzness conditions.
\citet[Theorem~3(2.)]{truquet} does not specify 
the modulus' dependence on $w$, which is sufficient for our convergence results.
However, consistent estimation of stationary functionals
(for example for estimating the one-step autocorrelation in \cref{alg:dais})
requires an increasing 
window (\cref{thm:ls-consistency} in \cref{app:methods}), so we make the modulus's dependence
on $w$ explicit.

We start by adapting a result from \cite{hairerAnotherLookHarris2008}, 
which ensures a kernel satisfying a drift and minorisation 
condition with $V$ is a contraction in a norm equivalent to the $V\!$-norm.

\begin{lemma}[Contraction in equivalent norm]\label{lem:contraction}\label{lem:norm-conv}
    Let the kernel family $K_\beta$ satisfy \cref{cond:geom-erg} with $(V, 
    \lambda, b, \epsilon, \nu, d)$. 
    Let $\mu, \nu$ be probability measures 
    such that $\mu [V] < \infty, \nu [V] < \infty$. Then, there exist $
    (\rho, \xi) \in (0,1)^2$ depending only on $\lambda, b, 
    \epsilon, d$ such that $V_{\xi} = 1+ \xi(V-1)$ and for all $\beta \in [0,1]$,
    \[ \|\mu K_\beta - \nu K_\beta \|_{V_{\xi}} &\leq \rho \| \mu - \nu \|_{V_{\xi}} \qquad \text{and}\qquad
     \|\mu - \nu\|_{V} \leq \frac{1}{\xi} \|\mu - \nu\|_{V_{\xi}}.\]
\end{lemma}

\begin{proof}
    The first statement on contraction 
    follows by \citet[Theorem~1.3]{hairerAnotherLookHarris2008}.
    We note that $\xi V \leq V_{\xi}$ and
    use the $V\!$-norm definition from \cref{lem:v-norm} to obtain
\[
     \xi \int V(x) \left| \frac{d \mu}{d \lambda}(x) - \frac{d \nu}
     {d \lambda}(x)\right| \lambda(dx) &\leq \int V_{\xi}(x) \left| 
        \frac{d \mu}{d \lambda}(x) - \frac{d \nu}{d \lambda}(x)\right| 
        \lambda(dx) \\
     \implies  \xi \|\mu - \nu\|_{V} &\leq \|\mu - \nu\|_{V_{\xi}}.
\]
\end{proof}

The following result corresponds to \citet[Theorem~3(1.)]{truquet}.

\begin{lemma}[Marginal local stationarity]\label{lem:marginal-ls}
Under \cref{cond:v-reg,cond:geom-erg}, with $(\rho,\xi)$ from \cref{lem:contraction}, for all $T$ and $0\leq t\leq T$,
\[ \|\Psi^{(T)}_t - \tilde\gamma_{\beta_t}\|_V \leq \frac{L_\gamma L_\varphi}{\xi(1-\rho)}\,\frac1T. \]
\end{lemma}
\begin{proof}
Let $e_t = \|\Psi^{(T)}_t - \tilde\gamma_{\beta_t}\|_{V_\xi}$. 
Since $\Psi_t^{(T)} = \Psi_{t-1}K_{\beta_t}$ and
$\tilde\gamma_{\beta_t} = \tilde\gamma_{\beta_t}K_{\beta_t}$,
\[ \Psi_t^{(T)} - \tilde\gamma_{\beta_t} = (\Psi_{t-1}^{(T)} -
\tilde\gamma_{\beta_{t-1}})K_{\beta_t} + (\tilde\gamma_{\beta_{t-1}}
- \tilde\gamma_{\beta_t})K_{\beta_t}. \]
By the triangle inequality,
\[
\|\Psi^{(T)}_t - \tilde\gamma_{\beta_t}\|_{V_\xi} &\leq \|(\Psi_{t-1}^{(T)}
- \tilde\gamma_{\beta_{t-1}})K_{\beta_t}\|_{V_\xi} + \|(\tilde\gamma_{\beta_{t-1}} 
- \tilde\gamma_{\beta_t})K_{\beta_t}\|_{V_\xi}.
\]
Using \cref{lem:contraction}, we get
\[
\|\Psi^{(T)}_t - \tilde\gamma_{\beta_t}\|_{V_\xi} &\leq \rho \|\Psi_{t-1}^{(T)} - 
\tilde\gamma_{\beta_{t-1}}\|_{V_\xi} + \rho \|\tilde\gamma_{\beta_{t-1}}^{(T)} - \tilde\gamma_{\beta_t}\|_{V_\xi}.
\]
Since $V_\xi\leq V$ and \cref{cond:v-reg} holds,
we can use 
the Lipschitzness of the path in the $V\!$-norm
(\cref{lem:lipschitz-path}) and $|\beta_t - \beta_{t-1}|\leq L_\varphi/T$ (\cref{cond:sched-reg}),
to bound the second term and obtain
\[ \|\Psi^{(T)}_t - \tilde\gamma_{\beta_t}\|_{V_\xi} \leq \rho\, \|\Psi^{(T)}_{t-1} - \tilde\gamma_{\beta_{t-1}}\|_{V_\xi} + \frac{\rho L_\gamma L_\varphi}{T}. \]
Since at $t=0$, $\Psi_0^{(T)} = \tilde\gamma_{\beta_0}$ (\cref{alg:ais}), $\|\Psi^{(T)}_0 - \tilde\gamma_{\beta_0}\|_{V_\xi} = 0$, hence 
unrolling the recursion and bounding it by the infinite geometric series, we get
$\|\Psi^{(T)}_t - \tilde\gamma_{\beta_t}\|_{V_\xi} \leq \frac{L_\gamma L_\varphi}{(1-\rho) T}$. 
Finally, we use \cref{lem:norm-conv} to convert back into the $V\!$-norm and obtain
\[ \|\Psi^{(T)}_t - \tilde\gamma_{\beta_t}\|_V \leq \frac{L_\gamma L_\varphi}{\xi(1-\rho)}\,\frac1T. \]
\end{proof}

\textbf{Notation:} We define the following notation for product measures and kernels. 
For Markov kernels $K_1,\dots,K_w$ from $(E,\mathcal E)$ to itself, define the
tensor-product Markov kernel from $(E,\mathcal E)$ to $(E^w,\mathcal E^{\otimes w})$ for $x\in E,\ B\in\mathcal E^{\otimes w}$
\citep[Proposition~1.2.9]{douc2018markov} as
\[
(K_1\otimes\cdots\otimes K_w)(x,B)=\int K_1(x,dy_1)\int K_2(y_1,dy_2)\cdots
\int K_w(y_{w-1},dy_w)\,\mathds 1_B(y_1,\dots,y_w).
\]

For a probability measure $\mu$ on $(E^d,\mathcal E^{\otimes d})$ and a tensor-product Markov kernel
$K$ from $(E,\mathcal E)$ to $(E^w,\mathcal E^{\otimes w})$, we define the tensor-product probability measure
on $(E^{d+w},\mathcal E^{\otimes(d+w)})$,
via the expectations
of $\mathcal E^{\otimes(d+w)}$-measurable, non-negative $f$ as
\[
(\mu\otimes K)[f] &=\int \mu(dx) \int K(x_d, dy) f(x,y).
\]

\begin{lemma}[$w$-step cumulative drift]\label{lem:cum-drift}
Let the Markov kernels $K_1,\dots, K_w$ uniformly satisfy
 a drift condition,
 i.e, there exist
$V: E \to [1,\infty)$, $\lambda <1, b<\infty$, such that for all $x\in E$ and $i= 1, \dots, w$,
 \[
 K_i V(x) = \int K_i(x, dy)V(y) \leq \lambda V(x) +b \label{eq:uniform-drift}.
 \]
Then for $w\geq 1$, and $x \in E$,
    $$ 
    \int K_1(x, dy_1) \int K_2(y_1, dy_2) \dots \int
    K_w(y_{w-1}, dy_w)
    \left( \sum_{i=1}^w V(y_i) \right) \leq \frac{\lambda}{1-\lambda} V(x) 
    + \frac{bw}{1-\lambda}.$$
\end{lemma}

\begin{proof}
We can apply the drift condition to bound the
conditional expectation after one step
in terms of the starting position. For each $i\leq w$,
by the uniform drift condition,
\[
K_{{i}} V(y_{i-1}) \leq \lambda V(y_{i-1}) + b. \label{eq:one-step}
\]
We use this to bound the $i$-th term.
\[
\int\!K_1(x, dy_1) \dots \int\!
    K_w(y_{w-1}, dy_w)
    V(y_i) &= \int\!K_1(x_d, dy_1) \dots \!\int\!
    K_i(y_{i-1}, dy_i)
    V(y_i)\\
    &\leq\lambda  \int\!K_1(x_d, dy_1) \dots \!\int\!
    K_i(y_{i-2}, dy_{i-1})
    V(y_{i-1}) +b.
\]
Unrolling the recursion and bounding by the infinite geometric series, we get 
\[
\int\!K_1(x, dy_1) \dots \!\int\!
    K_i(y_{i-1}, dy_i)
    V(y_i)
    &\leq \lambda^i V(x) + b \left(\sum_{j=0}^{i-1} \lambda^{j} \right) 
    \leq \lambda^i V(x) + \frac{b}{1-\lambda}.
\]
Summing up all $w$ terms,
and bounding the coefficient of $V(x)$
by the infinite geometric series,
we obtain the desired result.
\end{proof}

\begin{lemma}\label{lem:quasi-conv}
    Let $\mu$ be a probability measure on $(E^d, \mathcal E^{\otimes d})$, and $P, Q$ be Markov kernels $E \times E \to \mathbb R_+$. Let $V\geq1$ and $L_K\geq 0$ be measurable functions such that for all $x \in E$,
    \[
    \|P (x, \cdot)- Q(x, \cdot)\|_V \leq L_K(x),
    \]
    then
    \[
    \| \mu \otimes P - \mu \otimes Q \|_V &\leq \mu \left[ \left( 1 + \sum_{i=1}^d V(x_i) \right) L_K(x_d) \right].
    \]
\end{lemma}
\begin{proof}
For $x\in E^d$, let
$W(x)=  \sum_{i=1}^d V(x_i)$,
and let $f: E^{d+1} \to \mathbb R$ with $|f|_V \leq 1$.
Then for $x\in E^d, y \in E$,
\[
|f(x, y)| \leq W(x)+ V(y) \leq [1+ W(x)]V(y) \implies
|f(x, \cdot)|_V \leq 1+W(x).
\]
Then, taking the difference of
expectations w.r.t. the two product measures,
\[
|(\mu \otimes P)[f] - (\mu \otimes Q)[f]| 
&= \left|\int \mu(dx)
\int P(x_d, dy) f(x,y) - \int \mu(dx) \int Q(x_d, dy)f(x,y) \right|\\
&\leq \int \mu(dx)
\left|\int P(x_d, dy)f(x,y) -\int Q(x_d, dy)f(x,y)\right|.\]
By the definition of $V$-norm (\cref{def:v-norm}), 
\[
\left|\int P(x_d, dy)f(x,y) - \int Q(x_d, dy)f(x,y)\right| &\leq  |f(x, \cdot) |_V\, \|P(x_d, \cdot)-Q(x_d, \cdot)\|_V \\
&\leq [1+ W(x)] L_K(x_d). 
\]
We then plug this back in
and take the supremum over all $f$
with $|f|_V\leq 1$
to obtain the bound on 
the $V$-norm (\cref{def:v-norm}),
\[
 \| \mu \otimes P - \mu \otimes Q \|_V  &\leq \int \mu(dx)\,\left(1+  \sum_{i=1}^d V(x_i) \right)  L_K(x_d).
\]
\end{proof}

\begin{lemma}[Quasi-data processing inequality (quasi-DPI)]\label{lem:quasi-DPI}
   Let $V: E \to [1,\infty)$ and for $x\in E^d$, define
   $W(x) = \sum_{i=1}^d V(x_i)$.
    Let $\mu, \nu$ be probability measures on $(E^d, \mathcal E^{\otimes d})$ 
   such that $\mu[W]< \infty$ and $\nu[W]<\infty$.
   Further, let $Q_{1:w} = K_{1}\otimes \dots \otimes K_w$ be a 
   product Markov kernel $E \times E^w \to \mathbb R_+$ consisting of Markov kernels $K_i: E \times E \to \mathbb R_+$ for $i=1,\dots, w$
   uniformly
   satisfying the uniform drift condition
   as stated in \cref{eq:uniform-drift} for some
   $V: E \to [1,\infty)$, $\lambda <1, b<\infty$
   . Then,
   \[ \|\mu \otimes Q_{1:w} - \nu \otimes Q_{1:w} \|_V &\leq  \frac{1}{1-\lambda} \left(1 + \frac{bw}{d}\right) \|\mu- \nu\|_V.\]
\end{lemma}

\begin{proof}
    Let $f: E^{d+w}\to\mathbb R$ be a function such that $|f|_V\leq 1$. Then,
    \[
 |(\mu \otimes Q_{1:w})[f] - (\nu \otimes Q_{1:w})[f]|
 &= \left| \int \mu(dx) \int Q_{1:w}(x_d, dy) f(x, y)- \int \nu(dx) \int Q_{1:w}(x_d, dy) f(x, y) \right|.
\]
Define the inner expectation,
    \[g(x) &= \int Q_{1:w}(x_d, dy) f(x, y).\]
Then by the definition of $V$-norm (\cref{def:v-norm}),
\[
 |(\mu \otimes Q_{1:w})[f] - (\nu \otimes Q_{1:w})[f]|
&\leq |g|_V \|\mu -\nu \|_V \label{eq:fg}.
\]
We now attempt to bound $|g|_V$.
For $x\in E^d, y\in E^w$, we have by $|f|_V \leq 1$,
    \[|f(x, y)| \leq \sum_{i=1}^{d} V(x_i) + \sum_{i=1}^{w} V(y_i).\]
Then, the inner absolute expectation follows
    \[
\int Q_{1:w}(x_d, dy) |f(x,y)| &\leq \int Q_{1:w}(x_d, dy) \left(\sum_{i=1}^{d} V(x_i) + \sum_{i=1}^{w} V(y_i)\right).
\]
Since the kernels of $Q_{1:w}$ satisfy
a uniform drift condition, by \cref{lem:cum-drift},
we have for all $x_d\in E$,
\[
 \int Q_{1:w}(x_d, dy) \sum_{i=1}^{w} V(y_i) &\leq 
 \frac{\lambda}{1-\lambda} V(x_d) + \frac{bw}{1-\lambda}.
\]
Combining, we get using $\lambda < 1$,
\[
|g(x)| &\leq \sum_{i=1}^{d-1} V(x_i) 
+ \frac{1}{1-\lambda} V(x_d) + \frac{bw}{1-\lambda}
\leq \frac{1}{1-\lambda}\sum_{i=1}^{d} V(x_i) + \frac{bw}{1-\lambda}.
\]
Further, since $V\geq 1$,
\[
|g(x)| &\leq \frac{1}{1-\lambda} \sum_{i=1}^{d} V(x_i) \left(1+ \frac{bw}{d}\right) \implies |g|_V \leq \frac{1}{1-\lambda} \left(1+ \frac{bw}{d}\right).
\]
Inserting this back into \cref{eq:fg}
and 
taking the supremum over all $f$ with $|f|_V\leq 1$,
by \cref{def:v-norm}
we obtain the required bound,
\[
\|\mu \otimes Q_{1:w} - \nu \otimes Q_{1:w} \|_V &\leq  \frac{1}{1-\lambda} \left(1 + \frac{bw}{d}\right) \|\mu- \nu\|_V.
\]
\end{proof}

\thmlocalstat*
\begin{proof}

Fix $T\geq 1$.
Define the product kernels
\[
Q_{t+1:t+j} = K_{\beta_{t+1}}\otimes K_{\beta_{t+2}} \dots \otimes K_{\beta_{t+j}}.
\]

We have the $w$-dimensional measures corresponding to
the annealed process, and the stationary chain.
\[
\Psi &= \operatorname{Law}(Y^{(T)}_t) \otimes Q_{t+1:t+w-1},\\
\Gamma &= \tilde \gamma_{\beta} \otimes K_{\beta}^{\otimes (w-1)}.
\]
We introduce the following telescoping series of $w-1$ intermediate measures.
\[
\nu_{0} &= \tilde \gamma_{\beta} \otimes Q_{t+1:t+w-1}\\
\nu_{1} &= \tilde \gamma_{\beta} \otimes K_{\beta} \otimes Q_{t+2:t+w-1}\\ 
\nu_{i} &= \tilde \gamma_{\beta} \otimes K_{\beta}^{\otimes i} \otimes Q_{t+i+1:t+w-1}\\\vdots\\
\nu_{w-2} &= \tilde \gamma_{\beta} \otimes K_{\beta}^{\otimes w-2} \otimes K_{\beta_{t+w-1}}\\
\nu_{w-1} &= \tilde \gamma_{\beta} \otimes K_{\beta}^{\otimes w-1} = \Gamma.
\]
We have by the triangle inequality,
\[
\|\Psi - \Gamma \|_{V} &\leq \|\Psi - \nu_0\|_V + \sum_{i=0}^{w-2} \|\nu_{i} - \nu_{i+1} \|_V.
\label{eq:telescope}\]

We bound the first term in terms of the initial marginals
using the quasi-data processing inequality (\cref{lem:quasi-DPI}), 
which holds due to the uniform drift in \cref{cond:drift}.
\[
\|\Psi - \nu_0\|_V &\leq \frac{1}{1-\lambda} \left(1 + \frac{b(w-1)}{1}\right) \|\operatorname{Law}(Y^{(T)}_t) - \tilde \gamma_{\beta}\|_V .\]
Using the triangle inequality, 
\[
\|\operatorname{Law}(Y^{(T)}_t) - \tilde \gamma_{\beta}\|_V &\leq 
\|\operatorname{Law}(Y^{(T)}_t) - \tilde \gamma_{\beta_t}\|_V
+ \| \tilde \gamma_{\beta_t} - \tilde \gamma_{\beta}\|_V.
\]
First, by marginal local stationarity (\cref{lem:marginal-ls}), we have
\[
\|\operatorname{Law}(Y^{(T)}_t) - \tilde \gamma_{\beta_t}\|_V &\leq
 \frac{L_\gamma L_\varphi}{\xi(1-\rho)}\,\frac1T.
\]
Further, by the Lipschitzness of the path under \cref{cond:v-reg} (\cref{lem:lipschitz-path})
\[
 \| \tilde \gamma_{\beta_t} - \tilde \gamma_{\beta}\|_V \leq L_{\gamma}|\beta - \beta_t|.
\]
Combining, we get the following bound.
\[
  \|\Psi - \nu_0\|_V &\leq  \frac{L_\gamma \max\{1, L_\varphi\}}{\xi(1-\rho)} \frac{(b+1)}{1-\lambda} w \left[ \left|\beta - \beta_t\right| + \frac{1}{T} \right].
\]

Having dealt with the first term of \cref{eq:telescope},
we now look at the other terms. First, denoting $\tilde \gamma_{\beta} \otimes K_{\beta}^{\otimes j} =: \Gamma_\beta^{(j+1)}$ we observe that subsequent 
measures share a common kernel in the end.
\[
\nu_j  &= \Gamma_\beta^{(j+1)} \otimes K_{\beta_{t+j+1}} \otimes Q_{t+j+2:t+w-1},\\
\nu_{j+1} &= \Gamma_\beta^{(j+1)} \otimes K_{\beta} \otimes Q_{t+j+2:t+w-1}.
\]
We can use the quasi-DPI (\cref{lem:quasi-DPI}) again to get rid of this common product kernel:
\[
\|\nu_j - \nu_{j+1}\|_V &\leq \frac{1}{1-\lambda}\left(1 + \frac{b(w-j-2)}{j+2}\right)  \|\Gamma_\beta^{(j+1)} \otimes K_{\beta_{t+j+1}}  - \Gamma_\beta^{(j+1)} \otimes K_{\beta}\|_V.
\]
Next we use kernel continuity (\cref{cond:kernel-lip-cont})  along with \cref{lem:quasi-conv} to deal with
the mismatched kernel after a common starting measure.
\[
\|  \Gamma_\beta^{(j+1)} \otimes K_{\beta_{t+j+1}}  -  \Gamma_\beta^{(j+1)} \otimes K_{\beta}\|_V
&\leq | \beta - \beta_{t+j+1}| \,  \Gamma_\beta^{(j+1)} \left[ \left( 1 + \sum_{k=1}^{j+1} V(x_k) \right) L_K(x_{j+1}) \right].
\]
By \cref{cond:kernel-lip-integ}, we have
\(\sup_{k\leq j} \mathbb E[ L_K(X_{\beta,j}) V(X_{\beta,k})] \leq C_K.\)
Hence we get the bound,
\[
\Gamma_\beta^{(j+1)} \left[ \left( 1 + \sum_{k=1}^{j+1} V(x_i) \right) L_K(x_{j+1})  \right]
&\leq (j+2)C_K.
\]
By the schedule generator's Lipschitzness (\cref{cond:sched-reg}),
\[
| \beta - \beta_{t+j+1}| &\leq | \beta - \beta_{t}|+ | \beta_{t+j+1} - \beta_{t}| \leq | \beta - \beta_{t}|+ L_\varphi \frac{(j+1)}{T}.
\]
Plugging everything back in, and using $j+2 + b(w-j-2) \leq (1+b)w$,
\[
\|\nu_j - \nu_{j+1}\|_V &\leq \frac{C_K}{(1-\lambda)} \left(j+2 + b(w-j-2) \right) \Big(|\beta -\beta_t| + L_\varphi\tfrac{j+1}{T}\Big)\\
&\leq \left(\frac{ C_K \max\{1,L_\varphi\} (1+b)}{(1-\lambda)}\right)\, \Big(|\beta -\beta_t| + \tfrac{j+1}{T}\Big) w.
\]
Letting $C= \frac{C_K \max\{1,L_\varphi\}(1+b)}{(1-\lambda)}$ we sum over $j$,
\[
 \sum_{j=0}^{w-2} \|\nu_{j} - \nu_{j+1} \|_V \leq C w \bigg[ (w-1)|\beta -\beta_t| + \tfrac{w(w-1)}{2T}\bigg]
 \leq C w^2 \bigg[ |\beta -\beta_t| + \tfrac{w}{T}\bigg].
\]
Combining with the bound on $\|\Psi - \nu_0\|_V$ and using $w\left[|\beta-\beta_t| + \tfrac1T\right] \leq w^2\left[|\beta-\beta_t| + \tfrac wT\right]$,
\[
\|\Psi - \Gamma \|_{V} \leq M w^2 \bigg[ |\beta -\beta_t| + \tfrac{w}{T}\bigg],
\qquad M = \frac{ \max\{1,L_\varphi\}(1+b)}{(1-\lambda)} \left({C_K} + \frac{L_\gamma}{\xi(1-\rho)}\right).
\]
The bound is uniform in $t$, so $m_T(w,\Delta\beta) = Mw^2(\Delta\beta + \tfrac wT)$ is a modulus of local stationarity.
Thus, $M$ depends only on $L_\varphi$, $L_\gamma$ (\cref{cond:v-reg}),
 $C_K$ (\cref{cond:kernel-cont-new}) and,
through $(\rho,\xi)$, the constants of \cref{cond:geom-erg}.

\textbf{Continuity of stationary chains.} Repeating the argument with $\operatorname{Law}(Y^{(T)}_t)$ and $Q_{t+1:t+w-1}$ replaced by $\tilde\gamma_{\beta'}$ and $K_{\beta'}^{\otimes(w-1)}$, where the first term is now bounded by \cref{lem:lipschitz-path} alone and every gap between annealing parameters equals $|\beta-\beta'|$, gives
$\|\operatorname{Law}(X_{\beta,0:w-1}) - \operatorname{Law}(X_{\beta',0:w-1})\|_V \leq M w^2|\beta-\beta'|$,
so the continuity requirement of \cref{def:local-stat} holds.

\textbf{Polynomial window.} For $\epsilon \in (0,1/3)$, $w_T = \lfloor T^{\epsilon}\rfloor$, we have $w_T\to\infty$, $w_T/T\to 0$ and
$m_T(w_T, c w_T/T) = M (c+1) w_T^3/T \leq M (c+1) T^{3\epsilon -1} \to 0$.

\end{proof}

\thmbetamix*
\begin{proof}
    Define the composition kernel as $Q^{(T)}_{i \to i+j} = K_{\beta_{i+1}} 
    K_{\beta_{i+2}}\dots K_{\beta_{i+j}}$ for $\beta_t = \varphi(t/T)$. 
    For $V\geq 1$, the beta-mixing coefficients are defined as
    \[
    \mathcal B_V(j) =  \sup_{T} \max_{t+j < T} \mathbb E \Big\| 
    \operatorname{Law}(Y_{t+j}^{(T)}|Y_{t}^{(T)}) -
    \operatorname{Law}(Y_{t+j}^{(T)}) \Big\|_{V} = \sup_{T} \max_{t+j< T} \mathbb E \Big\| Q^
    {(T)}_{t \to t+j}(Y^{(T)}_t, \cdot) - \Psi_{t+j}^{(T)} \Big\|_{V}.
    \]
    
    Now, we use the fact that \cref{cond:geom-erg} holds with uniform parameters $(\lambda, b, \epsilon)$.
    By \cref{cond:v-reg}, $V$ is integrable across the path.
    We can thus apply \cref{lem:contraction} 
    with $\rho, \xi \in (0,1)^2$ uniform across kernels,
    to get geometric contraction in a $V_{\xi}$-norm.
\[
        \| \delta_{Y_{t}^{(T)}} Q_{t \to t+j} - \Psi_{t} Q_{t \to t+j} \|_{V_{\xi}}
         &\leq \rho \| \delta_{Y_{t}^{(T)}} Q_{t \to t+j-1} - \Psi_{t} Q_{t \to t+j-1}
         \|_{V_{\xi}}\\
         &\leq \rho^j \| \delta_{Y_{t}^{(T)}}  - \Psi_{t} \|_{V_{\xi}}.
\]
Then we can translate between the $V\!$-norm and $V_\xi$ norm by \cref{lem:norm-conv},
\[
        \mathbb E \| \delta_{Y_{t}^{(T)}} Q_{t \to t+j} - \Psi_{t} Q_{t \to t+j} \|_{V} &\leq \frac{1}{\xi}\mathbb E \| \delta_{Y_{t}^{(T)}} Q_{t \to t+j} 
        - \Psi_{t} Q_{t \to t+j} \|_{V_{\xi}}
        \leq\frac{\rho^j}{\xi} \mathbb E\| \delta_{Y_{t}^{(T)}}  
        - \Psi_{t} \|_{V_{\xi}}.\]
We have by the triangle inequality,
\[
\mathbb E\|\delta_{Y_{t}^{(T)}} - \Psi_t\|_{V_{\xi}}
&\leq \mathbb E[V_{\xi}(Y_{t}^{(T)})] + \Psi_t[V_{\xi}] = 2\Psi_t[V_{\xi}].\]
Inserting this back into the upper bound,
\[
        \mathbb E \| \delta_{Y_{t}^{(T)}} Q_{t \to t+j} - \Psi_{t} Q_{t \to t+j} \|_{V}  &\leq \frac{2\rho^j}{\xi} \Psi_{t}[V_{\xi}]\\
        &\leq \frac{2\rho^j}{\xi} \Psi_{t}[\xi V + (1-\xi)]\\ 
        &\leq 2\rho^j \left( \Psi_{t}^{(T)}[V] + \frac{1}{\xi} -1 \right).
\]
We then use the drift condition to bound the inner term.
    \[
     \Psi_{t}^{(T)}[V] &= \eta K_{\beta_{1}} \dots K_{\beta_{t}} [V]\\
      &\leq \eta K_{\beta_{1}} \dots K_{\beta_{t-1}} [ \lambda V+ b]\\
      &\leq \lambda^t \eta[  V] + \frac{b}{1-\lambda} \\
      &\leq \eta[V] + \frac{b}{1-\lambda} \\
      &\leq \frac{2b}{1-\lambda} 
      < \infty.
    \]
In the second last line we used $\eta V\leq \frac{b}{1-\lambda}$ since
 \(\eta[V] = \eta[ K_{0} V ] \leq \lambda \eta[V]+b\).
Note that this is uniform in $T$. We thus obtain
\begin{align}
    \mathcal B_V(j) &\leq 2 \rho^j \left( \frac{2b}{1-\lambda}  + \frac{1}{\xi} -1 \right).
\end{align}

\end{proof}

\subsection{\autoref{prop:mh-v-lip}: \nameref*{prop:mh-v-lip}}\label{sec:proof-mh-v-lip}

\begin{lemma}\label{lem:mh-alpha-ac}
 Under the conditions of \cref{prop:mh-v-lip}, for all $x,y\in E$, 
define the local acceptance probability
\[\alpha_\beta(x,y) &= \min \left\{1,  \frac{\gamma_\beta(y) q_\beta(y, x)}{\gamma_\beta(x) q_\beta(x, y) } \right\}.\]
Let $S(x) = \log \pi(x) - \log \eta(x)$. 
Then the map $\beta\mapsto\alpha_\beta(x,y)$ is absolutely continuous on $[0,1]$ and, for almost every $\beta$,
\[
|\tfrac{\partial}{\partial \beta}\alpha_\beta(x,y)| \le |S(y)-S(x)| + |\tfrac{\partial}{\partial \beta}\log q_\beta(y,x)| + |\tfrac{\partial}{\partial \beta}\log q_\beta(x,y)|.
\]
\end{lemma}

\begin{proof}
Since the path is geometric, the acceptance
probability can be written as
    \[
    \alpha_\beta(x,y) 
     = \min \left\{1,  \frac{ q_\beta(y, x) \eta(y) \exp [\beta S(y)]}{ q_\beta(x, y) \eta(x) \exp [\beta S(x)] } \right\}.
\]
Fix $x$ and $y$ in $E$.
Defining $g(t)=\min\{1,e^t\}$ and \[h(\beta) = \log\frac{q_\beta(y,x)}{q_\beta(x,y)} + \log\frac{\eta(y)}{\eta(x)} + \beta\,[S(y)-S(x)],\] we have
$\alpha_\beta(x,y) = g(h(\beta))$.
Since $g$ is $1$-Lipschitz,
\[
|\alpha_\beta(x,y)-\alpha_{\beta'}(x,y)| \le |h(\beta)-h(\beta')| \quad \text{for all } \beta,\beta'\in[0,1].
\label{eq:alpha-h}\]
By assumption, $\beta\mapsto\log q_\beta(x,y)$ and $\beta\mapsto\log q_\beta(y,x)$ are continuously differentiable, so $h$ is too.
Its derivative is continuous on the compact interval $[0,1]$, hence bounded, so $h$ is Lipschitz by the mean value theorem.
By the display, $\beta\mapsto\alpha_\beta(x,y)$ is then Lipschitz, hence absolutely continuous and differentiable almost everywhere.
At any point $\beta$ of differentiability, dividing \cref{eq:alpha-h} by $|\beta-\beta'|$ and letting $\beta'\to\beta$ gives
\[
|\tfrac{\partial}{\partial\beta}\alpha_\beta(x,y)| \le |h'(\beta)| = \Big|S(y)-S(x) + \tfrac{\partial}{\partial\beta}\log q_\beta(y,x) - \tfrac{\partial}{\partial\beta}\log q_\beta(x,y)\Big|,
\]
and the triangle inequality yields the stated bound.
\end{proof}

\propmhlip*

\begin{proof}
Since the path is geometric, the annealing score $S_\beta(x) = \log \pi(x) - \log \eta(x)$ does not depend on
$\beta$ and we denote $S_\beta(x)$ simply as $S(x)$.
Define the acceptance probability $\alpha_\beta(x,y)$
as in \cref{lem:mh-alpha-ac}.
Let $|f| \leq V$ be a measurable function. 
Then its expected value starting from $x$
and applying the kernel $K_\beta$ can be written as
\[
    K_\beta f(x)  &= \int f(y) \alpha_\beta(x,y) q_\beta(x,y) dy + f(x) \cdot \left[1- \int \alpha_\beta(x,y)q_\beta(x,y) dy\right]\\
    &= f(x) + \int [f(y) - f(x)] \alpha_\beta(x,y) q_\beta(x,y) dy.\]
Since $\log q_\beta(x,y)$ is continuously differentiable in $\beta$, so is $q_\beta(x,y)$.
By \cref{lem:mh-alpha-ac}, $\beta\mapsto\alpha_\beta(x,y)$ is absolutely continuous.
A product of absolutely continuous functions on $[0,1]$ is absolutely continuous, so for all $\beta'\le\beta$,
\[
\alpha_\beta(x,y)q_\beta(x,y) - \alpha_{\beta'}(x,y)q_{\beta'}(x,y) = \int_{\beta'}^{\beta} \tfrac{\partial}{\partial b}\big(\alpha_b(x,y)q_b(x,y)\big)\,db.
\]    We evaluate the 
difference in
expected value under
the respective kernels.
    \[
    |K_\beta f(x) -K_{\beta'} f(x)| &= \left|\int [f(y) - f(x)] [\alpha_\beta(x,y)q_\beta(x,y) -\alpha_{\beta'}(x,y) q_{\beta'}(x,y)] \,  dy \right|\\
    &\leq \int [V(y) + V(x)] \left(\int_{\beta'}^{\beta} \Big|\tfrac{\partial}{\partial b} \big(\alpha_b(x,y)q_b(x,y)\big)\Big| db \right)\,  dy.
\]

The contributions from shifting of the
 proposal and acceptance terms are disentangled using the product rule and triangle inequality.
\[
\int_{\beta'}^{\beta} \Big|\tfrac{\partial}{\partial b} \big(\alpha_b(x,y)q_b(x,y)\big)\Big| db 
&\leq \int_{\beta'}^{\beta} \left(q_b(x,y) |\tfrac{\partial}{\partial b} \alpha_b(x,y)| +  \alpha_b(x,y)|\tfrac{\partial}{\partial b} q_b(x,y)| \right) db.
\]
We can bound the first term as \(
 |\tfrac{\partial}{\partial b} \alpha_b(x,y)| \leq T_b(x,y)
\) by \cref{lem:mh-alpha-ac},
where 
$T_b(x,y) = |S(y) - S(x)|+ |\tfrac{\partial}{\partial b} \log {q_b(y, x)}| + |\tfrac{\partial}{\partial b} \log {q_b(x,y)}|$.
The second term can be bounded using the chain rule, $\alpha\leq 1$, and $|\tfrac{\partial}{\partial b} \log q_b(x,y)| \leq T_b(x,y)$,
\[
\alpha_b(x,y)|\tfrac{\partial}{\partial b} q_b(x,y)| &=  \alpha_b(x,y) q_b(x,y) |\tfrac{\partial}{\partial b} \log q_b(x,y)| 
\leq q_{b}(x,y) T_b(x,y).
\]
We reassemble and switch the order of integration by Tonelli's theorem, since the integrands are non-negative.
\[
   |K_\beta f(x) -K_{\beta'} f(x)|
&\leq 2 \int_E \int_{\beta'}^{\beta} [V(y) + V(x)]  T_b(x,y) \, q_b(x,y)  \,  db \,dy\\
&= 2\int_{\beta'}^{\beta} \int_E [V(y) + V(x)] T_b(x,y) \, q_b(x,y)\, dy \,db. \label{eq:kbeta}
\]
Using the assigned $L_K(x)$ from the statement,
\[
|K_\beta f(x) -K_{\beta'} f(x)|
 &\leq \int_{\beta'}^{\beta} L_K(x) \,db = L_K(x)\,|\beta-\beta'|.
\]
Taking the supremum over all test functions
with $|f|\leq V$ gives
$\|K_\beta(x,\cdot) - K_{\beta'}(x,\cdot)\|_V \leq L_K(x)\,|\beta-\beta'|$,
so \cref{cond:kernel-lip-cont} holds.
\end{proof}

\subsection{Simpler conditions for kernel family geometric ergodicity}\label{sec:v-ergodicity}

We present conditions to enable
verification of \cref{cond:geom-erg},
which requires drift and minorization conditions
holding uniformly across the paths.
We weaken this to essentially require
pointwise drift conditions holding
with common $V$ (but possibly differing constants)
across the path.
\cref{prop:minorization} derives a uniform minorization condition from uniform drift. Specifically, for Metropolis--Hastings kernels,
\cref{prop:minorization} holds if the target, reference and
proposal densities are strictly positive throughout the domain.
These results are useful for proving the CLT's applicability
in \cref{exa:rwmh} and \cref{exa:mala}.
The following lemma is an adaptation of lemma 3.5 of \citet{jarner_geometric_2000}
to the uniform-in-$\beta$ setting.
This definition of the drift condition is somewhat more interpretable:
First, that far off in the tails the kernel drives you
towards the `centre' (as defined by the drift function). Second, that starting from a small set around the `centre'
the kernel doesn't drive you out to the tails.

\begin{lemma}[Equivalent definition of uniform drift] \label{lem:drift-equiv}
    For $V:E\to[1,\infty)$, define
\[
     \bar \lambda &= \limsup_{V(x) \to \infty} \sup_{\beta \in [0,1]} \frac{K_\beta V(x)}{V(x)} = \inf_{M<\infty} \sup_{V(x)>M} \sup_{\beta \in [0,1]} 
     \frac{K_\beta V(x)}{V(x)},\]
     and
     \[
     b_M = \sup_{\beta \in [0,1]} \sup_{V(x)\leq M} K_\beta V(x).
\]
The following are equivalent:
    \begin{enumerate}[label=\roman*.]
        \item There exist $\lambda<1$ and $b<\infty$ such that
        for all $x\in E$
        $\sup_{\beta \in [0,1]}K_\beta V(x) \leq \lambda V(x) + b$.
        \item $\bar\lambda <1$ and for every $M<\infty$, $b_M <\infty$.
    \end{enumerate}
\end{lemma}

\begin{proof}
    {$ii\implies i$}:

    Let $x\in E$.
Let $\lambda_M =  \sup_{V(x) > M} \sup_\beta\frac{K_\beta V(x)}{V(x)}$ which is a decreasing sequence. We have under (ii),
$$\bar\lambda = \inf_{M<\infty} \sup_{V(x)> M} \sup_{\beta} \frac{K_\beta V(x)}{V(x)} = \inf_{M<\infty} \lambda_M<1.$$ 
Hence there must exist an $M<\infty$ such that $\lambda_M<1$.
For that value of $M$,
\begin{align}
\sup_{\beta} K_\beta V(x) \leq \begin{cases}
    \lambda_M V(x) & V(x) >M\\
    b_M & V(x) \leq M
\end{cases}\\
\end{align}
Since $b_M<\infty$ by (ii), (i) holds with $\sup_{\beta} K_\beta V(x) \leq \lambda_M V(x) + b_M$.

    {$i\implies ii$}:

    We have
    \(
    \sup_{\beta}K_\beta V(x) \leq \lambda V(x) + b.
    \)
    Dividing both sides by $V$,
    \[\sup_\beta \frac{K_\beta V(x)}{V(x)} \leq \lambda + \frac{b}{V(x)}.\]
    Restricting to $V(x) > M$,
    \[
    \sup_{V(x)>M}  \lambda + \frac{b}{V(x)} \leq \lambda +\frac{b}{M}.
    \]
    Taking infimum over $M$,
    \[ \limsup_{V(x) \to \infty} \sup_\beta \frac{K_\beta V(x)}{V(x)} \leq \lambda <1.\]
    Thus $\bar \lambda < 1$. Finally, we show $b_M$ is finite.
    By (i),
    \begin{align}
    b_M &= \sup_{V(x)\leq M }\sup_\beta {K_\beta V(x)} 
    \leq \sup_{V(x)\leq M } \lambda  V(x)+b
    \leq \lambda M +b <\infty.
\end{align}
\end{proof}

\begin{proposition}[Minorisation from drift]\label{prop:minorization}
Let \cref{cond:drift} hold with parameters $V: E \to [1,\infty)$, $\lambda <1, b<\infty$. 
If the sublevel sets of the drift function $\{V(x)\leq R\}$ are compact,
and there exists a positive continuous function $p: [0,1]\times  E\times  E \to (0,\infty)$
such that for all $\beta, x$ and $y$, 
$K_\beta(x,dy ) \geq p_\beta(x,y) \ dy$, then \cref{cond:minorization} holds.
\end{proposition}

\begin{proof}
    Let $\mu$ denote the Lebesgue measure.
    Let $d> \frac{2b}{1-\lambda}$ such that the corresponding 
    sublevel set $C = \{V(x) \leq d\}$ has non-zero
     Lebesgue measure $\mu(C) >0$. By assumption, $C$ is compact. 
     Hence, $[0,1]\times C\times C$ is compact and $p_\beta$ is continuous 
     and strictly positive on this set.
    Define $p_{\min} := \inf_{\beta \in [0,1], x,y \in C} p_\beta(x,y) >0$.

For any measurable set $A$, we define the probability measure $\nu(A) = \mu(A\cap C)/\mu(C)$
and set $\epsilon = p_{\min}\mu(C)$.
Then we have
\[
\epsilon \nu(A)  &= p_{\min} \int_{A\cap C} \mu(dy)\\
&\leq \int_{A\cap C} \inf_{x\in C} p_\beta(x,y) \mu(dy)\\
&\leq  \inf_{x\in C} \int_{A}  p_\beta(x,y) \mu(dy)\\
&\leq \inf_{x\in C}    K_\beta(x,A).
\]
    This is uniform in $\beta$ and we thus have $\epsilon, \nu, d$ such that
    $$\inf_{ \beta \in [0,1]}\inf_{x:V(x) \leq d } K_\beta(x, \cdot)  \geq \epsilon \nu(\cdot).$$
\end{proof}

\section{Examples}\label{sec:examples}
Throughout this section, $U$, $\pi$, $\eta$ and $\gamma_\beta$ are as in \cref{exa:rwmh}, and the schedule generator $\varphi$ satisfies \cref{cond:sched-reg}.
For $s>0$ we use the drift function $V_s(x) = e^{s\|x-x^*\|}$.
We assume $x^*=0$ without loss of generality.
\begin{lemma}[Geometry of the path]\label{lem:slc-geometry}
Let $U_\beta(x) = \beta U(x) + (1-\beta)\tfrac L2\|x\|^2$. Then for all $x\in \mathbb R^d$ 
and $\beta \in[0,1]$, $\mu I\preceq\nabla^2U_\beta(x)\preceq LI$ and $U_\beta$ is minimised at $0$. Consequently, for $0\le h\le1/L$,
\[
x\cdot\nabla U_\beta(x)&\ge\mu\|x\|^2,\\
\mu\|x\|\le\|\nabla U_\beta(x)&\|\le L\|x\|,\\
\|x-h\nabla U_\beta(x)\|&\le(1-h\mu)\|x\|.
\]
\end{lemma}
\begin{proof}
Differentiating twice,
\[
\nabla^2U_\beta(x) = \beta\,\nabla^2 U(x) + (1-\beta)L I,
\]
and since $\mu I\preceq\nabla^2U(x) \preceq LI$ and $\mu\le L$, we have $\mu I\preceq\nabla^2U_\beta\preceq LI$.
Since $0=x^*$ minimises $U$, $\nabla U_\beta(0) = \beta\nabla U(0) = 0$, so $0$ minimises $U_\beta$.
By the fundamental theorem of calculus,
\[
\nabla U_\beta(x) = \nabla U_\beta(0) + \int_0^1 \nabla^2U_\beta(tx)\,x\,dt = J_xx,\qquad \text{where } J_x = \int_0^1\nabla^2U_\beta(tx)\,dt.
\]
As an integral over such matrices,
$J_x$ is also symmetric with eigenvalues in $[\mu,L]$. 
Thus, 
\[x\cdot\nabla U_\beta(x)=x^\top J_xx\ge\mu\|x\|^2,\] and \[\mu\|x\|\le\|J_xx\|\le L\|x\|.\] 

Moreover, $x-h\nabla U_\beta(x)=(I-hJ_x)x$, and the eigenvalues of $I-hJ_x$ lie in $[1-hL,1-h\mu]\subseteq[0,1-h\mu]$ because $hL\le1$, so $\|x-h\nabla U_\beta(x)\|\le(1-h\mu)\|x\|$.
\end{proof}

\begin{lemma}[Gaussian sandwich]\label{lem:gaussian-envelope}
    Define $a=\min\{e^{-U(0)},(L/2\pi)^{d/2}\}$ and $A=\max\{e^{-U(0)},(L/2\pi)^{d/2}\}$.
    Then, for all $\beta \in [0,1]$ and $x\in \mathbb R^d$,
\[
a\,e^{-L\|x\|^2/2}\le\gamma_\beta(x)\le A\,e^{-\mu\|x\|^2/2}.
\]  
\end{lemma}
\begin{proof}
By Taylor's theorem with integral remainder,
\[
U_\beta(x)-U_\beta(0) = \nabla U_\beta(0)^\top x + \int_0^1(1-t)\,x^\top\nabla^2U_\beta(tx)\,x\,dt.
\]
$\nabla U_\beta(0)=0$ and
$\mu I\preceq\nabla^2U_\beta(x)\preceq LI$ (\cref{lem:slc-geometry})
thus this lies in $\Big[\tfrac\mu2\|x\|^2,\tfrac L2\|x\|^2\Big]$.
For the density, $\eta(x)=(L/2\pi)^{d/2}e^{-L\|x\|^2/2}$ and $\pi = e^{-U}$, so
\[
\log\gamma_\beta(x) &= \beta\log\pi(x)+(1-\beta)\log\eta(x)\\
&= -U_\beta(x) + (1-\beta)\tfrac d2\log\tfrac L{2\pi}\\
&= \log A_\beta - [U_\beta(x)-U_\beta(0)],
\]
where $\log A_\beta = -\beta U(0)+(1-\beta)\tfrac d2\log\tfrac L{2\pi}$, using $U_\beta(0)=\beta U(0)$.
Since $\log A_\beta$ is affine in $\beta$, $A_\beta\in[a,A]$.
Combining with the bounds on $U_\beta(x)-U_\beta(0)$ gives the stated bounds on $\gamma_\beta$.
\end{proof}

\begin{lemma}[Growth of the score]\label{lem:slc-score}
For all $x,y\in\mathbb R^d$, the score $S=\log\pi-\log\eta$ satisfies
\[
\|\nabla S(x)\|&\le(L-\mu)\|x\|,\\
|S(x)|&\le|S(0)|+\tfrac{L-\mu}2\|x\|^2,\\
|S(y)-S(x)|&\le(L-\mu)\big(\|x\|\|y-x\|+\tfrac12\|y-x\|^2\big).
\]
\end{lemma}
\begin{proof}
From the expressions for $\pi$ and $\eta$,
\[
S(x) = \tfrac L2 \|x\|^2 - U(x) - \tfrac d2\log\tfrac L{2\pi},
\]
so $\nabla S(x) = Lx-\nabla U(x)$ and $\nabla^2 S(x) = LI-\nabla^2U(x)$. Hence $0\preceq\nabla^2S(x)\preceq(L-\mu)I$ and $\nabla S(0)=-\nabla U(0)=0$.
By the fundamental theorem of calculus,
\[
\nabla S(x) = \int_0^1\nabla^2S(tx)\,x\,dt \implies \|\nabla S(x)\|\le(L-\mu)\|x\|.
\]
By Taylor's theorem with integral remainder,
\[
S(x)-S(0) = \nabla S(0)^\top x + \int_0^1(1-t)\,x^\top\nabla^2S(tx)\,x\,dt\in\Big[0,\tfrac{L-\mu}2\|x\|^2\Big].
\]
This yields the bound on $|S(x)|$. Similarly, expanding around $x$,
\[
|S(y)-S(x)| &\le |\nabla S(x)\cdot(y-x)| + \Big|\int_0^1(1-t)\,(y-x)^\top\nabla^2S\big(x+t(y-x)\big)(y-x)\,dt\Big|\\
&\le (L-\mu)\,\|x\|\,\|y-x\| + \tfrac{L-\mu}2\|y-x\|^2.
\]
\end{proof}

\begin{lemma}[$V\!$-regularity]\label{lem:slc-reg}
Recall $V_s(x)= \exp (s\|x\|)$.
    For every $s>0$, the configuration $\mathcal A$ 
    as defined in \cref{exa:rwmh}
    is $V_s$-regular (\cref{cond:v-reg}) and $\sup_x|S(x)|^{2+\delta}/V_s(x)<\infty$ for all $\delta>0$.
\end{lemma}
\begin{proof}
\cref{cond:sched-reg} holds by assumption. 
We verify \cref{cond:square-integ} by \cref{lem:gaussian-envelope},
\[
C_\gamma = \sup_\beta\int\gamma_\beta(x)V_s(x)^2\,dx \le A\int e^{-\mu\|x\|^2/2+2s\|x\|}\,dx<\infty.
\]
For \cref{cond:score-reg}, the score does not depend on $\beta$, so the Lipschitzness condition holds with $L_S=0$.
Finally we prove the domination conditions
hold.
By \cref{lem:slc-score},
\[
\frac{|S(x)|}{\exp (s\|x\|)} \leq \frac{|S(0)|+(L-\mu)\|x\|^2/2}{\exp (s\|x\|)}
\]
Similarly consider the stronger version, $|S(x)|^{2+\delta}/V_s(x)\le\big(|S(0)|+\tfrac{L-\mu}2\|x\|^2\big)^{2+\delta}e^{-s\|x\|}$. 
Both are continuous functions of $\|x\|$ that tend to $0$ as $\|x\|\to\infty$, and hence are bounded.
Thus, \cref{cond:v-reg} holds along with the
$2+\delta$ domination condition.
\end{proof}

\begin{lemma}[Integrability of kernel family Lipschitzness function]\label{lem:slc-lip-integ}
    If \cref{cond:kernel-lip-cont} holds with $L_K(x)\le V_s(x)P(\|x\|)$ for a polynomial $P$, then \cref{cond:kernel-lip-integ} holds.
\end{lemma}
\begin{proof}
    We showed in \cref{lem:slc-reg} that \cref{cond:v-reg} holds. Thus, we can use \cref{lem:Z-prop} to get $Z_{\inf}= \inf_{\beta} \int \gamma_\beta(x)\,dx >0$.
Each $X_{\beta,k}$ of the stationary chain has law $\tilde\gamma_\beta$.
By the Cauchy--Schwarz inequality,
\[
\mathbb E\big[L_K(X_{\beta,k'})V_s(X_{\beta,k})\big]
&\le \tilde\gamma_\beta[L_K^2]^{1/2}\,\tilde\gamma_\beta[V_s^2]^{1/2}
\leq  \frac{1}{Z_{\inf}}\gamma_\beta[L_K^2]^{1/2}\,\gamma_\beta[V_s^2]^{1/2}.\]
For any $\theta\ge0$ and polynomial $P$, the integral $\int e^{-\mu\|x\|^2/2}e^{\theta\|x\|}|P(\|x\|)|\,dx$ is finite.
By \cref{lem:gaussian-envelope},
\[
\gamma_\beta[L_K^2]\leq A^2 \int e^{-\mu\|x\|^2/2}e^{2s\|x\|}P(\|x\|)^2\,dx<\infty.
\]
Similarly $\gamma_\beta [V^2_s]<\infty$. The bound is finite and does not depend on $\beta$, $k$ or $k'$, so
\cref{cond:kernel-lip-integ} holds with $C_K<\infty$.
\end{proof}

\begin{lemma}[RWMH drift]\label{lem:rwmh-drift}
Let $\sigma>0$, let $\xi\sim\mathcal N(0,I_d)$, and let $K_\beta$ be the random walk Metropolis--Hastings kernel targeting $\gamma_\beta$ with proposal $x+\sigma\xi$. Let $s>0$ satisfy
\[
s\sigma\,\mathbb E\big[\|\xi\|^2e^{s\sigma\|\xi\|}\big]\le\frac{1}{\kappa\sqrt{2\pi}}, \label{eq:rwmh-s}
\]
and let $V=V_s$. Then, for all $x\in\mathbb R^d$,
\[
\sup_{\beta\in[0,1]}\frac{K_\beta V(x)}{V(x)}\le1+\mathbb E\,e^{s\sigma\|\xi\|},
\qquad
\limsup_{\|x\|\to\infty}\,\sup_{\beta\in[0,1]}\frac{K_\beta V(x)}{V(x)}\le1-\frac{s\sigma}{2\kappa\sqrt{2\pi}}.
\]
\end{lemma}
\begin{proof}
Fix $\beta\in[0,1]$ and $x\in\mathbb R^d$. From $x$, the kernel $K_\beta$ proposes $Y=x+\sigma\xi$ and accepts it with probability
\[
\alpha=1\wedge\exp\big(U_\beta(x)-U_\beta(Y)\big),
\]
since the normalising constants cancel and the proposal is symmetric; otherwise it stays at $x$.
Let $D=\|Y\|-\|x\|$, so that $V(Y)=V(x)e^{sD}$ and, by the triangle inequality, $|D|\le\sigma\|\xi\|$. Since
\(
{K_\beta V(x)} = \mathbb E [\alpha V(Y) + (1-\alpha) V(x)]\),
\[
\frac{K_\beta V(x)}{V(x)}=\mathbb E\big[\alpha\,e^{sD}+(1-\alpha)\big]=1+\mathbb E\big[\alpha\,\big(e^{sD}-1\big)\big]. \label{eq:rwmh-kv}
\]
Since $0\le\alpha\le1$ and $e^{sD}-1\le e^{s\sigma\|\xi\|}$, the right-hand side is at most $1+\mathbb E\,e^{s\sigma\|\xi\|}$, which proves the first claim in the lemma statement.

For the second claim, let $x\neq0$.
The idea is that far from the mode, $K_\beta$ behaves like an idealised chain that accepts every proposal moving downhill in $U_\beta$ and rejects every proposal moving uphill. Downhill proposals point, on average, towards the mode, so the idealised chain decreases $V$; the error in replacing $K_\beta$ by the idealised chain vanishes as $\|x\|\to\infty$.

To make this precise, note that $\|\nabla U_\beta(x)\|\ge\mu\|x\|>0$ by \cref{lem:slc-geometry}, so the gradient direction $g=\nabla U_\beta(x)/\|\nabla U_\beta(x)\|$ is well defined. Let $\xi_g=g\cdot\xi$ be the coordinate of $\xi$ along $g$, which is $\mathcal N(0,1)$ since $\|g\|=1$. To first order, the proposal moves downhill when $\xi_g<0$ and uphill when $\xi_g\ge0$.
We split the expectation in \cref{eq:rwmh-kv} according to this event.
On $\{\xi_g<0\}$, we expect the proposal to be accepted, so we write $\alpha=1-(1-\alpha)$ to isolate the rejection probability:
\[
\alpha\big(e^{sD}-1\big)=\big(e^{sD}-1\big)+(1-\alpha)\big(1-e^{sD}\big)\le\big(e^{sD}-1\big)+(1-\alpha),
\]
since $1-\alpha\ge0$ and $1-e^{sD}\le1$.
On $\{\xi_g\ge0\}$, we expect the proposal to be rejected, so we keep $\alpha$ and bound the rest: since $e^{sD}-1\le e^{sD}\le e^{s\sigma\|\xi\|}$, we have $\alpha(e^{sD}-1)\le\alpha\,e^{s\sigma\|\xi\|}$. Therefore
\[
\mathbb E\big[\alpha\,\big(e^{sD}-1\big)\big]\le\underbrace{\mathbb E\big[\big(e^{sD}-1\big)\,\mathds 1\{\xi_g<0\}\big]}_{\mathrm I}+\underbrace{\mathbb E\big[(1-\alpha)\,\mathds 1\{\xi_g<0\}\big]}_{\mathrm{II}}+\underbrace{\mathbb E\big[\alpha\,e^{s\sigma\|\xi\|}\,\mathds 1\{\xi_g\ge0\}\big]}_{\mathrm{III}}.
\]
Term $\mathrm I$ is the drift of the idealised chain, term $\mathrm{II}$ accounts for downhill proposals that are rejected, and term $\mathrm{III}$ for uphill proposals that are accepted.
We first show that $\mathrm{II}$ and $\mathrm{III}$ vanish as $\|x\|\to\infty$, and then that $\mathrm I$ is at most a negative constant plus a term that vanishes as $\|x\|\to\infty$.

\emph{Terms $\mathrm{II}$ and $\mathrm{III}$.}
Both terms are controlled by comparing the energy change $U_\beta(Y)-U_\beta(x)$ with its linear part $\nabla U_\beta(x)\cdot(Y-x)=\sigma\|\nabla U_\beta(x)\|\,\xi_g$. 

For $\mathrm{II}$, suppose $\xi_g<0$. By $L$-smoothness of $U_\beta$, the energy difference between proposed and current states follows
\[
U_\beta(Y)-U_\beta(x)
&\leq  \nabla U_\beta (x) \cdot (Y-x) + \frac{L}{2} \|Y-x\|^2
\]
We have
$\nabla U_\beta(x)\cdot(Y-x)=\sigma\|\nabla U_\beta(x)\|\,\xi_g$, which is at most $-\mu\sigma\|x\|\,|\xi_g|$ because $\xi_g<0$ and $\|\nabla U_\beta(x)\|\ge\mu\|x\|$ by \cref{lem:slc-geometry}. Also $\|Y-x\|^2=\sigma^2\|\xi\|^2$. Hence
\[
U_\beta(Y)-U_\beta(x)\le-\mu\sigma\|x\|\,|\xi_g|+\frac{L\sigma^2}2\|\xi\|^2.
\]
The proposal is accepted with probability $\alpha=1$ whenever the right-hand side is non-positive (proposal has lower energy), that is, whenever $|\xi_g|\ge a\|\xi\|^2$, where $a=L\sigma/(2\mu\|x\|)=\kappa\sigma/(2\|x\|)$. So a downhill proposal can only be rejected if $|\xi_g|<a\|\xi\|^2$, and since $1-\alpha\le1$,
\[
\mathrm{II}\le\mathbb P\big(|\xi_g|<a\|\xi\|^2\big).
\]
This event requires $\xi_g$ to be small or $\|\xi\|$ to be large: for any threshold $t>0$, if $|\xi_g|<a\|\xi\|^2$, then either $|\xi_g|<t$ or $\|\xi\|^2>t/a$. Hence
\[
\mathbb P\big(|\xi_g|<a\|\xi\|^2\big)\le\mathbb P\big(|\xi_g|<t\big)+\mathbb P\big(\|\xi\|^2\ge t/a\big).
\]
For the first probability, $\xi_g\sim\mathcal N(0,1)$ has density at most $1/\sqrt{2\pi}$, so $\mathbb P(|\xi_g|<t)\le2t/\sqrt{2\pi}\le t$. For the second, Markov's inequality with $\mathbb E\|\xi\|^2=d$ gives $\mathbb P(\|\xi\|^2\ge t/a)\le ad/t$. Choosing $t=\sqrt{ad}$ to balance the two,
\[
\mathrm{II}\le2\sqrt{ad}=\sqrt{\frac{2\kappa\sigma d}{\|x\|}}.
\]

For $\mathrm{III}$, suppose $\xi_g\ge0$. By $\mu$-strong convexity of $U_\beta$, the energy difference between proposed and current states satisfies
\[
U_\beta(Y)-U_\beta(x)\ge\nabla U_\beta(x)\cdot(Y-x)+\frac\mu2\|Y-x\|^2.
\]
The linear term $\sigma\|\nabla U_\beta(x)\|\,\xi_g$ is at least $\mu\sigma\|x\|\,\xi_g$ because $\xi_g\ge0$ and $\|\nabla U_\beta(x)\|\ge\mu\|x\|$, and the quadratic term is non-negative. Hence $U_\beta(Y)-U_\beta(x)\ge\mu\sigma\|x\|\,\xi_g$, and an uphill proposal is accepted with probability
\[
\alpha=1\wedge\exp\big(U_\beta(x)-U_\beta(Y)\big)\le e^{-\mu\sigma\|x\|\,\xi_g}.
\]
Substituting this into $\mathrm{III}$, using $\xi_g=|\xi_g|$ on $\{\xi_g\ge0\}$ and then $\mathds 1\{\xi_g\ge0\}\le1$,
\[
\mathrm{III}\le\mathbb E\big[e^{-\mu\sigma\|x\||\xi_g|}\,e^{s\sigma\|\xi\|}\big].
\]
The two factors are dependent, so we separate them by the Cauchy--Schwarz inequality:
\[
\mathrm{III}\le\mathbb E\big[e^{-2\mu\sigma\|x\||\xi_g|}\big]^{1/2}\,\mathbb E\big[e^{2s\sigma\|\xi\|}\big]^{1/2}.
\]
The second factor is a finite constant. The first factor tends to zero: using again that the density of $\xi_g$ is $e^{-w^2/2}/\sqrt{2\pi}\le1/\sqrt{2\pi}$,
\[
\mathbb E\big[e^{-2\mu\sigma\|x\||\xi_g|}\big]
\le\frac{2}{\sqrt{2\pi}}\int_0^\infty e^{-2\mu\sigma\|x\|w}\,dw=\frac{1}{\sqrt{2\pi}\,\mu\sigma\|x\|}\le\frac{1}{\mu\sigma\|x\|}.
\]
Hence
\[
\mathrm{III}\le\sqrt{\frac{\mathbb E\,e^{2s\sigma\|\xi\|}}{\mu\sigma\|x\|}}.
\]

\emph{Term $\mathrm I$.}
This term is where the drift comes from. We expand $e^{sD}$ to first order in $s$, show that the first-order term is negative, and use \cref{eq:rwmh-s} to make the second-order term small in comparison.

By Taylor's theorem with Lagrange remainder, $e^v-1\le v+\frac12v^2e^{|v|}$ for all $v\in\mathbb R$. We apply this with $v=sD$ and multiply by $\mathds 1\{\xi_g<0\}$. In the quadratic term, which is non-negative, we use $\mathds 1\{\xi_g<0\}\le1$ and $|D|\le\sigma\|\xi\|$. This gives
\[
\mathrm I\le s\,\mathbb E\big[D\,\mathds 1\{\xi_g<0\}\big]+\frac{s^2\sigma^2}2\,\mathbb E\big[\|\xi\|^2e^{s\sigma\|\xi\|}\big]. \label{eq:rwmh-I-taylor}
\]

The first-order term is the expected change in norm over downhill proposals. 
Since $\|Y\|=\|x\|+D$, we have $\|Y\|^2-\|x\|^2=(\|Y\|-\|x\|)(\|Y\|+\|x\|)=D^2+2\|x\|D$, so $2\|x\|D\le\|Y\|^2-\|x\|^2$ and, expanding $\|Y\|^2=\|x+\sigma\xi\|^2$,
\[
D\le\frac{\sigma\,x\cdot\xi}{\|x\|}+\frac{\sigma^2\|\xi\|^2}{2\|x\|}.
\]
Multiplying by $\mathds 1\{\xi_g<0\}$, taking expectations, and using $\mathbb E\|\xi\|^2=d$,
\[
\mathbb E\big[D\,\mathds 1\{\xi_g<0\}\big]\le\frac{\sigma}{\|x\|}\,x\cdot\mathbb E\big[\xi\,\mathds 1\{\xi_g<0\}\big]+\frac{\sigma^2d}{2\|x\|}.\label{eq:complicated}
\]
It remains to compute $\mathbb E[\xi\,\mathds 1\{\xi_g<0\}]$, the average step over downhill proposals. Write $\xi=\xi_g\,g+(\xi-\xi_g\,g)$. The second part is jointly Gaussian with $\xi_g$ and uncorrelated with it, since $\mathbb E[(\xi-\xi_g\,g)\,\xi_g]=g-g=0$, so it is independent of $\xi_g$ and has mean zero. Hence only the component along $g$ contributes:
\[
\mathbb E\big[\xi\,\mathds 1\{\xi_g<0\}\big]=g\,\mathbb E\big[\xi_g\,\mathds 1\{\xi_g<0\}\big]=-g\int_0^\infty\frac{w\,e^{-w^2/2}}{\sqrt{2\pi}}\,dw=-\frac{g}{\sqrt{2\pi}}.
\]
So downhill proposals step, on average, against the gradient, i.e., towards the mode. By \cref{lem:slc-geometry}, $x\cdot\nabla U_\beta(x)\ge\mu\|x\|^2$ and $\|\nabla U_\beta(x)\|\le L\|x\|$, so
\[
x\cdot g=\frac{x\cdot\nabla U_\beta(x)}{\|\nabla U_\beta(x)\|}\ge\frac{\mu\|x\|^2}{L\|x\|}=\frac{\|x\|}\kappa.
\]
Combining the last three displays,
\[
\mathbb E\big[D\,\mathds 1\{\xi_g<0\}\big]\le-\frac{\sigma}{\kappa\sqrt{2\pi}}+\frac{\sigma^2d}{2\|x\|}.
\]
So the first-order term in \cref{eq:rwmh-I-taylor} contributes $-s\sigma/(\kappa\sqrt{2\pi})$, and \cref{eq:rwmh-s} is exactly the condition that the second-order term is at most half of this:
\[
\frac{s^2\sigma^2}2\,\mathbb E\big[\|\xi\|^2e^{s\sigma\|\xi\|}\big]=\frac{s\sigma}2\cdot s\sigma\,\mathbb E\big[\|\xi\|^2e^{s\sigma\|\xi\|}\big]\le\frac{s\sigma}{2\kappa\sqrt{2\pi}}.
\]
Therefore
\[
\mathrm I\le-\frac{s\sigma}{2\kappa\sqrt{2\pi}}+\frac{s\sigma^2d}{2\|x\|}.
\]

\emph{Conclusion.}
None of the bounds on $\mathrm I$, $\mathrm{II}$ and $\mathrm{III}$ depends on $\beta$. Substituting them into \cref{eq:rwmh-kv}, for all $x\neq0$,
\[
\sup_{\beta\in[0,1]}\frac{K_\beta V(x)}{V(x)}\le1-\frac{s\sigma}{2\kappa\sqrt{2\pi}}+\frac{s\sigma^2d}{2\|x\|}+\sqrt{\frac{2\kappa\sigma d}{\|x\|}}+\sqrt{\frac{\mathbb E\,e^{2s\sigma\|\xi\|}}{\mu\sigma\|x\|}},
\]
and the last three terms tend to $0$ as $\|x\|\to\infty$.
\end{proof}

\exarwmh*
\begin{proof}
Let $\xi\sim\mathcal N(0,I_d)$, so that the proposal from $x$ is $x+\sigma\xi$, with density $\phi_\sigma(\cdot-x)$, where $\phi_\sigma$ is the $\mathcal N(0,\sigma^2I_d)$ density.
The map $s\mapsto\mathbb E[\|\xi\|^2e^{s\sigma\|\xi\|}]$ is finite and non-decreasing on $(0,\infty)$, so $s\,\mathbb E[\|\xi\|^2e^{s\sigma\|\xi\|}]\to0$ as $s\to0$. Fix $s>0$ satisfying \cref{eq:rwmh-s} and let $V=V_s$.
We verify the hypotheses of \cref{cor:clt-kernel}. $V$-regularity and the $2+\delta$ domination condition on the score hold by \cref{lem:slc-reg}.

\textbf{\cref{cond:kernel-cont-new}: Lipschitzness.}
The proposal $q_\beta(x,y)=\phi_\sigma(y-x)$ does not depend on $\beta$, so $\tfrac{\partial}{\partial \beta}\log q_\beta=0$ and \cref{prop:mh-v-lip} gives \cref{cond:kernel-lip-cont} with
\[
L_K(x) = 2\,\mathbb E\Big[\big(V(x+\sigma\xi)+V(x)\big)\,\big|S(x+\sigma\xi)-S(x)\big|\Big].
\]
We bound the two factors in the integrand separately. For the first, the triangle inequality gives $\|x+\sigma\xi\|\le\|x\|+\sigma\|\xi\|$, so $V(x+\sigma\xi)+V(x)\le V(x)\big(1+e^{s\sigma\|\xi\|}\big)$. For the second, the bound on score increments in \cref{lem:slc-score}, applied with $y=x+\sigma\xi$, gives
\[
|S(x+\sigma\xi)-S(x)|\le(L-\mu)\big(\sigma\|x\|\|\xi\|+\tfrac{\sigma^2}2\|\xi\|^2\big).
\]
Substituting both bounds,
\[
L_K(x) &\le 2(L-\mu)\,V(x)\,\mathbb E\Big[\big(1+e^{s\sigma\|\xi\|}\big)\big(\sigma\|x\|\|\xi\|+\tfrac{\sigma^2}2\|\xi\|^2\big)\Big]\\
&= V(x)\,\big(c_1\|x\|+c_0\big),
\]
with finite constants $c_0, c_1$.
By \cref{lem:slc-lip-integ} with $P(t)=c_1t+c_0$, \cref{cond:kernel-lip-integ} holds.

\textbf{\cref{cond:drift}: Drift.}
We verify (ii) of \cref{lem:drift-equiv} using \cref{lem:rwmh-drift}. By its first bound,
\[
b_M = \sup_\beta\sup_{V(x)\le M}K_\beta V(x)\le M\big(1+\mathbb E\,e^{s\sigma\|\xi\|}\big)<\infty.
\]
Since $V(x)\to\infty$ if and only if $\|x\|\to\infty$, its second bound gives
\[
\bar\lambda\le1-\frac{s\sigma}{2\kappa\sqrt{2\pi}}<1.
\]
By \cref{lem:drift-equiv}, \cref{cond:drift} holds.

\textbf{\cref{cond:minorization}: Minorization.}
For $t\ge1$, the sublevel set $\{V\le t\}$ is the closed ball of radius $(\log t)/s$, hence compact. Dropping the rejection atom, for every measurable $B$,
\[
K_\beta(x,B)\ge\int_B p_\beta(x,y)\,dy,\qquad p_\beta(x,y)=\big[1\wedge e^{U_\beta(x)-U_\beta(y)}\big]\,\phi_\sigma(y-x).
\]
Since $(\beta,x)\mapsto U_\beta(x)$ is continuous, $p$ is continuous and strictly positive on $[0,1]\times\mathbb R^d\times\mathbb R^d$. Together with \cref{cond:drift}, \cref{prop:minorization} gives \cref{cond:minorization}.

All hypotheses of \cref{cor:clt-kernel} hold, so the CLT holds for $\mathcal A$.
\end{proof}

\begin{lemma}[MALA drift]\label{lem:mala-drift}
Let $0<h\le1/L$ and, for $\beta\in[0,1]$, let $K_{\beta,h}$ be the MALA kernel targeting $\gamma_\beta$ with step size $h$.
Let $s>0$, $V(x)= \exp(s\|x\|)$ and $C_h=\mathbb E\,e^{s\sqrt{2h}\|\xi\|}$ for $\xi\sim\mathcal N(0,I_d)$. Then, for all $x\in\mathbb R^d$,
\[
\sup_{\beta\in[0,1]}\frac{K_{\beta,h} V(x)}{V(x)}\le1+C_h\,e^{-sh\mu\|x\|}.
\]
If moreover $h\le 1/\kappa L$, then, with $c=\mu/(\sqrt2(1+2\kappa))$, for all $x\in\mathbb R^d$,
\[
\sup_{\beta\in[0,1]}\frac{K_{\beta,h} V(x)}{V(x)}\le C_h\,e^{-sh\mu\|x\|}+\mathbb P\big(\|\xi\|>c\sqrt h\,\|x\|\big),
\qquad\text{so}\qquad
\lim_{\|x\|\to\infty}\,\sup_{\beta\in[0,1]}\frac{K_{\beta,h} V(x)}{V(x)}=0.
\]
\end{lemma}
\begin{proof}
Due to the gradient term, the proposal mean on is closer to the mode than the current state. 
We show that as we move further out into the tails, i.e., as $\|x\|\to\infty$,
the one-step contraction $K_\beta V(x) / V(x)$ goes to zero.
For small step sizes, $h\le1/\kappa L$, rejections also become rare far from the mode.

The kernel $K_{\beta,h}$ is the Metropolis--Hastings kernel targeting $\gamma_\beta$ whose proposal from $x$ has density $q_{\beta,h}(x,\cdot)$ corresponding to $\mathcal N(x-h\nabla U_\beta(x),2hI_d)$. It accepts a proposal $y$ with probability $1\wedge\rho_{\beta,h}(x,y)$, where
\[
\rho_{\beta,h}(x,y)=\frac{\gamma_\beta(y)\,q_{\beta,h}(y,x)}{\gamma_\beta(x)\,q_{\beta,h}(x,y)}.
\]
Fix $\beta\in[0,1]$ and $x\in\mathbb R^d$. Let $\xi\sim\mathcal N(0,I_d)$, so that the proposal is
\[
Y=x-h\nabla U_\beta(x)+\sqrt{2h}\,\xi.
\]
Let $\rho=\rho_{\beta,h}(x,Y)$.
The kernel moves to $Y$ with probability $1\wedge\rho$ and otherwise stays at $x$, so
\[
K_{\beta,h}V(x) = \mathbb E\big[(1\wedge\rho)\,V(Y)\big]+\mathbb E\big[1-1\wedge\rho\big]\,V(x).
\]
In the first term we use $1\wedge\rho\le1$. In the second, $1-1\wedge\rho$ vanishes when $\rho\ge1$ and is at most $1$ otherwise, so $1-1\wedge\rho\le\mathds 1\{\rho<1\}$. Dividing by $V(x)$,
\[
\frac{K_{\beta,h}V(x)}{V(x)}\le\mathbb E\left[\frac{V(Y)}{V(x)}\right]+\mathbb P(\rho<1). \label{eq:mala-step}
\]
The first term accounts for accepted proposals and the second for rejections. We bound them in turn.

\emph{Accepted proposals.}
The proposal mean $x-h\nabla U_\beta(x)$ is a gradient-descent step from $x$. Since $h\le1/L$, \cref{lem:slc-geometry} shows that it contracts towards the mode:
\[
\|x-h\nabla U_\beta(x)\|\le(1-h\mu)\|x\|.
\]
The proposal adds the noise $\sqrt{2h}\,\xi$ to the mean, so by the triangle inequality
\[
\|Y\|\le(1-h\mu)\|x\|+\sqrt{2h}\,\|\xi\|. \label{eq:mala-Y}
\]
Since $V(Y)/V(x)=e^{s(\|Y\|-\|x\|)}$, subtracting $\|x\|$ from both sides of \cref{eq:mala-Y} and exponentiating gives
\[
\frac{V(Y)}{V(x)}\le e^{-sh\mu\|x\|}\,e^{s\sqrt{2h}\|\xi\|}.
\]
Only the second factor is random, and its expectation is $C_h$, so
\[
\mathbb E\left[\frac{V(Y)}{V(x)}\right]\le C_h\,e^{-sh\mu\|x\|}.
\]
This, along with
the rejection term being bounded as $\mathbb P(\rho<1)\le1$ in \cref{eq:mala-step} yields the first claim, since neither bounds depends on $\beta$.

\emph{Rejected proposals.}
We show that, for $h\le\mu/L^2 =1/\kappa L$, a rejection requires the noise to be large compared with $\|x\|$. 
Let $u=Y-x$ be the step of the proposal. By the definition of $Y$,
\[
u = -h\nabla U_\beta(x)+\sqrt{2h}\,\xi.
\]
By \cref{lem:slc-geometry}, the first term has norm $h\mu\|x\|\le h\|\nabla U_\beta(x)\|\le hL\|x\|\le\|x\|$, where the last inequality uses $h\le1/L$. Adding the noise, the triangle inequality gives
\[
h\mu\|x\|-\sqrt{2h}\,\|\xi\|\le\|u\|\le\|x\|+\sqrt{2h}\,\|\xi\|. \label{eq:mala-u}
\]
To see when a rejection can occur, we now compute $\log\rho$ in terms of $u$. By definition,
\[
\log\rho=\log\frac{\gamma_\beta(Y)}{\gamma_\beta(x)}+\log\frac{q_{\beta,h}(Y,x)}{q_{\beta,h}(x,Y)}.
\]
Cancelling normalising constants and simplifying,
\[
\log\rho = U_\beta(x)-U_\beta(Y)-\frac1{4h}\Big(\|u-h\nabla U_\beta(Y)\|^2-\|u+h\nabla U_\beta(x)\|^2\Big).
\]
Expanding both squares, the $\|u\|^2$ terms cancel, and
\[
\|u-h\nabla U_\beta(Y)\|^2-\|u+h\nabla U_\beta(x)\|^2 &= -2h\,u\cdot\big(\nabla U_\beta(x)+\nabla U_\beta(Y)\big)\\
&\quad+h^2\big(\|\nabla U_\beta(Y)\|^2-\|\nabla U_\beta(x)\|^2\big),
\]
so that
\[
\log\rho = \underbrace{U_\beta(x)-U_\beta(Y)+\tfrac12u\cdot\big(\nabla U_\beta(x)+\nabla U_\beta(Y)\big)}_{I:\text{energy terms}}\;\underbrace{-\;\tfrac h4\big(\|\nabla U_\beta(Y)\|^2-\|\nabla U_\beta(x)\|^2\big)}_{II:\text{gradient terms}}.
\]
The energy terms compare the energy change with a trapezoidal approximation of it. By $\mu$-strong convexity of $U_\beta$, expanded at $Y$,
\[
U_\beta(x)-U_\beta(Y)\ge-\nabla U_\beta(Y)\cdot u+\frac\mu2\|u\|^2.
\]
Substituting,
\[
I \ge\frac\mu2\|u\|^2+\frac12u\cdot\big(\nabla U_\beta(x)-\nabla U_\beta(Y)\big).
\]
For the gradient terms, we use the identity $\|a\|^2-\|b\|^2=2a\cdot(a-b)-\|a-b\|^2$ with $a=\nabla U_\beta(x)$ and $b=\nabla U_\beta(Y)$:
\[
-\tfrac h4\big(\|\nabla U_\beta(Y)\|^2-\|\nabla U_\beta(x)\|^2\big)&=\frac h2\nabla U_\beta(x)\cdot\big(\nabla U_\beta(x)-\nabla U_\beta(Y)\big)\\
&\quad-\frac h4\|\nabla U_\beta(x)-\nabla U_\beta(Y)\|^2.
\]
By the definition of the proposal, $h\nabla U_\beta(x)=-u+\sqrt{2h}\,\xi$, so the first term on the right equals
\[
-\tfrac12u\cdot\big(\nabla U_\beta(x)-\nabla U_\beta(Y)\big)+\sqrt{\tfrac h2}\;\xi\cdot\big(\nabla U_\beta(x)-\nabla U_\beta(Y)\big).
\]
Adding the bounds on the energy and gradient terms, the first of these cancels with the last term of the energy bound, and
\[
\log\rho\ge\frac\mu2\|u\|^2+\sqrt{\frac h2}\,\xi\cdot\big(\nabla U_\beta(x)-\nabla U_\beta(Y)\big)-\frac h4\|\nabla U_\beta(x)-\nabla U_\beta(Y)\|^2.
\]
By $L$-smoothness, $\|\nabla U_\beta(x)-\nabla U_\beta(Y)\|\le L\|Y-x\|=L\|u\|$. With the Cauchy--Schwarz inequality for the middle term, this gives
\[
\log\rho\ge\Big(\frac\mu2-\frac{hL^2}4\Big)\|u\|^2-\sqrt{\frac h2}\,L\,\|\xi\|\,\|u\|.
\]
We now use the restriction $h\le1/\kappa L$, which is equivalent to $hL^2\le\mu$, to show that a rejection forces the noise $\xi$ to be large compared with $\|x\|$.
 Since $hL^2\le\mu$, the coefficient of $\|u\|^2$ in the bound above is at least $\mu/2-\mu/4=\mu/4$. A rejection means $\rho<1$, that is $\log\rho<0$, so the bound gives
\[
\frac\mu4\|u\|^2<\sqrt{\frac h2}\,L\,\|\xi\|\,\|u\|.
\]
If $u=0$, both sides vanish and the strict inequality fails, so $u\ne0$. Dividing by $\mu\|u\|/4$ and using $L/\mu=\kappa$,
\[
\|u\|<2\kappa\sqrt{2h}\,\|\xi\|.
\]
Second, every step is long when $x$ is far from the mode: by the lower bound in \cref{eq:mala-u},
\[
\|u\|\ge h\mu\|x\|-\sqrt{2h}\,\|\xi\|.
\]
Third, on a rejection both bounds hold, so $h\mu\|x\|-\sqrt{2h}\,\|\xi\|<2\kappa\sqrt{2h}\,\|\xi\|$. Rearranging and dividing by $(1+2\kappa)\sqrt{2h}$,
\[
\|\xi\|>\frac{h\mu\|x\|}{(1+2\kappa)\sqrt{2h}}=c\sqrt h\,\|x\|.
\]
Thus every rejection lies in the event $\{\|\xi\|>c\sqrt h\,\|x\|\}$, and
\[
\mathbb P(\rho<1)\le\mathbb P\big(\|\xi\|>c\sqrt h\,\|x\|\big).
\]
Substituting this and the bound on accepted proposals into \cref{eq:mala-step} gives the second claim, since neither bound depends on $\beta$.
Finally, both terms vanish as $\|x\|\to\infty$. The first does because $h\mu>0$. For the second, the threshold $c\sqrt h\,\|x\|$ tends to infinity while $\|\xi\|$ is finite almost surely, so the probability tends to zero.
\end{proof}

\examala*
\begin{proof}
Let $K_{\beta,h}$ be as in \cref{lem:mala-drift}, with proposal density $q_{\beta,h}$ and acceptance ratio $\rho_{\beta,h}$ as in its proof, so that $K_\beta=\frac1H\int_0^HK_{\beta,h}\,dh$.
Since $d\ge1$ and $\kappa\ge1$, we have $d(1+\log d+\log\kappa)\ge1$, so $HL\le1$ and \cref{lem:mala-drift} applies to every step size $h\in(0,H]$.
Fix any $s>0$ and let $V=V_s$.
We verify the hypotheses of \cref{cor:clt-kernel}. $V$-regularity and the $2+\delta$ domination condition on the score hold by \cref{lem:slc-reg}.

\textbf{\cref{cond:kernel-cont-new}: Lipschitzness.}
We apply \cref{prop:mh-v-lip} to each $K_{\beta,h}$ and then average over $h$.
The proposal density is positive, and
\[
\log q_{\beta,h}(x,y) = -\frac{\|y-x+h\nabla U_\beta(x)\|^2}{4h}-\frac d2\log(4\pi h).
\]
Its only dependence on $\beta$ is through $\nabla U_\beta(x)=\beta\nabla U(x) +(1-\beta)L\,\mathrm{id}$, which is affine in $\beta$ with
$\tfrac{\partial}{\partial \beta}\nabla U_\beta(x)=\nabla U(x)-L\,\mathrm{id}=-\nabla S(x)$. Hence $\log q_{\beta,h}$ is continuously differentiable in $\beta$, with
\[
\tfrac{\partial}{\partial \beta}\log q_{\beta,h}(x,y) &= \tfrac12\big(y-x+h\nabla U_\beta(x)\big)\cdot\nabla S(x),\\
\tfrac{\partial}{\partial \beta}\log q_{\beta,h}(y,x) &= \tfrac12\big(x-y+h\nabla U_\beta(y)\big)\cdot\nabla S(y).
\]
Fix $x$, $\beta$ and $h\in(0,H]$, and let $\xi$, $Y$ and $u$ be as in the proof of \cref{lem:mala-drift}.
The function $L_K$ of \cref{prop:mh-v-lip} integrates
\[
\big(V(Y)+V(x)\big)\Big[|S(Y)-S(x)|+|\tfrac{\partial}{\partial \beta}\log q_{\beta,h}(Y,x)|+|\tfrac{\partial}{\partial \beta}\log q_{\beta,h}(x,Y)|\Big]
\]
against the proposal. 
 Write $\zeta=\sqrt{2h}\,\|\xi\|$ for the length of the proposal noise.
We bound each term in the bracket by a multiple of $(\|x\|+\zeta)^2$, using \cref{lem:slc-score} for the score and \cref{eq:mala-Y,eq:mala-u} for $\|Y\|$ and $\|u\|$, both of which are at most $\|x\|+\zeta$.
\begin{itemize}
\item The score increment satisfies $|S(Y)-S(x)|\le(L-\mu)\big(\|x\|\|u\|+\tfrac12\|u\|^2\big)\le\tfrac32(L-\mu)(\|x\|+\zeta)^2$.
\item In the forward derivative, $Y-x+h\nabla U_\beta(x)=\sqrt{2h}\,\xi$ has norm $\zeta$ and $\|\nabla S(x)\|\le(L-\mu)\|x\|$, so $|\tfrac{\partial}{\partial \beta}\log q_{\beta,h}(x,Y)|\le\tfrac12(L-\mu)\,\zeta\|x\|\le\tfrac12(L-\mu)(\|x\|+\zeta)^2$.
\item For the reverse derivative, the Cauchy--Schwarz inequality gives
\[
|\tfrac{\partial}{\partial \beta}\log q_{\beta,h}(Y,x)|\le\tfrac12\,\|x-Y+h\nabla U_\beta(Y)\|\,\|\nabla S(Y)\|.
\]
We bound the two norms in turn. In the first, $x-Y=-u$, so by the triangle inequality it is at most $\|u\|+h\|\nabla U_\beta(Y)\|$. By \cref{lem:slc-geometry} and $hL\le1$, $h\|\nabla U_\beta(Y)\|\le hL\|Y\|\le\|Y\|$. Since $\|u\|$ and $\|Y\|$ are both at most $\|x\|+\zeta$, the first norm is at most $2(\|x\|+\zeta)$. For the second, \cref{lem:slc-score} gives $\|\nabla S(Y)\|\le(L-\mu)\|Y\|\le(L-\mu)(\|x\|+\zeta)$. Multiplying,
\[
|\tfrac{\partial}{\partial \beta}\log q_{\beta,h}(Y,x)|\le\tfrac12\cdot2(\|x\|+\zeta)\cdot(L-\mu)(\|x\|+\zeta)=(L-\mu)(\|x\|+\zeta)^2.
\]
\end{itemize}
The bracket is therefore at most $3(L-\mu)(\|x\|+\zeta)^2$.
For the first factor, $\|Y\|\le\|x\|+\zeta$ gives $V(Y)+V(x)\le V(x)(1+e^{s\zeta})$.
Since $\zeta\le\sqrt{2H}\|\xi\|$, \cref{prop:mh-v-lip} gives, for every $h\in(0,H]$,
\[
\|K_{\beta,h}(x,\cdot)-K_{\beta',h}(x,\cdot)\|_V\le L_K(x)\,|\beta-\beta'|,
\]
with
\[
L_K(x)=6(L-\mu)\,V(x)\,\mathbb E\Big[\big(1+e^{s\sqrt{2H}\|\xi\|}\big)\big(\|x\|+\sqrt{2H}\|\xi\|\big)^2\Big],
\]
which does not depend on $h$. Averaging over $h$, for every $|f|\le V$, the triangle inequality gives
\[
|K_\beta f(x)-K_{\beta'}f(x)| \le \frac1H\int_0^H|K_{\beta,h}f(x)-K_{\beta',h}f(x)|\,dh\le L_K(x)\,|\beta-\beta'|,
\]
and taking the supremum over $f$ gives \cref{cond:kernel-lip-cont}.
Expanding the square, $L_K(x)=V(x)P(\|x\|)$ for a polynomial $P$ of degree two with finite coefficients, so \cref{lem:slc-lip-integ} gives \cref{cond:kernel-lip-integ}.

\textbf{\cref{cond:drift}: Drift.}
We verify (ii) of \cref{lem:drift-equiv} by averaging the bounds of \cref{lem:mala-drift} over the step size $h\sim\operatorname{Unif}[0,H]$.
Since $C_h$ is non-decreasing in $h$, we have $C_h\le C_H$ for all $h\in(0,H]$.

For $b_M$, the first bound of \cref{lem:mala-drift} and $e^{-sh\mu\|x\|}\le1$ give $K_{\beta,h}V(x)\le(1+C_H)V(x)$ for every $h$. Averaging over $h$,
\[
b_M = \sup_\beta\sup_{V(x)\le M}K_\beta V(x)\le M(1+C_H)<\infty.
\]

For $\bar\lambda$, let $h_0=\mu/L^2$. We use the second bound of \cref{lem:mala-drift} for $h\le h_0$ and the first for $h>h_0$. Averaging over $h$,
\[
\sup_\beta\frac{K_\beta V(x)}{V(x)}\le\frac{C_H}H\int_0^He^{-sh\mu\|x\|}\,dh+\frac{\max(0,H-h_0)}H+\frac1H\int_0^{H\wedge h_0}\mathbb P\big(\|\xi\|>c\sqrt h\,\|x\|\big)\,dh.
\]
The first term accounts for accepted proposals; since its integral is at most $\int_0^\infty e^{-sh\mu\|x\|}dh=1/(s\mu\|x\|)$, it vanishes as $\|x\|\to\infty$.
The second term, $\max(0,1-h_0/H)$, accounts for the large step sizes, at which we do not control rejections.
The last term accounts for rejections at small step sizes: its integrand is at most $1$ and tends to $0$ as $\|x\|\to\infty$ for every fixed $h>0$, so it vanishes by dominated convergence.
Since $V(x)\to\infty$ if and only if $\|x\|\to\infty$,
\[
\bar\lambda\le\max\Big(0,1-\frac{\mu}{L^2H}\Big)<1.
\]
By \cref{lem:drift-equiv}, \cref{cond:drift} holds.

\textbf{\cref{cond:minorization}: Minorization.}
For $t\ge1$, the sublevel set $\{V\le t\}$ is the closed ball of radius $(\log t)/s$, hence compact. Dropping the rejection atom and the step sizes $h<H/2$, by Tonelli's theorem, for every measurable $B$,
\[
K_\beta(x,B)\ge\frac1H\int_{H/2}^H\int_B\big[1\wedge\rho_{\beta,h}(x,y)\big]\,q_{\beta,h}(x,y)\,dy\,dh = \int_Bp_\beta(x,y)\,dy,
\]
where
\[
p_\beta(x,y)=\frac1H\int_{H/2}^H\big[1\wedge\rho_{\beta,h}(x,y)\big]\,q_{\beta,h}(x,y)\,dh.
\]
Since $U$ is $C^2$, the integrand is continuous and strictly positive in $(\beta,x,y,h)\in[0,1]\times\mathbb R^d\times\mathbb R^d\times[H/2,H]$. It is therefore uniformly continuous on compact sets, so integrating over the compact interval $[H/2,H]$ makes $p$ continuous and strictly positive.
Together with \cref{cond:drift}, \cref{prop:minorization} gives \cref{cond:minorization}.

All hypotheses of \cref{cor:clt-kernel} hold, so the CLT holds for $\mathcal A$.
\end{proof}

\section{Proofs related to annealing complexity}
\subsection{Miscellaneous results on annealing complexity}

Let $K$ be a $\psi$-invariant Markov kernel 
and $f: E\to \mathbb R$ be a function 
with $\psi[f^2] <\infty$. 
Let $\tilde X_0 \sim \psi$, $\tilde X_{m}|\tilde X_{m-1}\sim K(\tilde X_{m-1},\cdot)$. 
We define the asymptotic variance operator
\[
v_{\infty}(K, f) &= \operatorname{Var}[f(\tilde X_0)]+  2\sum_{m=1}^\infty \operatorname{Cov}[f(\tilde X_0), f(\tilde X_m)].
\]

\propdecomp*
\begin{proof}
By \cref{cond:v-reg}, $S_\beta \in L^2(\tilde \gamma_{\beta})$.
Let $\sigma^2(\beta) = v_{\infty}(K_{\beta}, S_\beta)$,
so that $\mathbb V(\mathcal A) = \int_0^1 \varphi'(u)^2 \sigma^2(\varphi(u))\,du$ by \cref{eq:ugly-work}.
If $\delta(\beta)>0$, the definition of $\tau$ gives $\delta(\beta)\tau(\beta) = \sigma^2(\beta)$.
If $\delta(\beta)=0$ then $\sigma^2(\beta) = \delta(\beta)\tau(\beta)=0$
by definition so the equality still holds.
Since $\varphi$ is a $C^1$ increasing bijection of $[0,1]$ by \cref{cond:sched-reg}, the change of variables $\beta = \varphi(u)$
for non-negative integrands gives
\[
\mathbb V(\mathcal A) = \int_0^1 \varphi'(u)\,\sigma^2(\varphi(u))\,\varphi'(u)\,du
= \int_0^1 \varphi'(\varphi^{-1}(\beta))\,\sigma^2(\beta)\,d\beta
= \int_0^1 \frac{\delta(\beta)\tau(\beta)}{\ell(\beta)}\,d\beta.
\]
\end{proof}

\subsection{Asymptotic equivalence}\label{sec:equiv}

\begin{algorithm}[t]
    \caption{Path sampling} \label{alg:ti}
    \begin{algorithmic}
        \Require Number of chains $T$, length of chain $M$, annealing configuration $\mathcal A = \{\pi, \eta, \gamma_{\beta}, K_{\beta}, \varphi \}$
        \\
        
        \For{$t = 0, \dots, T-1$}
        \State $\beta_t \gets \varphi(t/T)$, $\beta_{t+1} \gets \varphi(\tfrac{t+1}{T})$
        \State $X_{t,0} \stackrel{\text{ind}}{\sim} \eta$
        \For{$m = 1, \dots, M$}
        \State $X_{t,m}|X_{t, m-1} \sim K_{\beta_t} (X_{t, m-1}, \cdot)$
        \EndFor
        \State $\log \hat Z_{t, M}^{(1)} \gets (\beta_{t+1}-\beta_t) \frac{1}{M} \sum_{m=1}^M S(X_{t, m})$
        \EndFor\\

        \State \Return $\log \tilde Z^{(1)}_{T, M} \gets \sum_{t=0}^{T-1} \log \hat Z_{t, M}^{(1)}$
    \end{algorithmic}
\end{algorithm}

\begin{algorithm}[t]
    \caption{Stepping-stone sampling} \label{alg:ss}
    \begin{algorithmic}
        \Require Number of chains $T$, length of chain $M$, annealing configuration $\mathcal A = \{\pi, \eta, \gamma_{\beta}, K_{\beta}, \varphi \}$
        \\
        
        \For{$t = 0, \dots, T-1$}
        \State $\beta_t \gets \varphi(t/T)$, $\beta_{t+1} \gets \varphi(\tfrac{t+1}{T})$
        \If{$t=0$}
        \For{$m = 1, \dots M$}
        \State $X_{0,m} \stackrel{\text{ind}}{\sim} \eta$
        \EndFor
        \Else
        \State $X_{t,0} \sim \eta$
        \For{$m = 1, \dots, M$}
        \State $X_{t, m}|X_{t, m-1} \sim K_{\beta_t} (X_{t, m - 1}, \cdot)$
        \EndFor
        \EndIf
        \State $\hat Z^{(2)}_{t, M} \gets \frac{1}{M} \sum_{m=1}^M \frac{\gamma_{\beta_{t+1}}}{\gamma_{\beta_t}}(X_{t, m})$
        \EndFor
        \State \Return $\log \tilde Z^{(2)}_{T, M} \gets \sum_{t=0}^{T-1} \log \hat Z^{(2)}_{t, M}$
    \end{algorithmic}
\end{algorithm}

\begin{algorithm}[t]
    \caption{Annealed waste-free SMC sampling \citep[Algorithm~2]{dau2021wastefreesequentialmontecarlo}} \label{alg:wfsmc}
    \begin{algorithmic}
        \Require 
        Number of annealing steps $T$,
        resampling size $R$, proposal chain length $P$,        
        Markov kernel steps per annealing step $M= RP$,
         annealing configuration $\mathcal A = \{\pi, \eta, \gamma_{\beta}, K_{\beta}, \varphi \}$
        \\

        \For{$t = 0, \dots, T-1$}
        \State $\beta_t \gets \varphi(t/T)$, $\beta_{t+1} \gets \varphi(\tfrac{t+1}{T})$
        \If{$t=0$}
        \For{$m = 1, \dots, M$}
        \State $X_{0, m} \stackrel{\text{ind}}{\sim} \eta$
        \EndFor
        \Else 
        \State $B_{1:R, 1} \gets $ Resample$(R, X_{t-1,1:M}, \tfrac{\gamma_{\beta_{t}}}{\gamma_{\beta_{t-1}}} ( X_{t-1,1:M}))$ 
        \For{$r = 1, \dots, R$}
        \For{$p = 2, \dots, P$}
            \State $B_{r, p}| B_{r, p-1} \sim K_{\beta_t} (B_{r, p-1}, \cdot)$ 
        \EndFor
        \EndFor
        \State $X_{t, 1:M} \gets B_{1:R, 1:P}$
        \EndIf
        \State $\hat Z_{t, M}^{(3)} =  \frac{1}{M} \sum_{m=1}^M
         \frac{\gamma_{\beta_{t+1}}}{\gamma_{\beta_{t}}}(X_{t, m})$
        \EndFor
        \\
        \State \Return $\log \tilde Z^{(3)}_{T, M} \gets \sum_{t=0}^{T-1}  \log \hat Z^{(3)}_{t, M}$
    \end{algorithmic}
\end{algorithm}

Define $Z_t = \frac{\int \gamma_{\beta_{t+1}} (x) dx}{\int \gamma_{\beta_{t}} (x) dx}$
and $\bar G_t(x) = \frac{\gamma_{\beta_{t+1}}(x)}{Z_t \gamma_{\beta_{t}}(x)}$.
Let $\tilde K_0(x, dy) = \eta(dy)$ denote the independence kernel. Its chain is \iid, so
$v_\infty(\tilde K_0, g) = \operatorname{Var}_\eta[g]$; this corresponds to $M_0=\eta$ in \citet{dau2021wastefreesequentialmontecarlo}.

\begin{lemma}[Markov chain CLT: {\citealp[Theorem~9(6.)]{jonesMarkovChainCentral2005}}]\label{lem:mcclt}
Let $K$ be the kernel of a uniformly ergodic Markov chain with
invariant distribution $\psi$ and $f: E\to \mathbb R$ be a function 
with $\psi[f^2] <\infty$. 
Then for any initial distribution $X_0 \sim \psi_0$, if $X_{m}|X_{m-1}\sim K(X_{m-1},\cdot)$, we have
\[
\sqrt{M}  \left( \frac{1}{M} \sum_{m=1}^M f(X_m) - \psi[f] \right) \stackrel{d}{\to}\mathcal N(0, v_{\infty}(K, f)).
\]
\end{lemma}
\begin{lemma}[Waste-free SMC CLT: {\citealp[Theorem~2]{dau2021wastefreesequentialmontecarlo}}]\label{lem:waste-free}
    Define $\tilde Z^{(3)}_{T,M}$ according to \cref{alg:wfsmc}.
Under the conditions of \cref{thm:asymp-equiv}, for fixed resampling size $R$,
    \[\sqrt M (\log \tilde Z^{(3)}_{T, M}- \log Z) \stackrel{d}{\to} \mathcal N\left(0, v_\infty ( \tilde K_0, \bar G_0) + \sum_{t=1}^{T-1} v_\infty ( K_{\beta_t}, \bar G_t)\right).\] 
\end{lemma}

\begin{lemma}[Fixed $T$ CLTs]\label{lem:fixed-t}
Under the conditions of \cref{thm:asymp-equiv}, for $i=1,2,3$, and all $T$,
\[
\sqrt{M} (\log \tilde Z_{T,M}^{(i)} - \mu_i) \stackrel{d}{\to} \mathcal N(0, \sigma^2_{T,i}).
\]
where 
\[
\mu_1 &= \sum_{t=0}^{T-1} (\beta_{t+1}- \beta_t) \mathbb E[S (X_{\beta_t})], \qquad
\mu_2=\mu_3 = \log Z,
\]
and 
\[
\sigma^2_{T,1} &= \sum_{t=0}^{T-1} v_\infty(K_{\beta_t},(\beta_{t+1}- \beta_t)S),\qquad
\sigma^2_{T,2}= \sigma^2_{T,3} = v_\infty(\tilde K_0, \bar G_0) + \sum_{t=1}^{T-1} v_\infty(K_{\beta_t}, \bar G_t).
 \]
\end{lemma}

\begin{proof}
    We first consider the path sampling estimator.
    Note that each $K_{\beta_t}$ is uniformly ergodic,
    and further the score $S$ is bounded and thus 
    square integrable under each $\tilde \gamma_{\beta}$.
    Applying \cref{lem:mcclt} to kernel $K_{\beta_t}$ and
    test function $(\beta_{t+1}-\beta_t) S$
    , we obtain
    \[\sqrt{M} (\log \hat Z^{(1)}_{t, M} - (\beta_{t+1}- \beta_t)\mathbb E[S(X_{\beta_t})])  
    \stackrel{d}{\to} \mathcal N(0, v_\infty( K_{\beta_t}, (\beta_{t+1}- \beta_t) S)).
     \]
     
     Next, we consider stepping-stone sampling
    (\cref{alg:ss}).
\[
\hat Z^{(2)}_{t, M} &= \frac{1}{M} \sum_{m=1}^M \frac{\gamma_{\beta_{t+1}}}{\gamma_{\beta_t}}(X_{t, m}),\\
Z_{t} &= \tilde\gamma_{\beta_t}\left[\frac{\gamma_{\beta_{t+1}}}{\gamma_{\beta_t}}\right] .
\]
For $t\geq1$, applying \cref{lem:mcclt} to $K_{\beta_t}$, and for $t=0$ the classical CLT for the \iid draws from $\eta$, we have
\[
\sqrt{M} (\hat Z^{(2)}_{0, M} -  Z_{0}) \stackrel{d}{\to} \mathcal N(0, v_\infty(\tilde K_0,  \tfrac{\gamma_{\beta_{1}}}{\gamma_{\beta_0}})),\\
\sqrt{M} (\hat Z^{(2)}_{t, M} -  Z_{t}) \stackrel{d}{\to} \mathcal N(0, v_\infty(K_{\beta_t},  \tfrac{\gamma_{\beta_{t+1}}}{\gamma_{\beta_t}})).
\]
Applying the delta method, we get
\[
\sqrt{M} (\log \hat Z^{(2)}_{t, M} - \log Z_{t}) &\stackrel{d}{\to} \mathcal N(0, \tfrac{1}{Z^2_{t}} v_\infty(K_{\beta_t},\tfrac{\gamma_{\beta_{t+1}}}{\gamma_{\beta_t} })) = \mathcal N(0, v_\infty( K_{\beta_t}, \bar G_t )),
\]
with a similar statement holding with $K_{\beta_0}$ replaced by $\tilde K_0$ at $t=0$.
     We get the form in the statement
    by summing up the respective asymptotic Gaussian random variables
     since each Markov chain is independent. 
    Finally, the waste-free SMC
    form is given directly by \cref{lem:waste-free}.
\end{proof}

\begin{lemma}\label{lem:markovchainprops}
Let $X_{\beta}$ be a stationary Markov chain with 
kernels $K_\beta$ uniformly ergodic as defined in \cref{thm:asymp-equiv},
and $h,g$ be bounded functions.
Define the asymptotic cross covariance operator
\[c_\beta(h, g) &=
    \sum_{m=0}^{\infty} \operatorname{Cov}[h(X_{\beta,0}), g(X_{\beta, m})]
    +\sum_{m=1}^{\infty} \operatorname{Cov}[g(X_{\beta,0}), h(X_{\beta, m})].
\]
Then,
\[    
     |c_\beta(h, g)|\leq \frac{2C}{1-\rho} \|h\|_\infty \|g\|_\infty.
    \]
    Further if $\mathbb E[h(X_{\beta,0})] = \mathbb E[g(X_{\beta,0})]=0$,
    \[
    v_{\infty}(K_{\beta}, h)- v_{\infty}(K_{\beta}, g) = c_\beta(h-g, h+g).
    \]
\end{lemma}
\begin{proof}
    We expand each covariance term as
    \[
    \operatorname{Cov}[h(X_{\beta,0}), g(X_{\beta, m})] 
    &= \mathbb E\left[h(X_{\beta, 0}) \bigg( K_{\beta}^{(m)} g(X_{\beta,0}) - \tilde \gamma_\beta[g] \bigg)\right].
    \]
    By uniform ergodicity with constants $C<\infty$ and $\rho<1$, for all $x\in E$ we have
    \[
    |K_{\beta}^{(m)} g(x) - \tilde \gamma_\beta[g]| &\leq \|g\|_\infty \| K_{\beta}^{(m)}\delta_x -  \tilde \gamma_{\beta} \|_{TV} \leq C \|g\|_\infty \rho^m .
    \]
    Combining with the $h$ term and adding up all the terms
    we get a bound on $c_{\beta}(h, g)$ in terms of $\|h\|_{\infty}, \|g\|_\infty$.
    \[
    \operatorname{Cov}[h(X_{\beta,0}), g(X_{\beta, m})] &\leq C \rho^{|m|} \|h\|_\infty \|g\|_\infty\\
    |c_\beta(h, g)| &\leq \frac{2C}{1-\rho} \|h\|_\infty \|g\|_\infty.
    \]
    For the second part, the $\mathbb E[hg]$ terms cancel out by symmetry.
    \[
    c_\beta(h-g, h+g) &= \mathbb E[ h(X_{\beta,0})^2 - g(X_{\beta,0})^2 ]
    +\sum_{m =1}^{\infty} \mathbb E[(h+g)(X_{\beta,0}) (h-g)(X_{\beta, m})]\\
    &\qquad + \sum_{m=1}^{\infty} \mathbb E[(h-g)(X_{\beta,0}) (h+g)(X_{\beta, m})]
    \\
    &= \mathbb E[ h(X_{\beta,0})^2 - g(X_{\beta,0})^2 ]
    +2\sum_{m=1}^{\infty} \mathbb E[h(X_{\beta,0})h(X_{\beta, m})- g(X_{\beta,0}) g(X_{\beta,m})] \\
    &= v_\infty(K_\beta, h)- v_\infty(K_\beta, g).
    \]
\end{proof}

\begin{lemma}\label{lem:densityratio-to-score}
    Recall the definitions of $\sigma^2_{T,i}$ 
    for $i=1,2,3$
    from \cref{lem:fixed-t}.
    Under the conditions of \cref{thm:asymp-equiv}, we have for each $i$,
    \[T \sigma^2_{T,i} \to \mathbb V(\mathcal A).\]
\end{lemma}

\begin{proof}
    Fix $T$ and $t$, set $\Delta_t = \beta_{t+1}-\beta_t$ and $\bar S = S -\mathbb E[S(X_{\beta_t})]$.
    By the importance sampling formulation 
    of the normalising constant ratio,
    \[\frac{Z_{\beta_{t+1}}}{Z_{\beta_t}} 
    = \mathbb E\left[ \frac{\gamma_{\beta_{t+1}}(X_{\beta_t})}{\gamma_{\beta_t}(X_{\beta_t})}\right]
    = \mathbb E[ e^{\Delta_t S(X_{\beta_t})}].\]
    We use the Taylor expansion with $|\Delta_t S|\leq \|S\|_\infty$:
    \[
        \log \frac{Z_{\beta_{t+1}}}{Z_{\beta_t}} &= \log \mathbb E[ e^{\Delta_t S(X_{\beta_t})}] 
        = \Delta_t \mathbb E[S(X_{\beta_t})] + O(\Delta_t^2).\]
        We use this to relate $\bar G_t$ to $\bar S$ and $\Delta_t$.
\[
    \bar G_t  &=  \tfrac{\tilde \gamma_{\beta_{t+1}}}{\tilde \gamma_{\beta_{t}}}\\
    &= \exp(\Delta_t S - \log \tfrac{Z_{\beta_{t+1}}}{Z_{\beta_t}} ) \\
    &= \exp ( \Delta_t \bar S + O(\Delta_t^2))\\
    &=    1+ \Delta_t \bar S + O(\Delta_t^2).
    \]
    Next we want to show $v_\infty (K_{\beta_t}, \bar G_t) \sim \Delta^2_t v_\infty(K_{\beta_t}, \bar S)$.
    Define $f_t= \tfrac{1}{\Delta_t} (\bar G_t -1) = \bar S + O(\Delta_t)$. 
    We show that $f_t$ and $\bar S$ have equivalent asymptotic variance up to leading order.
    We use \cref{lem:markovchainprops}
    to show this (since $\mathbb E[f_t(X_{\beta_t})]= \mathbb E[\bar S(X_{\beta_t})]=0$).
    \[
    |v_\infty(K_{\beta_t} , f_t) - v_\infty(K_{\beta_t}, \bar S) | &= 
    |c_{\beta_t} (f_t, f_t) - c_{\beta_t}(\bar S, \bar S)|\\
     &= 
    |c_{\beta_t} (f_t - \bar S, f_t + \bar S)|\\
    &\leq \frac{2C}{1-\rho} \| f_t - \bar S\|_\infty \| f_t + \bar S\|_\infty\\
    &\leq \frac{2C}{1-\rho} \| f_t - \bar S\|_\infty  (\|f_t\|_\infty + \|\bar S\|_\infty) \\
    &= O(\Delta_t).
    \]
    Since the asymptotic variance operator
    $v_\infty$ is quadratic and shift invariant:
    \[ 
    v_\infty (K_{\beta_t}, \bar G_t) &= \Delta_t^2 v_\infty (K_{\beta_t}, f_t)
    = \Delta^2_t v_\infty(K_{\beta_t}, \bar S) +O(\Delta_t^3).\]

At $t=0$, using $\bar G_0 = 1+\Delta_0 f_0$ with $\|f_0\|_\infty \le \|\bar S\|_\infty + O(\Delta_0)$,
\[
v_\infty(\tilde K_0,\bar G_0) = \operatorname{Var}_\eta[\bar G_0] = \Delta_0^2 \operatorname{Var}_\eta[f_0] \le \Delta_0^2\|f_0\|_\infty^2,
\]
while the path sampling term satisfies $v_\infty(K_{\beta_0},\Delta_0\bar S) = \Delta_0^2 v_\infty(K_{\beta_0},\bar S) \le \Delta_0^2\tfrac{2C}{1-\rho}\|\bar S\|_\infty^2$
by \cref{lem:markovchainprops}. Since $\Delta_0\le L_\varphi/T$, the $t=0$ terms of $\sigma^2_{T,1}$ and $\sigma^2_{T,2}$ are both $O(T^{-2})$.

Using the Lipschitzness of $\varphi$ (\cref{cond:sched-reg}),
we have $\Delta_t \leq \frac{L_\varphi}{T}$ and thus
\[
\sigma^2_{T,2} = \sigma^2_{T,1} + O\left({T^{-2}}\right)\label{eq:equiv-finite}.
\]
Note that $v_\infty(K_{\beta}, \bar S) = \delta(\beta)\tau(\beta)$, which is continuous
and so is $u \mapsto \varphi'(u)^2 \delta(\varphi(u))\tau(\varphi(u))$ by \cref{cond:sched-reg}. 
We use the regularity of the
schedule generator to show convergence
to $\mathbb V(\mathcal A)$ as defined in \cref{eq:ugly-work}.
\[
\sigma_{T,1}^2 &= \sum_{t=0}^{T-1} (\varphi(\tfrac{t+1}{T})- \varphi(\tfrac{t}{T}))^2 \delta(\beta_t)\tau(\beta_t)\\
&= \frac{1}{T^2}\sum_{t=0}^{T-1} \varphi'(\tfrac{t}{T})^2 \delta(\varphi (\tfrac t T) )\tau(\varphi(\tfrac t T)) +O(\tfrac{L_{\varphi}L_{\varphi'}}{T^2}) \text{ by }\cref{cond:sched-reg}\\
T\sigma_{T,1}^2 &\to \int_0^1 \varphi'(u)^2 \delta(\varphi(u))\tau(\varphi(u)) du =\mathbb V(\mathcal A).
\]
Similarly, we use \cref{eq:equiv-finite}
to get
\[
T\sigma_{T,2}^2 &\to \int_0^1 \varphi'(u)^2 \delta(\varphi(u))\tau(\varphi(u)) du =\mathbb V(\mathcal A).
\]
Since $\sigma_{T,2}^2= \sigma_{T,3}^2$ by definition, the lemma's statement follows.
\end{proof}

\thmequiv*

\begin{proof}
Fix $T$. Using \cref{lem:fixed-t}, we have
\[
\sqrt{M} (\log \tilde Z_{T, M}^{(i)} - \mu_i) \to \mathcal N(0, \sigma^2_{T,i}).
\]
We now use \citet[Example~2.21]{vaartStochasticConvergence1998},
which gives us that under a uniformly bounded fourth moment, i.e., 
$\sup_M M^2 \,\mathbb E\big[(\log\tilde Z^{(i)}_{T,M}-\mathbb E\log\tilde Z^{(i)}_{T,M})^4\big]<\infty$,
the variance of the limiting random variable is the same as the
limiting variance of the random variable.
Thus,
\[
\lim_{M \to\infty} M \operatorname{Var}[\log \tilde Z_{T, M}^{(i)}] = \sigma^2_{T,i}.
\]
Finally, we use \cref{lem:densityratio-to-score}
to get
\[
\lim_{T\to\infty} \lim_{M \to\infty} 
TM \operatorname{Var}[\log \tilde Z_{T, M}^{(i)}] =\lim_{T\to\infty}T \sigma^2_{T,i} =\mathbb V(\mathcal A).
\]
\end{proof}
\subsection{Scaling of annealing complexity}

\begin{lemma}[Poincar{\'e} inequality: {\citealp[Proposition~10.1(b)]{saumardLogconcavityStrongLogconcavity2014}}]\label{lem:poincare}
Let $U: \mathbb R^d \to \mathbb R$ be $C^2$ and $\mu$-strongly convex. Let $\pi(x) = \exp (-U(x))$ and
$X \sim \tilde \pi$. Let $S \in L^2(\tilde \pi) \cap C^1(\mathbb R^d)$.
Then \[
\operatorname{Var}[S(X)] \leq \frac{1}{\mu} \mathbb E\|\nabla S(X)\|^2.
\]
\end{lemma}

\begin{lemma}[{\citealp[Proposition~1(ii)]{durmusHighdimensionalBayesianInference2019}}]\label{lem:durmus}
Let $U:\mathbb R^d\to \mathbb R$ be $C^2$, $\mu$-strongly convex and $L$-smooth. 
Let $\pi(x) = \exp (-U(x))$ and $X \sim \tilde \pi$. Let 
$x^* =\arg\min U(x)$.
Then 
\[
\mathbb E\|X-x^*\|^2 &\leq \frac{d}{\mu}.
\]
\end{lemma}

\begin{lemma}[Scaling of square path length]\label{lem:path-len}
     Under the conditions of \cref{thm:dim-scaling},
    \[
    \left(\int \sqrt{\delta(\beta)}d\beta\right)^2 &\leq 4d (1+\log \kappa)^2.
    \]
\end{lemma}
\begin{proof}
Fix $d$.
Let $U_0 = -\log \eta$ and $U_1= U$. For $\beta \in [0,1]$, 
\[
U_\beta(x) = -\log \gamma_\beta(x) = \beta U_1(x) + (1-\beta)U_0(x) = \beta U_1(x) +(1-\beta) \frac{L}{2}\|x-x^*\|_2^2.
\]
Thus each $U_\beta$ is $C^2$ and $\mu_\beta$-strongly convex where $\mu_\beta= \beta \mu + (1-\beta)L$.
Further, note that $x^*$ is also the minimizer of each $U_\beta$.
Thus the hypotheses of \cref{lem:poincare} and \cref{lem:durmus} are satisfied at each $\beta$.
Since it is a geometric path
\[
S_\beta &= U_0 - U_1 = \frac{L}{2}\|x-x^*\|^2- U_1(x) \label{eq:score}.
\]
$S_\beta$ is in $L^2(\tilde \gamma_\beta)$ by \cref{cond:v-reg}. Recall $X_\beta \sim \tilde \gamma_\beta$.
Applying \cref{lem:poincare}, we get the following
expression for the local divergence:
\[
\delta(\beta) &=\operatorname{Var}[ S_\beta(X_\beta)] \leq \frac{1}{\mu_\beta} \mathbb E\|\nabla_x S_\beta(X_\beta)\|^2.
\]
By the triangle inequality, from \cref{eq:score} we obtain
\[
\|\nabla_x S_\beta(x)\| \leq \|\nabla U_1(x) \| + L \|x-x^*\|.
\]
Further, since $\nabla U_1(x^*) = 0$ and $U_1$ is $L$-smooth,
\[
    \|\nabla U_1(x) \| &= \| \nabla U_1(x) - \nabla U_1(x^*) \| \leq  L \|x-x^*\|.
\]
Thus we get $\|\nabla_x S_\beta(x)\| \leq 2 L \|x-x^*\|$
and hence 
\[\delta(\beta) \leq \frac{4L^2}{\mu_\beta} \mathbb E\|X_\beta -x^*\|^2 .\]
Next, we apply \cref{lem:durmus} and simplify.
\[\delta(\beta) &\leq \frac{4L^2 \, d}{\mu^2_\beta} 
= \frac{4 d }{(1- \beta (1-\kappa^{-1}))^2}.
\]
Taking square roots and integrating over $\beta$ yields
\[
\int_0^1 \sqrt{\delta(\beta)} d\beta &\leq \int_0^1 \frac{2 \sqrt{d} }{1 - \beta (1-\kappa^{-1})}d\beta.
\]
We have by standard integration rules,
\[
\int_0^1 \frac{d\beta}{1-a\beta} = \frac{1}{a}\,\log\left(\frac{1}{1-a}\right).
\]
Thus, substituting $a= 1-\kappa^{-1}$, we obtain
\[
 \int_0^1 \sqrt{\delta(\beta)} d\beta &\leq 2\sqrt d\,\frac{\kappa \log\kappa}{\kappa-1}.
\]
Finally, we use that for $\kappa>1$, $\kappa-1 \geq \log \kappa$ and thus
\[
\frac{\kappa\log\kappa}{\kappa-1}
= \log\kappa + \frac{\log\kappa}{\kappa-1}
\leq 1 + \log\kappa.\]
Hence, we obtain the bound
\[
 \left(\int_0^1 \sqrt{\delta(\beta)} d\beta \right)^2 \leq 4d (1 + \log\kappa)^2.
\]
\end{proof}
\begin{lemma}[Spectral bound on IACT: {\citealp[Theorem~3.1]{paulinConcentrationInequalitiesMarkov2015}}]\label{lem:paulin}
    Let $K$ be a $\psi$-reversible Markov kernel with right spectral gap at least $\Gamma$.
    Let $X_{0} \sim \psi$ and $X_{k}|X_{k-1}\sim K(X_{k-1}, \cdot)$
for $k\geq 1$. For $f\in L^2(\psi)$,
\[
\tau_f := 1 + 2 \sum_{k=1}^\infty \operatorname{Corr}[f(X_{0}) ,f(X_{k}) ]\leq \frac{2}{\Gamma}.
\]
\end{lemma}

\thmdim*
\begin{proof}
Fix $d$.
Let $U_0 = -\log \eta$ and $U_1= U_d$.
Note that $U_0(x) = \tfrac{1}{2} L\|x- x^*\|^2_2$ is $L$-smooth and $L$-strongly convex.
Since $L>\mu$, it is also $\mu$-strongly convex.
Thus, for all $\beta \in [0,1]$, $U_\beta = \beta U_1 + (1-\beta)U_0$ is $\mu$-strongly convex
and $L$-smooth.

By \cref{cond:v-reg}, we have $S_\beta \in L^2(\tilde \gamma_\beta)$ for all $\beta \in [0,1]$.
Thus, \cref{lem:paulin} applied to 
test function $S_\beta\in L^2(\tilde \gamma_\beta)$ for reversible chains 
$K_\beta$ with spectral gaps greater than $\Gamma$ yields
\[
\sup_\beta \tau(\beta) \leq \frac{2}{\Gamma}.
\]
Further, by \cref{thm:optimal-schedule},
the annealing complexity of the 
optimal schedule follows
\[
\mathbb V(\mathcal A_d) &= \left(\int \sqrt{\tau(\beta)\delta(\beta)}d\beta\right)^2
\leq  \frac{2}{\Gamma} \left(\int \sqrt{\delta(\beta)}d\beta\right)^2.
\]
Finally, we use \cref{lem:path-len} to obtain the stated form.
\end{proof}

Note that both the following results are uniform over 
the class of $\mu$-strongly convex, $L$-smooth targets
(which includes all distributions along the path)
and thus give a uniform spectral gap lower bound.

\begin{lemma}[{\citealp[Corollary~35]{andrieuExplicitConvergenceBounds2024}}]\label{lem:andrieu}
For $0<\mu \leq L$, let $U:\mathbb R^d\to\mathbb R$ be $\mu$-strongly convex and $L$-smooth
and $\psi(x) \propto e^{-U(x)}$.
Let $K$ be a $\psi$-reversible RWMH
kernel with proposal $\mathcal N(0,\sigma^2)$ where
$\sigma^2 = L^{-1}d^{-1}$. 
Then \[
\operatorname{Gap_R}(K) = \Omega(\kappa^{-1}d^{-1}).
\]
\end{lemma}

\begin{lemma}[{\citealp[Corollary~2.2]{qinSpectralGapMetropolisadjusted2026}}]\label{lem:qin}
For $0<\mu \leq L$, let $U:\mathbb R^d\to\mathbb R$ be $\mu$-strongly convex and $L$-smooth
and $\psi(x) \propto e^{-U(x)}$.
Let $K$ be a $\psi$-reversible MALA
kernel with stepsize $h \sim \text{Unif}[0,H]$ where
$H = [L \sqrt{d (1+\log d + \log \kappa)}]^{-1}$.
Then
\[
\operatorname{Gap_R}(K) =  \Omega\left( \frac{1}{\kappa \sqrt{d (1+\log d + \log \kappa)}} \right).
\]
\end{lemma}

\begin{proof}[Proof of \cref{cor:rwmh} and \cref{cor:mala}]
As shown in the proof of \cref{thm:dim-scaling}, each $U_\beta$ is $C^2$, $\mu$-strongly convex and $L$-smooth.
This allows us to apply \cref{lem:andrieu} and \cref{lem:qin}
with uniform constants across the path to obtain a uniform spectral gap lower bound $\Gamma$.
Finally we apply \cref{thm:dim-scaling} to obtain the respective results.
\end{proof}

\proppac*

\begin{proof}
Let $D_T = \sqrt{T/\mathbb V(\mathcal A)}\,(\log \hat Z_T - \log Z)$ and $X \sim \mathcal N(0,1)$.
By \cref{thm:clt}, $D_T \stackrel{d}{\to} X$. Since the distribution of $X$ is continuous,
the portmanteau theorem gives
\[
  \mathbb P\big(|D_T| \le \sqrt{3/2}\big) \to \mathbb P\big(|X| \le \sqrt{3/2}\big)
  = 2\Phi\big(\sqrt{3/2}\big) - 1 \approx 0.78 > \tfrac34.
\]
Thus, there exists $T_1<\infty$ such that for all $T \ge T_1$,
\[\mathbb P(|D_T|  \le \sqrt{3/2}) =\mathbb P \left( |\log \hat Z_T - \log Z| \leq \sqrt{\frac{3\mathbb V(\mathcal A)}{2T}} \right) \ge 3/4.\]

We next translate the bound on the absolute error of $\log \hat Z_T$ to 
one on $\hat Z_T$.
Let $r_T = \sqrt{3\,\mathbb V(\mathcal A)/(2T)}$. 
On the event $\{|D_T| \le \sqrt{3/2}\}$,
$|\log(\hat Z_T/Z)| \le r_T$. Hence by $e^x- 1 < x e^x$ for $x>0$,
\[|\hat Z_T/Z - 1| \le e^{r_T} - 1 \le r_T e^{r_T}.\]

For large enough $T$, the absolute error can be bounded 
above by the desired quantity.
Specifically, let $T_2 =6\,\mathbb V(\mathcal A)/\log^2(4/3)$.
For $T \ge T_2$, $r_T \le \tfrac12\log(4/3)$,
so $e^{r_T} \le \sqrt{4/3}$ and
\[|\hat Z_T/Z - 1| \le \sqrt{4/3}\, r_T = \sqrt{2\,\mathbb V(\mathcal A)/T}.\]
Take $T_{\mathcal A} = \max\{T_1, T_2\}$.
For $T> T_{\mathcal A}$, the event $\{|D_T| \le \sqrt{3/2}\}$ has
probability greater than $3/4$, and in this event we have $|\hat Z_T/Z - 1| \leq \sqrt{2\,\mathbb V(\mathcal A)/T}$,
so we get the asymptotic bound.

The final claim follows since $T \ge 2\,\mathbb V(\mathcal A)/\varepsilon^2
\implies \sqrt{2\,\mathbb V(\mathcal A)/T} \le \varepsilon$.
\end{proof}

\begin{lemma}[Transport inequality: {\citealp[Corollary~2]{cordero-erausquinApplicationsMassTransport2002}}]\label{lem:talagrand}
Let $\pi(x) = \exp(-U(x))$ for a twice differentiable $U:\mathbb R^d\to\mathbb R$
satisfying $\nabla^2 U\succeq cI$ for some $c>0$.
Then, for every nonnegative function $g$ with $\int g\,d\tilde\pi = 1$,
\[
W_2(\tilde\pi, g\tilde\pi)^2 \leq \frac{2}{c}\operatorname{Ent}_{\tilde\pi}(g),
\qquad\text{where}\qquad
\operatorname{Ent}_{\tilde\pi}(g) = \int g\log g\,d\tilde\pi .
\]
\end{lemma}

\begin{lemma}[Bounds on the action: {\citealp[Lemma~3(1) and~3(3)]{guo2025provable}}]\label{lem:action-bounds}
Let $(\pi_\theta)_{\theta\in[0,1]}$ be an absolutely continuous curve of probability densities on $\mathbb R^d$
with Wasserstein-2 metric derivative $|\dot\pi|_\theta$, and let $X_\theta\sim\pi_\theta$.
\begin{enumerate}[label=(\arabic*)]
\item The action is at least the squared distance between the endpoints,
\[
\int_0^1|\dot\pi|_\theta^2\,d\theta \geq W_2(\pi_0,\pi_1)^2.
\]
\item Suppose that for each $\theta$ there is a constant $C_\theta$ such that
$\operatorname{Var}[S(X_\theta)]\leq C_\theta\,\mathbb E\|\nabla S(X_\theta)\|^2$
for every $S\in L^2(\pi_\theta)\cap C^1(\mathbb R^d)$. Then
\[
\int_0^1|\dot\pi|_\theta^2\,d\theta
\leq \int_0^1 2\,C_\theta\,\mathbb E\left[\left(\frac{\partial}{\partial\theta}\log\pi_\theta(X_\theta)\right)^2\right]d\theta.
\]
\end{enumerate}
\end{lemma}

\begin{lemma}[Wasserstein distance between Gaussians: {\citealp[Equations~15 and~16]{dowsonFrechetDistance1982}}]\label{lem:gaussian-w2}
Let $m,m'\in\mathbb R^d$ and let $\Sigma = \operatorname{diag}(\sigma_1^2,\dots,\sigma_d^2)$
and $\Sigma' = \operatorname{diag}(\sigma_1'^2,\dots,\sigma_d'^2)$ with $\sigma_i,\sigma_i'>0$. Then
\[
W_2\big(\mathcal N(m,\Sigma),\mathcal N(m',\Sigma')\big)^2 = \|m-m'\|^2 + \sum_{i=1}^d(\sigma_i-\sigma_i')^2.
\]
\end{lemma}

\begin{lemma}[Action of strongly log-concave, log-smooth paths]\label{lem:guo-action}
Let $U:\mathbb R^d\to\mathbb R$ be $C^2$, $\mu$-strongly convex and $L$-smooth,
with condition number $\kappa = L/\mu$ and minimiser $x^*$.
For $r\geq 1$, let $\omega(\theta) = 2L(1-\theta)^r$ and consider the curve
of \citet[Equation~7]{guoCOMPLEXITYANALYSISNORMALIZING2026},
\[
\pi_\theta(x) = \frac{1}{Z_\theta}\exp\left(-U(x) - \frac{\omega(\theta)}{2}\|x-x^*\|^2\right), \qquad \theta\in[0,1],
\]
with action \citep[Assumption~1]{guoCOMPLEXITYANALYSISNORMALIZING2026}
\[
\mathfrak A_r = \int_0^1 |\dot\pi|_\theta^2\, d\theta,
\qquad\text{where}\qquad
|\dot \pi|_\theta = \lim_{\delta\to 0}\frac{W_2(\pi_{\theta+\delta},\pi_\theta)}{|\delta|}
\]
and $W_2$ is the Wasserstein-2 metric. Then
\[
\mathfrak A_r \leq \frac{2r^2}{r+1}\,(2\kappa)^{1/r}\,\frac{d\kappa}{L}. \label{eq:guo-action-upper}
\]
Moreover, for $d\geq 2$, the supremum of $\mathfrak A_r$ over all such $U$ with $\mu$ and $L$ fixed satisfies
\[
\sup_U \mathfrak A_r = \Theta\left(r\,\kappa^{1/r}\,\frac{d\kappa}{L}\right),
\]
where the constants are universal. In particular, $\sup_U\mathfrak A_1 = \Theta(d\kappa^2/L)$.
\end{lemma}

\begin{proof}
We first prove the upper bound \cref{eq:guo-action-upper} for every $U$,
and then exhibit a $U$ whose action matches it up to a universal constant.

For the upper bound, let $q(x) = \tfrac12\|x-x^*\|^2$ and $X_\theta\sim\pi_\theta$.
Each $\pi_\theta$ inherits the geometry of $U$.
Its potential $U + \omega(\theta)q$ is $C^2$ with Hessian $\nabla^2 U + \omega(\theta)I$,
so it is $(\mu+\omega(\theta))$-strongly convex and $(L+\omega(\theta))$-smooth.
Its gradient at $x^*$ is $\nabla U(x^*) + 0 = 0$, so $x^*$ is also its minimiser.
Hence \cref{lem:poincare} and \cref{lem:durmus} apply to $\pi_\theta$
with strong convexity constant $\mu+\omega(\theta)$.

In particular, \cref{lem:poincare} gives the condition of \cref{lem:action-bounds}(2) with $C_\theta = 1/(\mu+\omega(\theta))$.
The density $\pi_\theta(x)$ is positive and jointly $C^1$ in $(\theta,x)$,
so the curve is absolutely continuous \citep[Lemma~4]{guo2025provable}.
\Cref{lem:action-bounds}(2) therefore gives
\[
\mathfrak A_r \leq \int_0^1\frac{2}{\mu+\omega(\theta)}\,
\mathbb E\left[\left(\frac{\partial}{\partial\theta}\log\pi_\theta(X_\theta)\right)^2\right]d\theta. \label{eq:guo-action-score}
\]

We next compute the expectation on the right.
By strong convexity, $U(x)\geq U(x^*)+\mu\,q(x)$, so the integrand in
$Z_\theta = \int\exp(-U(x)-\omega(\theta)q(x))\,dx$
is bounded by $e^{-U(x^*)}e^{-\mu q(x)}$, which has Gaussian tails.
We may therefore differentiate under the integral sign,
which gives $\frac{\partial}{\partial\theta}\log Z_\theta = -\omega'(\theta)\,\mathbb E[q(X_\theta)]$.
Since $\log\pi_\theta = -U-\omega(\theta)q-\log Z_\theta$,
\[
\frac{\partial}{\partial\theta}\log\pi_\theta(x) = -\omega'(\theta)\big(q(x)-\mathbb E[q(X_\theta)]\big),
\]
and taking the second moment under $\pi_\theta$,
\[
\mathbb E\left[\left(\frac{\partial}{\partial\theta}\log\pi_\theta(X_\theta)\right)^2\right]
= \omega'(\theta)^2\operatorname{Var}[q(X_\theta)].
\]

It remains to bound this variance.
Since $\nabla q(x) = x-x^*$, applying \cref{lem:poincare} to $q$ and then \cref{lem:durmus} gives
\[
\operatorname{Var}[q(X_\theta)]
\leq \frac{1}{\mu+\omega(\theta)}\,\mathbb E\|X_\theta-x^*\|^2
\leq \frac{d}{(\mu+\omega(\theta))^2}.
\]
Substituting the last two displays into \cref{eq:guo-action-score},
\[
\mathfrak A_r \leq 2d\int_0^1\frac{\omega'(\theta)^2}{(\mu+\omega(\theta))^3}\,d\theta.
\]

We now evaluate this integral.
The integrand depends on $\theta$ only through $\omega$,
so we change variables to $w = \omega(\theta)$,
which decreases from $2L$ at $\theta=0$ to $0$ at $\theta = 1$, with $dw = \omega'(\theta)\,d\theta$. This gives
\[
\mathfrak A_r \leq 2d\int_0^1 \frac{\omega'(\theta)^2}{(\mu+\omega(\theta))^3}\,d\theta
= 2d\int_0^{2L} \frac{|\omega'(\theta)|}{(\mu+w)^3}\,dw.
\]
To express the speed of the tilt in terms of $w$, note that $1-\theta = (w/2L)^{1/r}$, so
\[
|\omega'(\theta)| = 2Lr(1-\theta)^{r-1} = 2Lr\left(\frac{w}{2L}\right)^{1-1/r} = r\,(2L)^{1/r}\,w^{1-1/r}.
\]
Since $r\geq 1$, the exponent $1-1/r$ is nonnegative, so $w^{1-1/r}\leq(\mu+w)^{1-1/r}$. Substituting,
\[
\mathfrak A_r \leq 2d\,r\,(2L)^{1/r}\int_0^{2L}(\mu+w)^{-2-1/r}\,dw.
\]
Extending the integral to $[0,\infty)$ only increases it, and
\[
\int_0^\infty (\mu+w)^{-2-1/r}\,dw = \frac{\mu^{-1-1/r}}{1+1/r} = \frac{r}{r+1}\,\mu^{-1-1/r}.
\]
Combining the two displays and writing $(2L)^{1/r}\mu^{-1/r} = (2\kappa)^{1/r}$ and $1/\mu = \kappa/L$,
\[
\mathfrak A_r \leq \frac{2r^2}{r+1}\,(2\kappa)^{1/r}\,\frac{d\kappa}{L},
\]
which is \cref{eq:guo-action-upper}.
Since $r^2/(r+1)\leq r$ and $2^{1/r}\leq 2$, the right-hand side is at most $4r\,\kappa^{1/r}\,d\kappa/L$,
which gives the upper bound on $\sup_U\mathfrak A_r$.

For the matching lower bound, let $d\geq 2$ and consider the quadratic potential
\[
U(x) = \frac{\mu}{2}\sum_{i=1}^{d-1}x_i^2 + \frac{L}{2}x_d^2 .
\]
Its Hessian is diagonal with entries $\mu$ and $L$,
so $U$ is $\mu$-strongly convex and $L$-smooth with condition number $\kappa$ and minimiser $x^* = 0$.
The potential $U + \omega(\theta)q$ of $\pi_\theta$ is also quadratic,
so $\pi_\theta$ is a centred Gaussian with independent coordinates,
with variance $1/(\mu+\omega(\theta))$ for the first $d-1$ and $1/(L+\omega(\theta))$ for the last.

We bound the action from below on a short piece of the curve.
For $0\leq a<b\leq1$, the rescaled curve $\rho_t = \pi_{a+t(b-a)}$, $t\in[0,1]$, has metric derivative $(b-a)|\dot\pi|_{a+t(b-a)}$,
so its action is $(b-a)\int_a^b|\dot\pi|_\theta^2\,d\theta$.
Applying \cref{lem:action-bounds}(1) to $\rho$ and dividing by $b-a$,
\[
\mathfrak A_r \geq \int_a^b|\dot\pi|_\theta^2\,d\theta \geq \frac{W_2(\pi_a,\pi_b)^2}{b-a}. \label{eq:guo-action-piece}
\]
We choose $a$ and $b$ such that $\omega(a) = 2\mu$ and $\omega(b) = \mu$,
that is, $1-a = \kappa^{-1/r}$ and $1-b = (2\kappa)^{-1/r}$.
Both lie in $[0,1]$ since $\kappa\geq1$.

For the numerator, $\pi_a$ and $\pi_b$ are centred Gaussians with diagonal covariances, so \cref{lem:gaussian-w2} applies.
Keeping only the first $d-1$ terms of the sum,
\[
W_2(\pi_a,\pi_b)^2
\geq (d-1)\left(\frac{1}{\sqrt{3\mu}}-\frac{1}{\sqrt{2\mu}}\right)^2
= \frac{d-1}{\mu}\left(\frac{1}{\sqrt2}-\frac{1}{\sqrt3}\right)^2
\geq \frac{d-1}{60\,\mu}.
\]
For the denominator, the inequality $1-e^{-x}\leq x$ with $x = (\log 2)/r$ gives
\[
b-a = \kappa^{-1/r}\big(1-2^{-1/r}\big) \leq \kappa^{-1/r}\,\frac{\log 2}{r} \leq \frac{\kappa^{-1/r}}{r}.
\]
Substituting both into \cref{eq:guo-action-piece} and using $1/\mu = \kappa/L$ and $d-1\geq d/2$ for $d\geq2$,
\[
\sup_U\mathfrak A_r \geq \frac{1}{60}\,r\,\kappa^{1/r}\,\frac{(d-1)\kappa}{L}
\geq \frac{1}{120}\,r\,\kappa^{1/r}\,\frac{d\kappa}{L}.
\]
Together with the upper bound, this proves $\sup_U\mathfrak A_r = \Theta(r\,\kappa^{1/r}\,d\kappa/L)$,
and setting $r=1$ gives $\sup_U\mathfrak A_1 = \Theta(d\kappa^2/L)$.
\end{proof}

We restate the complexity bound of \citet{guoCOMPLEXITYANALYSISNORMALIZING2026} in our notation.
They place a stationary point of the potential at the origin without loss of generality \citep[Remark~2]{guoCOMPLEXITYANALYSISNORMALIZING2026};
we state it after translating back to $x^*$, which preserves $Z$ and Wasserstein distances.

\begin{lemma}[{\citealp[Theorem~4]{guoCOMPLEXITYANALYSISNORMALIZING2026}}]\label{lem:guo-ais}
Let $\pi(x) = \exp(-U(x))$ with $-LI\preceq\nabla^2 U\preceq LI$, $\nabla U(x^*) = 0$
and $m = \sqrt{\mathbb E\|X-x^*\|^2}<\infty$ for $X\sim\tilde\pi$.
Let $1\leq r\lesssim 1$ and let $\pi_\theta$ be the curve of \cref{lem:guo-action} with $\omega(\theta) = 2L(1-\theta)^r$.
Assume the potential $(\theta,x)\mapsto U(x) + \tfrac{\omega(\theta)}{2}\|x-x^*\|^2$ is jointly $C^1$
and the curve $(\pi_\theta)_{\theta\in[0,1]}$ is absolutely continuous with finite action $\mathfrak A_r$.
Let $\hat Z$ be the AIS estimator of \citet[Algorithm~1]{guoCOMPLEXITYANALYSISNORMALIZING2026},
with the normalizing constant $Z_0$ of $\pi_0$ estimated by thermodynamic integration.
Then the oracle complexity for obtaining an estimate satisfying
\[
\mathbb P\left(\left|\frac{\hat Z}{Z}-1\right|\leq\varepsilon\right)\geq\frac34
\]
is
\[
\tilde O\left(\frac{d^{4/3}}{\varepsilon^2} \vee \frac{m L\,\mathfrak A_r^{1/2}}{\varepsilon^2} \vee \frac{dL^2\mathfrak A_r^2}{\varepsilon^4}\right).
\]
\end{lemma}

\begin{corollary}[Complexity of AIS along the curve of \citealp{guoCOMPLEXITYANALYSISNORMALIZING2026}]\label{cor:guo-complexity}
Under the conditions of \cref{lem:guo-action}, fix $r\geq 1$.
The oracle complexity of the AIS estimator of \cref{lem:guo-ais}
for estimating $Z$ to relative error $\varepsilon$ with probability at least $3/4$ is
\[
\tilde O\left(\frac{d^{4/3} \vee d\kappa^{1+1/(2r)}}{\varepsilon^2} \vee \frac{d^3\kappa^{2+2/r}}{\varepsilon^4}\right).
\]
In particular, for $r=1$ it is $\tilde O\big((d^{4/3}\vee d\kappa^{3/2})\,\varepsilon^{-2} \vee d^3\kappa^4\varepsilon^{-4}\big)$.
\end{corollary}

\begin{proof}
The assumptions of \cref{lem:guo-ais} hold:
$\mu I\preceq\nabla^2U\preceq LI$, the minimiser $x^*$ is stationary,
the potential is jointly $C^1$ since $\omega$ is $C^1$ for $r\geq1$,
the action is finite by \cref{lem:guo-action},
and $m\leq\sqrt{d/\mu} = \sqrt{d\kappa/L}$ by \cref{lem:durmus}.
Since $r$ is fixed, \cref{lem:guo-action} reads $\mathfrak A_r = O(\kappa^{1/r}\,d\kappa/L)$.
Substituting this and the bound on $m$ into the second and third terms of \cref{lem:guo-ais},
\[
m L\,\mathfrak A_r^{1/2} = O\left(\sqrt{\frac{d\kappa}{L}}\cdot L\cdot\sqrt{\kappa^{1/r}\frac{d\kappa}{L}}\right) = O\big(d\kappa^{1+1/(2r)}\big),
\]
\[
dL^2\mathfrak A_r^2 = O\left(dL^2\cdot\kappa^{2/r}\frac{d^2\kappa^2}{L^2}\right) = O\big(d^3\kappa^{2+2/r}\big).
\]
\end{proof}

\section{Supplementary material on methodology}\label{app:methods}
\begin{lemma}[{\citealp[Theorem~3.3]{geyer_practical}}]\label{lem:geyer}
Let $K$ be a $\psi$-reversible, irreducible Markov kernel. 
For a non-constant test function $g\in  L^2(\psi)$ and for all $M>1$,
\[
M v_\infty(K^{(M)}, g) > v_{\infty}(K, g).
\]
\end{lemma}

\propthinning*

\begin{proof}
The result is a straightforward 
corollary to \cref{lem:geyer}. 
By \cref{prop:decomp},
\[
\mathbb V(K_\beta)
&= \int \frac{\delta(\beta)\tau(\beta)}{\ell(\beta)}d\beta
= \int \frac{v_{\infty}(K_\beta, S_\beta)}{\ell(\beta)} d\beta\]
$\delta(\beta)>0$ on $[0,1]$
implies $S_\beta(X_\beta)$ is non-constant for all $\beta$.
We apply \cref{lem:geyer} pointwise to 
the local score $S_\beta \in L^2(\tilde\gamma_\beta)$ (square integrable by \cref{cond:v-reg}). For all $\beta\in[0,1]$,
\[
M v_\infty(K_\beta^{(M)}, S_\beta) > v_{\infty}(K_\beta, S_\beta).
\]
Thus,
\[
\mathbb V(K_\beta) &<  \int \frac{M v_\infty(K_\beta^{(M)}, S_\beta)}{\ell(\beta)} d\beta= M \mathbb V(K_\beta^{(M)}).
\]  
\end{proof}

\thmoptimal*

\begin{proof}[Proof of \cref{thm:optimal-schedule}]
    Define $v(\beta) = \delta(\beta)\tau(\beta)$.
We have $\ell^*(\beta) = \frac{\sqrt{v(\beta)}}{\int \sqrt{v(\beta)} d\beta}$. 
Using \cref{prop:decomp},
we evaluate the corresponding annealing complexity,
\[
\mathbb V(\ell^*) &= \left({\int \sqrt{v(\beta)} d\beta}\right) \cdot  \int \frac{\tau(\beta)\delta(\beta)}{\sqrt{v(\beta)}} d\beta
= \left({\int \sqrt{v(\beta)} d\beta}\right)^2.
\]
Let $\hat \ell$ be a general schedule density.
Using \cref{prop:decomp} and $\ell^*(\beta) = \frac{\sqrt{v(\beta)}}{\int \sqrt{v(\beta)} d\beta}$,
we get
\begin{align}
\mathbb V(\hat \ell) &= \int \frac{v(\beta)}{\hat \ell(\beta)} d\beta
    = \left( \int \sqrt{v(\beta)}  d\beta \right)^2 \!\int \frac{\ell^*(\beta)^2}{\hat \ell(\beta)^2} \hat \ell(\beta)d\beta
    = \left( \int \sqrt{v(\beta)} d\beta \right)^2\!\left(1+\chi^2(\ell^* \|\hat \ell ) \right).
\end{align}
Since the $\chi^2$ term is non-negative, we have that $\ell^*$ is the optimal density.
\end{proof}

\begin{theorem}[Consistency of local stationarity window estimators]\label{thm:ls-consistency}
  Let $(Y_{t}^{(T)})$ be $V\!$-locally stationary with modulus $m$.
    Let $\theta(\beta)$ be a functional of the stationary chain at $\beta$, 
    that is bounded in $\beta$.  
    Let $\hat \theta_{\beta, w}: E^w \to \mathbb R$ be a uniformly consistent estimator with rate $r(w) \to 0$,
    \[
    \sup_{\beta} \mathbb E[(\hat \theta_{\beta, w}(X_{\beta, 1:w}) - \theta(\beta))^2] \leq r(w)
    \]
    such that \(\sup_{\beta, w} | \hat \theta_{\beta, w}^2 |_V  <\infty\). 
    Let $w_T$ be a local stationarity window.
    Then define the sequence of local stationarity window estimators 
    \[\tilde \theta_T (\beta)= \hat \theta_{\beta, w_T} \left(Y^{(T)}_{i_T(\beta) +1: i_T(\beta) +w_T}\right)\] where for all $T$, $ \beta \in \left[\varphi\left(\frac{i_T(\beta) +1}{T}\right),
     \varphi\left(\frac{i_T(\beta) + w_T}{T}\right)\right]$. 
     Then the estimator $\tilde \theta_T$ is uniformly consistent, with constants $c, c'<\infty$ such that
     \[
     \sup_{\beta} \mathbb E[(\tilde \theta_T(\beta) -\theta(\beta))^2] \leq c r(w_T) + c' m_{T}(w_T, \tfrac{L_\varphi w_T}{T}).
     \]
\end{theorem}

\begin{proof}
Define the error function $e_{\beta, w}(x_{1:w}) = (\hat \theta_{\beta, w}(x_{1:w}) - \theta(\beta))^2$. We have $\sup_{\beta, w} |e_{\beta, w}|_V<\infty$ using boundedness of $\theta(\beta)$ and \(\sup_{\beta, w} | \hat \theta_{\beta, w}^2|_V  <\infty\).
Further,
\[\left|\beta - \varphi\left(\frac{i_T(\beta) + 1}{T}\right) \right| 
\leq \left| \varphi\left(\frac{i_T(\beta) + w_T}{T}\right) - \varphi\left(\frac{i_T(\beta) +1}{T}\right)\right|
\leq \frac{L_\varphi w_T}{T} .\]
By the definitions of $V$-norm (\cref{def:v-norm}) and local stationarity (\cref{def:local-stat}),
\[
\left|\mathbb E\left[e_{\beta, w_T}\left(Y^{(T)}_{i_T(\beta) +1: i_T(\beta) +w_T}\right)\right]
- \mathbb E\left[e_{\beta, w_T} (X_{\beta, 1:w_T}) \right] \right|
\leq |e_{\beta, w}|_V \cdot m_{T}(w_T, \tfrac{L_\varphi w_T}{T})
\]
Thus,
\[
\mathbb E[(\tilde \theta_T(\beta) -\theta(\beta))^2]  
    &\leq 
    \mathbb E \left[  
    \left(
         \hat \theta_{\beta, w_T}(X_{\beta, 1:w_T}) - \theta(\beta)
    \right)^2 \right]
+
     |e_{\beta, w}|_V \cdot m_{T}(w_T, \tfrac{L_\varphi w_T}{T})
\]
Taking the supremum, we get the bound.
By the definition of local stationarity window,
\[\lim_{T\to \infty} m_T(w_T, \tfrac{L_\varphi w_T}{T}) = 0. \]
Further, $r(w_T)\to 0.$
Thus, the window estimator is consistent.

\end{proof}

\section{Supplementary material on experiments}
\subsection{Implementation details of experiments}\label{sec:details}
\begin{table}[t]
  \centering
  \footnotesize
  \renewcommand{\arraystretch}{1.5}
  \caption{Simulation targets. Each path is geometric from the reference $\eta$ to the target $\pi$, with one kernel
           at every $\beta$. $N(x; m, s^2)$ is the normal density, $\sigma(u) = 1/(1+e^{-u})$,
           $\mathrm{Ber}(y; p) = p^y (1-p)^{1-y}$.
           SS: $\log Z$ estimated by stepping-stone sampling (\cref{alg:ss}).}
  \label{tab:targets}
  \begin{tabularx}{\linewidth}{@{}>{\raggedright\arraybackslash}p{1.8cm} >{\raggedright\arraybackslash}X
                               >{\raggedright\arraybackslash}p{2.9cm} >{\raggedright\arraybackslash}p{2.4cm}@{}}
    \toprule
    problem & target $\pi$ & reference $\eta$ & kernel \\
    \midrule
    \makecell[tl]{eight schools \\ $d = 10$ \\ $\log Z$: SS} &
      $\mu \sim N(0, 5^2)$, $\tau \sim \mathrm{Cauchy}^+(0, 5)$, $\theta_j \sim N(\mu, \tau^2)$,
      $y_j \sim N(\theta_j, \sigma_j^2)$, $j \le 8$ (posteriordb), in $(\theta, \mu, \log \tau)$ &
      moment matched $N(\hat m, \hat\Sigma)$, fitted to posteriordb's reference draws &
      slice, coordinate-wise \\
    \makecell[tl]{bimodal4 \\ $d = 1$, $Z = 1$} &
      $0.8\, N(x; -4, 0.5^2) + 0.2\, N(x; 4, 0.5^2)$ &
      $N(0, 2^2)$ &
      RWMH, step $2.38$ \\
    \makecell[tl]{Ising \\ $d = 4096$ \\ $Z$: analytical \\ \citep{kaufman1949crystal}} &
      $2^{-n} \exp(\beta^* \sum_{i \sim j} s_i s_j)$, $s \in \{\pm 1\}^n$ on the $64 \times 64$ torus,
      $\beta^* = \frac12 \log(1 + \sqrt 2)$ &
      uniform on $\{\pm 1\}^n$ &
      heat-bath sweeps \\
    \makecell[tl]{synthetic200 \\ $d = 201$ \\ $\log Z$: SS} &
      $N(w; 0, I) \prod_{i=1}^{50} \mathrm{Ber}(y_i; \sigma(x_i^\top w))$, simulated data (sais-gpu) &
      prior &
      hit-and-run slice \\
    \makecell[tl]{funnel10 \\ $d = 10$, $Z = 1$} &
      $N(v; 0, 3^2) \prod_{k=1}^{9} N(z_k; 0, e^{v})$ &
      $N(0, \mathrm{diag}(9, e^{9/2} \mathbf 1_9))$, the target's moments &
      RWMH, step $2.38/\sqrt{10}$ \\
    \makecell[tl]{sonar \\ $d = 61$ \\ $\log Z$: SS} &
      (Blang) $N(w_0; 0, 20^2) \prod_{k=1}^{60} N(w_k; 0, 5^2) \prod_{i=1}^{208} \mathrm{Ber}(y_i; \sigma(x_i^\top w))$  &
      prior &
      hit-and-run slice \\
    \bottomrule
  \end{tabularx}
\end{table}

\subsection{Adaptive benchmark details}

The OAIS method \citep{syed2025optimizedannealedsequentialmonte}
is a round based AIS scheme that
doubles $N$ and $T$ alternately
to obtain an improving sequence of estimators.
It performs schedule adaptation
by estimating the incremental discrepancy using
moments of log-incremental weights computed across particles.
We run a similarly round based form of AIS using the conditional effective sample size (ESS) based
online adaptation scheme
 of \cite{zhou_towards_2015},
which we call ZJA. Every other round, we multiply the $\chi^2$-divergence threshold by $\tfrac{1}{4}$,
which increases $T$ roughly by $2$, and in the remaining rounds we double $N$.
This makes it scale similarly to OAIS. 
As proven in \cite{syed2025optimizedannealedsequentialmonte},
the two schedule tuning schemes are asymptotically equivalent as 
$N, T \to \infty$---both these schemes treat the $\delta$-based schedule generator as the optimum and estimate it.

For every problem and method we run 960 replicates.
The targeted budgets range from $2^6, \dots, 2^{22}$ kernel steps per round.
DAIS with one particle starts from $T_1 = 64$, and uses bins of width $\lfloor T^{1/2} \rceil$.
OAIS starts from $(T, N) = (16, 4)$ and ZJA from threshold 1 and $N = 4$, each doubling $T$ and $N$ in turn.

\subsection{Ground truth computation}

We ran ground truth MCMC chains for at least $10^6-10^8$ iterations each at 96 annealing parameters across the path.
This was done in two stages: first on a uniform schedule and then on the optimal schedule according to
the measured asymptotic variances.
$\log Z$ was estimated using the stepping-stone estimator (\cref{alg:ss}),
while Geyer's initial sequence estimator \citep{geyer_practical} was used to measure $v(\beta)$.
We then used these measurements to estimate the various problem characteristics.

\begin{table}[H]
  \centering
  \caption{Experiment sizes. Ground truth MCMC: two phases (a uniform grid, then the grid of its optimal schedule),
           each with 48 annealing parameters and 4 chains of $K$ draws per annealing parameter, burn-in $K/10$.
           Theory check and thinning: single-particle AIS on the optimal schedule estimated from ground truth MCMC 
           $\ell^* \propto \sqrt{\delta\tau}$;
           thinning uses $m \in \{1, 2, 4, 8\}$ kernel steps per annealing step over the same grid of $T$.}
  \label{tab:experiment-sizes}
  \small
  \begin{tabular}{lrcrcr}
    \toprule
    & ground truth MCMC & \multicolumn{2}{c}{theory check} & \multicolumn{2}{c}{thinning} \\
    \cmidrule(lr){3-4} \cmidrule(lr){5-6}
    problem & $K$ & $T$ & replicates & $T$ & replicates \\
    \midrule
    eight schools & $10^8$ & $2^4, \dots, 2^{14}$ & 307,200 & $2^4, \dots, 2^{14}$ & 15,360 \\
    bimodal4 & $10^7$ & $2^5, \dots, 2^{15}$ & 76,800 & $2^5, \dots, 2^{15}$ & 245,760 \\
    Ising & $10^7$ & --- & --- & --- & --- \\
    synthetic200 & $10^6$ & --- & --- & --- & --- \\
    funnel10 & $2 \times 10^7$ & --- & --- & --- & --- \\
    sonar & $10^6$ & --- & --- & --- & --- \\
    \bottomrule
  \end{tabular}
\end{table}

\subsection{Additional plots}\label{app:addn-plots}

\begin{figure}[t]
    \centering
    \includegraphics[width=0.9\textwidth]{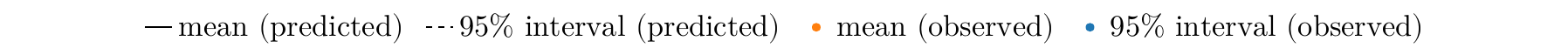}\\[0.3em]
    \begin{subfigure}[t]{0.49\textwidth}
        \centering
        \includegraphics[width=\linewidth]{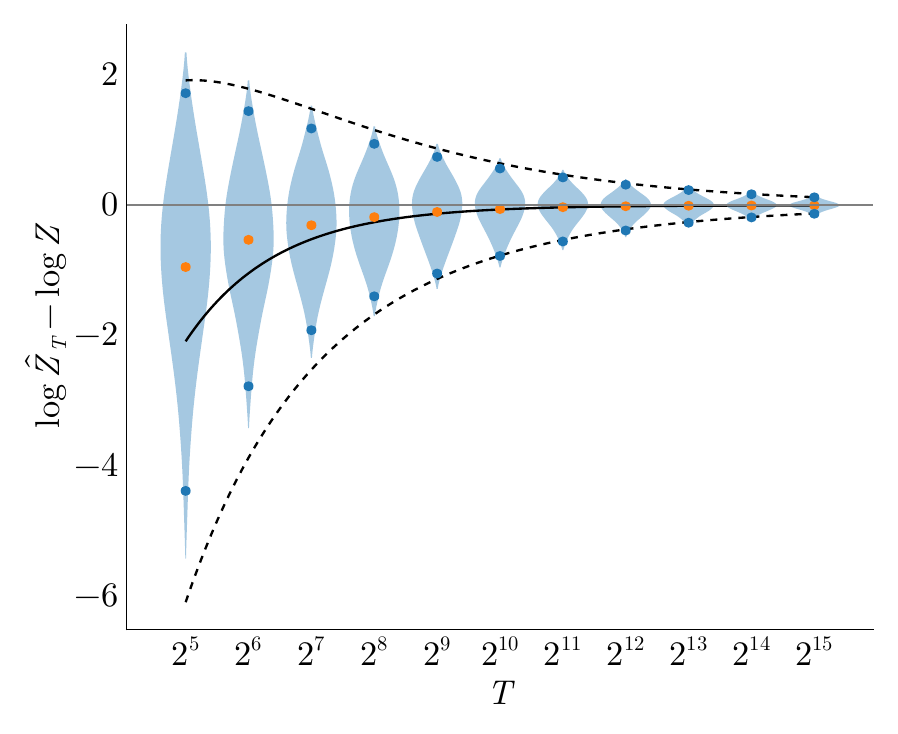}
        \caption{Convergence of $\log \hat Z_T$}
        \label{fig:violin-bimodal}
    \end{subfigure}\hfill
    \begin{subfigure}[t]{0.49\textwidth}
        \centering
        \includegraphics[width=\linewidth]{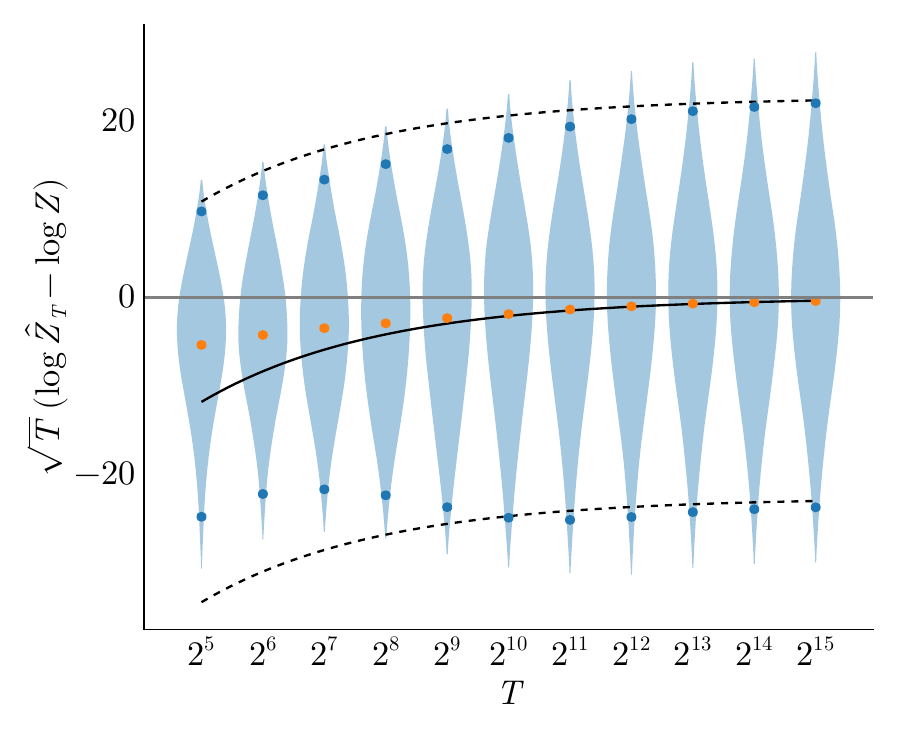}
        \caption{Convergence of $\sqrt{T}\,(\log \hat Z_T - \log Z)$}
        \label{fig:violin-scaled-bimodal}
    \end{subfigure}\\[0.5em]
    \begin{subfigure}[t]{0.49\textwidth}
        \centering
        \includegraphics[width=\linewidth]{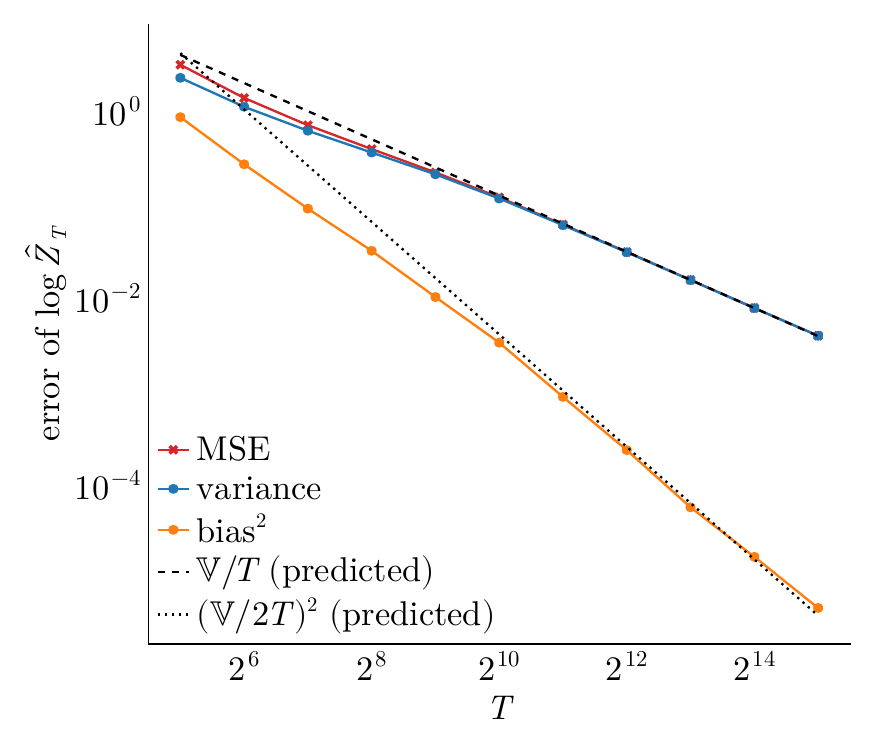}
        \caption{Error decay rates}
        \label{fig:error-bimodal}
    \end{subfigure}\hfill
    \begin{subfigure}[t]{0.49\textwidth}
        \centering
        \includegraphics[width=\linewidth]{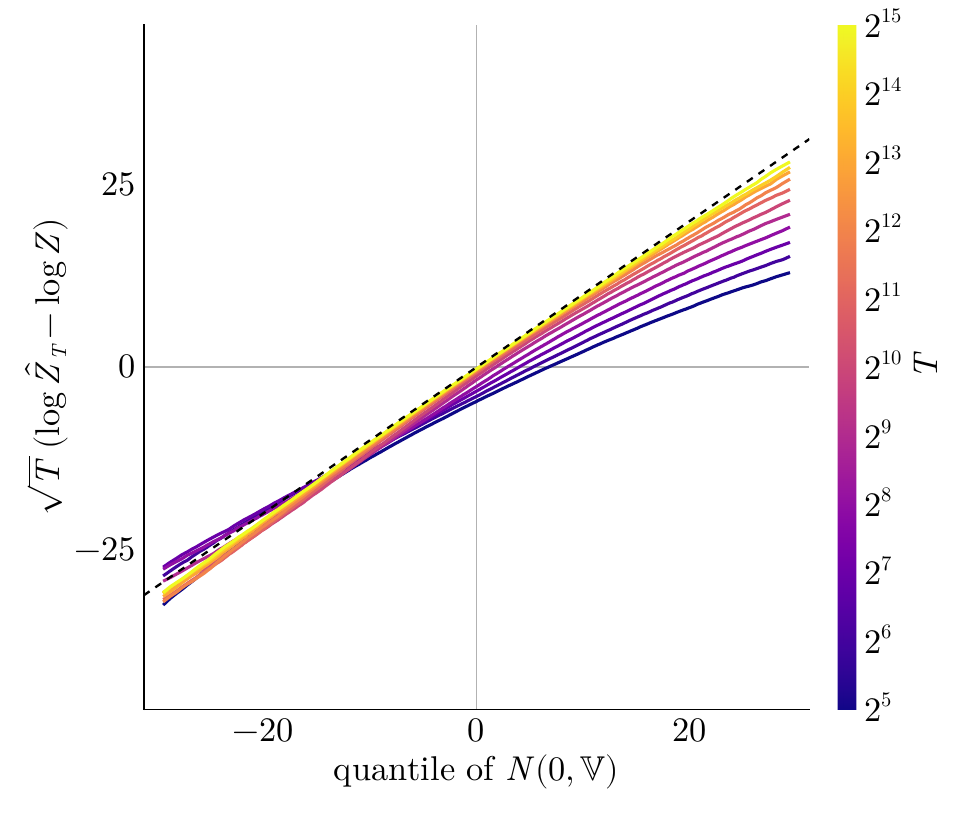}
        \caption{QQ plots against $N(0, \mathbb{V})$}
        \label{fig:qq-bimodal}
    \end{subfigure}
    \caption{Predicted and observed behaviour of $\log \hat Z_T$: bimodal4, as in \cref{fig:eight}.}
    \label{fig:bimodal}
\end{figure}

\end{document}